\documentclass{article}
\usepackage{arxiv,times}

\usepackage{amsmath,amsfonts,bm}

\def\eqref#1{equation~\ref{#1}}

\def\1{\bm{1}}

\DeclareMathAlphabet{\mathsfit}{\encodingdefault}{\sfdefault}{m}{sl}
\SetMathAlphabet{\mathsfit}{bold}{\encodingdefault}{\sfdefault}{bx}{n}

\usepackage{url}
\usepackage{graphicx}
\usepackage{booktabs}
\usepackage{tabularx}
\usepackage{array}
\usepackage{wrapfig}
\usepackage{amsmath,amssymb}
\usepackage{xcolor}
\usepackage{hyperref}
\title{PACT: A Self-Explaining Scoring Function for Protein--Ligand Binding Affinity with Context-Dependent Interaction Terms}
\author{Michał Szymocha$^{1,2}$, Tomasz Danel$^{3,*}$\\
$^1$ Faculty of Mathematics and Computer Science, Jagiellonian University, Kraków, Poland\\
$^2$ Faculty of Computer Science, AGH University of Krakow, Kraków, Poland\\
$^3$ Faculty of Chemistry, Jagiellonian University, Kraków, Poland\\
$^*$ \texttt{tomasz.danel@uj.edu.pl}
}
\newcommand{\best}[1]{\textbf{#1}}
\newcommand{\second}[1]{\underline{#1}}

\begin{document}

\maketitle

\begin{abstract}
Structure-based affinity predictors return one number, and an explanation can be added afterward using post-hoc attributions or attention weights that are not expressed in affinity units and whose reliability is contested. Empirical scoring functions instead sum named physical terms but give each term one global weight, pricing a solvent-exposed hydrogen bond like a buried one. We introduce \textsc{Pact}, a predictor whose output is exactly decomposed into signed ligand-atom-residue contributions in pK over twelve interaction channels, with local chemistry and pocket context rescaling each contribution. Additivity determines how affinity is distributed over contacts, not whether that distribution can be trusted, so we evaluate the stability of the contributions under model retraining and contact removal. On a leakage-reduced split, \textsc{Pact} matches the accuracy of the strongest baselines we evaluated while producing faithful and reproducible contributions.
\end{abstract}

\section{Introduction}

\begin{wrapfigure}{r}{0.5\textwidth}
    \vspace{-1.0em}
    \centering
    \includegraphics[width=0.99\linewidth]{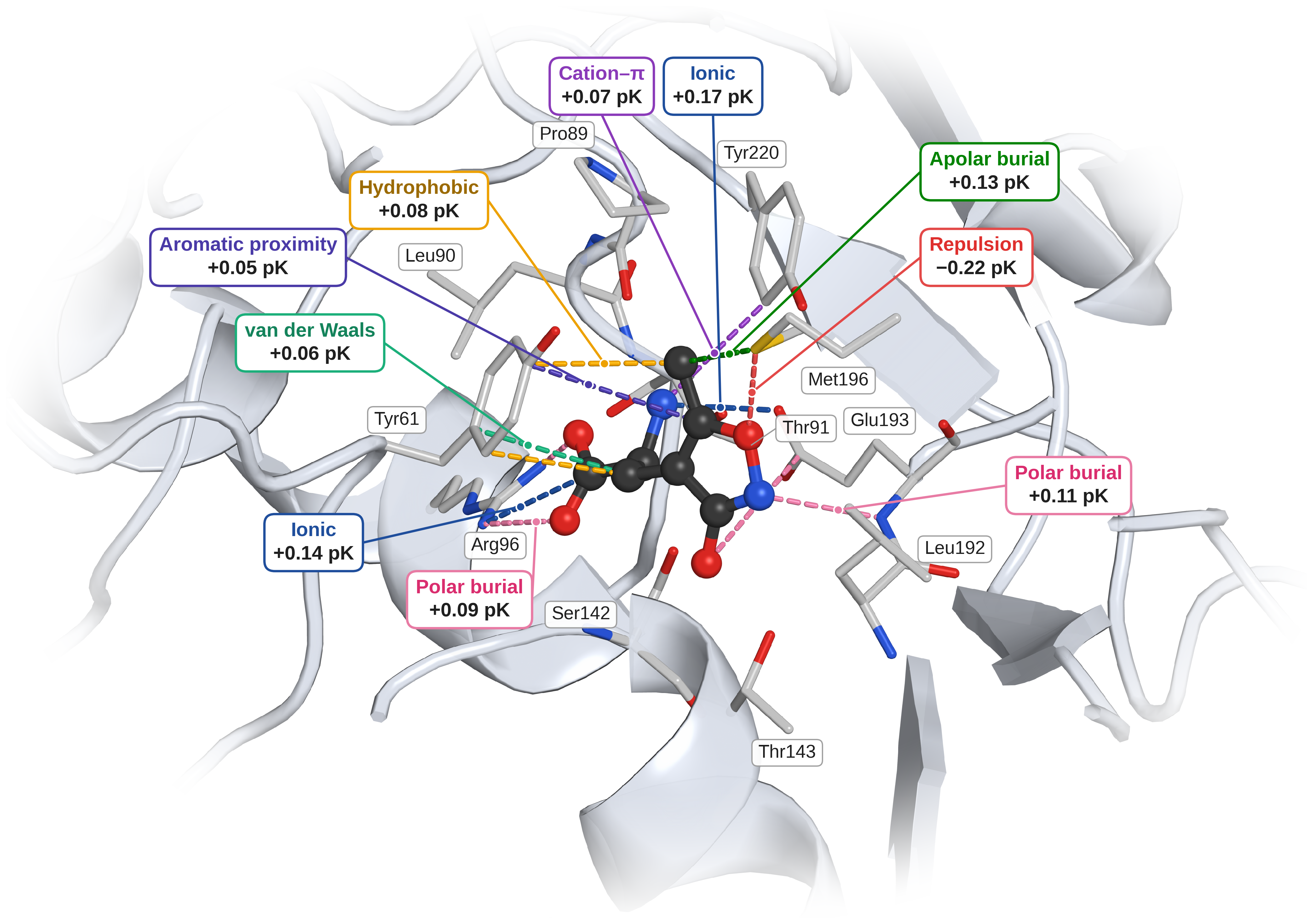}
    \caption{\textsc{Pact} scores a given pose. Each box is one
    interaction at one residue and its contribution in pK. With an intercept and
    a ligand term, these contributions sum to the prediction.}
\end{wrapfigure}
Drug-target affinity (DTA) prediction has become an important part of early drug discovery. In structure-based prediction, a model estimates how strongly a ligand binds to a protein from their three-dimensional complex. Docking searches for ligand poses in the binding site, here we only score a given pose \citep{trott2010autodock}. A useful model should not only predict binding strength but also explain how each contact, residue or functional group contributes to the prediction. Chemists need the explanation to decide which parts of a ligand to keep in the next design cycle. Most models, however, are optimized for accuracy alone and treat explanation as a separate task, if at all.

Explanations usually come from one of two sources. Post-hoc methods, such as
gradients or SHAP, analyze a trained model after it has made its prediction.
Gradients show which inputs the prediction is sensitive to, but sensitivity is
not the same as contribution. Some attribution methods also fail basic sanity
and stability checks \citep{adebayo2018sanity,ghorbani2019interpretation}. The second source is attention. Attention weights can rank protein-ligand interactions, but they do not necessarily explain each interaction's effect on the prediction or provide contributions in affinity units \citep{jain2019attention,wiegreffe2019attention}. Some post-hoc methods, such as SHAP, produce additive contributions in the units of the explained output \citep{lundberg2017unified}, but these assignments depend on the explanation procedure and reference choice. \citet{rudin2019stop} argues that models used for high-stakes decisions should be interpretable by design rather than explained afterward, because a post-hoc explanation can be wrong about what the model actually computes. \textsc{Pact}'s contributions are instead the named chemical terms from which the prediction is computed; what sets them apart is not their units but that they are the model's own terms.

Explanations matter all the more because models can score well by learning dataset-level patterns instead of protein--ligand interactions \citep{durant2025robustly,volkov2022frustration,sieg2019need}. Leakage-reduced splits help limit these shortcuts \citep{li2026leakproof}, but do not help in determining what contributes to an individual prediction.

Before neural networks, empirical scoring functions predicted binding affinity
as a sum of named physical terms associated with interactions or desolvation
\citep{Bohn1994,Wang2002}. Each term usually has a single global weight learned
on a training set. Neural models can learn richer descriptions of local geometry
\citep{moon2024pignet2,meli2021learning}. One global weight per term can be too
coarse even within one complex: a hydrogen
bond in a solvent-exposed region is not equivalent to one in a buried, preorganized pocket. Context-dependent weights can address this limitation, but they can affect the stability of the resulting contributions.

Our approach retains named chemical interaction terms while allowing bounded
contextual adjustments to their contributions. An exact decomposition shows how the model computes its score, but not whether the assignment is reproducible, and it is not a unique physical decomposition.
Affinity benchmarks mainly evaluate accuracy. They do not test whether
interaction contributions are reproducible across retraining, consistent with
interventions on the model, or chemically meaningful, which matters most when learned context can shift contributions without changing accuracy. We separate two properties \citep{jacovi2020towards}: faithfulness (do the contributions describe what the model computes?) and chemical plausibility (do they match recognizable interactions?).

We introduce \textsc{Pact} (Protein-ligand Additive Contact Terms), a structure-based affinity model that re-weights named chemical interactions with bounded, context-dependent local corrections. Our contributions are: (i) a model with 4,784 parameters that decomposes each prediction exactly into an intercept, a ligand-level term and signed ligand-atom--residue contributions in affinity units; (ii) an evaluation protocol for intrinsic affinity explanations, covering reproducibility across retraining, agreement with contact removal and chemical agreement, applied to ten baselines on the leakage-reduced LP-PDBbind split \citep{li2026leakproof}; (iii) evidence that \textsc{Pact} matches the strongest baselines in accuracy while giving the most reproducible contributions.

\section{Related Work}

We focus on structure-based DTA and group previous work by how explanations
are obtained: after prediction, through attention, or from additive scoring
terms. We also consider whether those terms have chemical meaning and use
affinity units.

\paragraph{Post-hoc attribution and attention.}
Three-dimensional and equivariant networks \citep{schutt2017schnet,satorras2021egnn}
and interaction-graph networks \citep{jiang2021ign,yang2023gign} lack a native
interaction-level decomposition. Post-hoc attributions can be unstable or
disagree across methods \citep{ghorbani2019interpretation,krishna2024disagreement}. LINKER and CheapNet use attention
\citep{pham2025linker,lim2025cheapnet}, which assigns weights to input features.
However, a higher attention weight does not necessarily mean a greater effect
on the prediction \citep{jain2019attention}, and these weights are not
contributions in affinity units.

\paragraph{Additive models with unnamed terms.}
Additive and self-explaining models build explanations into the prediction
rule \citep{agarwal2021neural,bechlerspeicher2024intelligible,alvarezmelis2018towards}.
For affinity prediction, \citet{meli2021learning} sum learned contributions
per ligand and binding-site atom, but do not assign them to predefined interaction classes.
Concept supervision adds semantic structure \citep{koh2020concept}, although concepts may encode
information beyond their intended meanings \citep{mahinpei2021promises,havasi2022addressing}.

\paragraph{Named chemical terms.}
Empirical scoring functions sum physical terms with globally fitted
coefficients \citep{trott2010autodock,eberhardt2021autodock}, limiting adaptation
to local context. PIGNet2 retains explicit interaction forms with learned
parameters \citep{moon2024pignet2}. CENsible uses a convolutional network to
generate per-complex weights for named terms \citep{bhatt2024censible}.

\paragraph{Evaluation of explanations.}
General XAI research emphasizes faithfulness to the model and explanation
stability \citep{jacovi2020towards,nauta2023anecdotal}. For affinity prediction,
we test whether residue rankings and signed contributions remain consistent
across retraining and small changes in geometry, and whether assigned
contributions match prediction changes after interventions. We also
compare named interaction channels with ProLIF to assess chemical
agreement.

\section{Methods}
\label{sec:methods}

\textsc{Pact} writes each prediction as an exact sum of an intercept, a bounded ligand-level term, and contributions from
named interaction channels in ligand-atom--residue groups. We describe how
these contributions are built (Section~\ref{sec:representation}), combined
(Section~\ref{sec:architecture}), and trained (Section~\ref{sec:learning}).

\subsection{Chemical interaction representation}
\label{sec:representation}

\textsc{Pact} uses the supplied complex coordinates without structural optimization or
protonation-state enumeration. The representation includes nearby metal ions
and excludes water molecules.

For every pair of a ligand heavy atom and a protein heavy atom or metal ion within $5\,\text{\AA}$ of each other, we compute
twelve interaction channels: van der Waals attraction, steric repulsion,
hydrophobic contact, hydrogen bond, ionic, aromatic, halogen--acceptor, metal coordination,
cation--aromatic, apolar burial, polar burial and zinc coordination. Each channel applies
only to chemically eligible atom pairs and responds smoothly to distance; the
hydrogen-bond channel also depends on donor direction. Contacts are pooled into ligand-atom--residue groups by
retaining the strongest response per channel (minimum for signed repulsion).
This limits repeated counting within a residue while preserving ligand-atom
identity for fragment explanations. Before pooling, each contact is
scaled by a bounded multiplier that depends on the residue type. The pooled
value $B_{gc}$ determines whether channel $c$ can contribute in group $g$, and
with which sign. Typing, basis functions, and
pooling details are in Appendix~\ref{app:representation}. Figure~\ref{fig:architecture} shows the overall arrangement.

\subsection{Contextual contributions and affinity prediction}
\label{sec:architecture}
\begin{figure}[t]
    \centering
    \includegraphics[width=\linewidth]{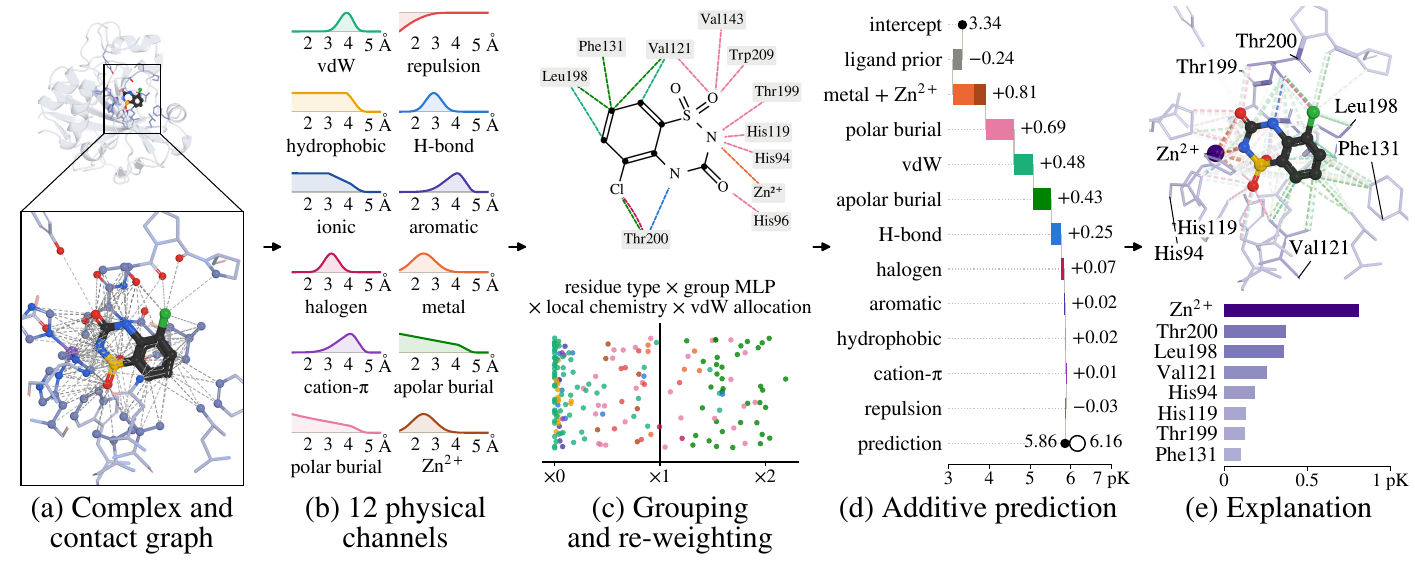}
    \vspace{-6mm}
    \caption{\textsc{Pact} on test complex 6UGP (carbonic anhydrase II).
    Atom pairs within $5\,\text{\AA}$ (a) are scored by twelve interaction
    channels (b), pooled into ligand-atom--residue groups and re-weighted by
    bounded local corrections (c). The contributions add up to the prediction
    (d; open circle: measured) and give each residue an exact share in pK (e;
    line opacity $\propto \sqrt{|\mathrm{pK}|}$).}
    \label{fig:architecture}
\end{figure}
Each label is $\mathrm{pK}=-\log_{10}(K/1\,\mathrm{M})$, where $K$ is an
experimentally measured binding constant ($K_\mathrm{d}$, $K_\mathrm{i}$ or
IC$_{50}$) recorded in PDBbind; a higher pK means tighter binding. Validation
and test labels use only $K_\mathrm{d}$ or $K_\mathrm{i}$
(Appendix~\ref{app:protocol}). One pK unit is roughly $1.36$~kcal\,mol$^{-1}$ of
binding free energy at room temperature, so contributions that add up in pK can
be read as additive energies. This is an approximation: PDBbind does not record
the measurement temperature, and IC$_{50}$ also depends on how the experiment
was run. The decomposition is still a modeling choice:
solvation and entropy are not pairwise, so we decompose the model's estimate,
not the thermodynamics of binding. Writing the prediction as a sum fixes how
affinity is split over contacts, not whether the split can be trusted. An
exactly additive decomposition can still disagree with what removing a contact
does, so we measure that agreement rather than assume it
(Section~\ref{sec:results-interventions}).

\begin{equation}
\begin{aligned}
\widehat y(x)&=b+G(x)+\sum_{g\in\mathcal G(x)}\sum_{c=1}^{12}\sigma_y w_c B_{gc}\ell_{gc}\alpha_{gc}(1+q_{gc}),
\quad w_c=\operatorname{softplus}(v_c).
\end{aligned}
\label{eq:pact}
\end{equation}
All terms are reported in pK ($\sigma_y$ converts from standardized training
units), and larger values mean stronger binding. Steric repulsion has a
negative basis and all other channels nonnegative ones. The channel names label
model components, not independent physical energies.
Each channel carries one unconstrained learned scalar $v_c$, so the global
channel coefficient $w_c$ is positive by construction and cannot flip a
channel's sign. The local coefficient $\ell_{gc}\in[0,2]$ adjusts strength using ligand-atom
and residue chemistry. A small network computes a bounded update
$1+q_{gc}\in[0.75,1.25]$ from all channels of the same group, so one
interaction can modulate another, but no information passes between groups.
Context can thus change how strong a contribution is, but not where it can
occur. SEAL, an interpretable graph network for molecular property prediction,
uses the same idea: it limits message passing between molecular fragments so
that each fragment's contribution reflects that fragment and not the rest of
the molecule \citep{musial2025seal}.

For van der Waals attraction, the groups sharing a ligand atom compete through
a sparsemax allocation $\alpha_{gc}$ that can also leave part of the mass
unassigned, so one atom cannot collect attraction from every nearby residue.
Other channels use $\alpha_{gc}=1$. All multipliers are nonnegative, so context
can weaken or silence a contribution but never reverse its sign. Bounding the
multipliers does not by itself make the explanations robust or reproducible;
we test both in Section~\ref{sec:results}.

A separate ligand-level term $G$, bounded by $0.3\sigma_y$, captures size,
flexibility, composition and charge, so these global effects are not attributed
to individual contacts. Residue and fragment explanations are sums of the
corresponding per-group channel contributions; together with $b$ and $G$ they add up exactly to the
prediction. Appendix~\ref{app:architecture} gives the parameterization of each
factor.

\subsection{Training and attribution regularization}
\label{sec:learning}

The loss combines a sequence-weighted squared error, a pairwise ranking term
and two regularizers on the attributions, which make the explanation locally
faithful and stable during training \citep{alvarezmelis2018towards}:
\begin{equation}
L=L_{\mathrm{aff}}+0.2L_{\mathrm{rank}}
+\lambda_{\mathrm{local}}L_{\mathrm{local}}
+\lambda_{\mathrm{transport}}L_{\mathrm{transport}}.
\label{eq:pact-regularizers}
\end{equation}
Additivity alone does not stop the context factors from reweighting
interactions arbitrarily. The local term makes each contribution's effective
coefficient match the model's sensitivity to that contribution's basis,
differentiating through the group update and the allocation only. The
transport term keeps these coefficients stable when atoms are jittered by
$0.05\,\text{\AA}$, while still letting contributions follow their bases.
Neither term uses measured interaction energies.

We standardize targets using training statistics and optimize with AdamW
(learning rate $10^{-3}$, batch size 32). Checkpoints are selected by validation
sequence-balanced RMSE with early stopping. Formal regularizer definitions,
weights, perturbation caching, and remaining settings are in
Appendix~\ref{app:training}.

\section{Experimental Setup}
\label{sec:setup}

We evaluate whether the structured predictor remains competitive
and whether its contributions support reliable interpretation.
The explanation experiments assess properties that do not
follow from additivity alone: reproducibility across retraining,
agreement with model interventions, and correspondence with
chemical interactions.

\subsection{Datasets and predictive baselines}
\label{sec:predictive-setup}

We use LP-PDBbind~\citep{li2026leakproof} under its recommended protocol:
the training split is filtered to the CL1 cleanliness level and the
validation and test splits to the stricter CL2, and covalent complexes are excluded
throughout. This yields 7,393 training, 958 validation, and 2,171 test
complexes.
BDB2020+, EGFR, and Mpro provide external evaluations.
For the CASF-2016 column of Table~\ref{tab:prediction}, models are instead
trained under the CleanSplit protocol \citep{graber2025resolving} and evaluated
on the 144-complex independent CASF-2016 subset.
We report RMSE, Pearson correlation, and Spearman correlation on LP-PDBbind,
and Pearson correlation on the independent CASF subset and external datasets.

Baselines are selected to cover both predictive alternatives
and relevant explanation mechanisms. RF-Score provides a
simple scoring reference~\citep{ballester2010machine};
SchNet, EGNN, IGN, and GIGN represent geometric neural
predictors~\citep{schutt2017schnet,satorras2021egnn,
jiang2021ign,yang2023gign}. PIGNet2 and GRIPHIN incorporate
chemical structure into neural scoring
\citep{moon2024pignet2,rose2026griphin}, while CENsible
provides a direct comparison with context-dependent weights
over named scoring terms~\citep{bhatt2024censible}.
LINKER and CheapNet provide interaction-attention comparisons
\citep{pham2025linker,lim2025cheapnet}.
Size-based predictors test how much performance
can be obtained without modeling protein--ligand contacts.

Each model is trained with six seeds and selected on validation data;
Appendix~\ref{app:protocol} lists seeds and cohorts, and
Appendix~\ref{app:reproduction} the reproduction protocol.

\subsection{Explanation evaluation}
\label{sec:explanation-evaluation}

We ask three questions of an intrinsic explanation: (1) does retraining
reproduce the signed contributions? (2) do the contributions match the change
in output when contacts are removed? (3) do the channels carry chemical
information beyond their predefined bases? Residues are ranked by absolute
contribution, while numerical comparisons keep the sign. Attention weights are
never treated as contributions; where a baseline provides them, we use them
only as an alternative ranking (Appendix~\ref{app:residue-removal}).

For reproducibility, we compare the five highest-ranked residues across
retrained models (overlap and exact agreement) and the spread of the signed
contributions: the first tells whether the ranking is stable, the second
whether the values are. Small rigid displacements of the ligand probe
sensitivity to geometry.

Interventions test whether the highest-ranked contacts matter to the model
\citep{hama2023deletion}: we remove the contacts of the selected residues,
recompute the score at fixed coordinates, and compare with removing the nearest
or randomly chosen residues. Because the contributions are in pK, we can also
compare each assigned contribution with the observed change in the prediction.
Preservation tests, which keep only the selected contacts, are defined in
Appendix~\ref{app:selection-nulls}.

Chemical agreement is measured against ProLIF interaction annotations
\citep{bouysset2021prolif}, with distance and the untrained chemical bases as
controls. ProLIF records whether an interaction is present, not how much it
contributes.

\subsection{Ablations}
\label{sec:ablations}

We report two sets of ablations. The coefficient ladder adds the multipliers
one at a time: global channel weights only, then the per-group local
coefficient, then the full model. The constraint study removes one restriction
at a time: nonnegative channel weights, a sign-preserving local coefficient,
and the rule that every learned factor multiplies a named basis (tested by
adding free-form terms). Details are in Appendix~\ref{app:coefficient-ladder}.

\section{Results}
\label{sec:results}

Where repeated measurements are available, results report mean $\pm$ standard
deviation across seeds. X denotes an unavailable result, -- an undefined or
inapplicable comparison. Bold and underline mark the best and second-best mean,
ranked on unrounded values, within the comparison each table specifies,
highlighting does not imply statistical significance.

\subsection{Predictive performance}
\label{sec:results-prediction}

\textsc{Pact} reaches $1.504\pm0.005$ pK RMSE and a concordance index of
$0.694\pm0.001$, matching IGN and CheapNet while retaining an explicit chemical
decomposition (Table~\ref{tab:prediction}). On
the independent CASF-2016 subset, \textsc{Pact} reaches $r=0.795$, close to
RF-Score ($0.794$) and behind CheapNet ($0.831$); ligand size alone already
gives $0.632$, so this column says little about generalization. \textsc{Pact}
is also small, with 4,784 trained parameters against $10^5$--$10^8$ for the
neural baselines (Appendix~\ref{app:model-size}). Transfer to external sets is
weaker. On BDB2020+ \textsc{Pact} reaches $r=0.379$, lower than every baseline
tested there except SchNet, but on Mpro it is second after RF-Score ($r=0.582$;
Appendix~\ref{app:predictive-results}).

\begin{table}[t]
    \centering
    \small
    \setlength{\tabcolsep}{3pt}
    \caption{Predictive performance. LP-PDBbind: mean $\pm$ SD over seeds on the 2,133 test
    complexes that every model except PIGNet2 could score (Appendices~\ref{app:protocol} and~\ref{app:baseline-reproduction}). All models are retrained on the LP-PDBbind training split with their published
hyperparameters and the selection rules from
Appendix~\ref{app:baseline-reproduction}. CASF: Pearson $r$ on the 144-complex independent
    subset, $\pm$ across CleanSplit folds. Appendix~\ref{app:predictive-results}.}
    \label{tab:prediction}
    \begin{tabular}{@{}lccccc@{}}
        \toprule
        & \multicolumn{4}{c}{LP-PDBbind} & CASF-2016 indep. \\
        \cmidrule(lr){2-5}\cmidrule(l){6-6}
        Model & RMSE $\downarrow$ & $r$ $\uparrow$ & $\rho$ $\uparrow$ & CI $\uparrow$ & $r$ $\uparrow$ \\
        \midrule
        Ligand-size control & 1.689 & 0.459 & 0.421 & 0.644 & 0.632 \\
        RF-Score & $1.526 \pm 0.002$ & $0.579 \pm 0.001$ & $0.544 \pm 0.001$ & $0.691\pm0.001$ & $0.794\pm0.005$ \\
        SchNet & $1.571 \pm 0.041$ & $0.529 \pm 0.021$ & $0.498 \pm 0.019$ & $0.674\pm0.007$ & $0.756\pm0.040$ \\
        EGNN & $1.639 \pm 0.078$ & $0.498 \pm 0.044$ & $0.447 \pm 0.044$ & $0.656\pm0.015$ & $0.771\pm0.054$ \\
        IGN & \second{1.510}$\,\pm\,0.016$ & $0.580 \pm 0.013$ & $0.541 \pm 0.013$ & $0.689\pm0.005$ & $0.702\pm0.016$ \\
        GIGN & $1.617 \pm 0.059$ & $0.532 \pm 0.036$ & $0.495 \pm 0.040$ & $0.673\pm0.014$ & $0.759\pm0.014$ \\
        PIGNet2 & $1.764 \pm 0.025$ & $0.515 \pm 0.021$ & $0.521 \pm 0.023$ & $0.681\pm0.009$ & $0.734\pm0.018$ \\
        GRIPHIN & $1.659\pm0.112$ & $0.515\pm0.045$ & $0.471\pm0.042$ & $0.664\pm0.015$ & X \\
        CENsible & $1.586 \pm 0.011$ & \second{0.588}$\,\pm\,0.004$ & $0.548 \pm 0.003$ & $0.692\pm0.001$ & $0.770\pm0.005$ \\
        LINKER & $1.608\pm0.011$ & $0.489\pm0.009$ & $0.484\pm0.015$ & $0.667\pm0.005$ & X \\
        CheapNet & $1.518 \pm 0.050$ & \best{0.592}$\,\pm\,0.021$ & \best{0.557}$\,\pm\,0.022$ & \best{0.696}$\,\pm\,0.009$ & \best{0.831}$\,\pm\,0.003$ \\
        \midrule
        \textsc{Pact} & \best{1.504}$\,\pm\,0.005$ & $0.584 \pm 0.001$ & \second{0.553}$\,\pm\,0.002$ & \second{0.694}$\,\pm\,0.001$ & \second{0.795}$\,\pm\,0.003$ \\
        \bottomrule
    \end{tabular}
\end{table}

\subsection{Reproducibility and geometric sensitivity}
\label{sec:results-stability}

Retrained \textsc{Pact} models select the same residues and assign them nearly
the same values (Table~\ref{tab:stability}): the top five residues are
identical in $83.4\%$ of seed pairs and overlap by $96.6\%$ on average, and the
signed contributions vary by $0.0062$~pK across seeds. Each baseline row
evaluates a model together with its explanation method (usually occlusion), not
the architecture alone.

\begin{table}[t]
    \centering
    \small
    \setlength{\tabcolsep}{4pt}
    \caption{Explanation reproducibility and geometric sensitivity. Exact@5 and
    Overlap@5 are agreement across seed pairs; SD is the mean cross-seed standard
    deviation of signed residue contributions, in pK. Perturbation columns apply a
    $0.10\,\text{\AA}$ RMS rigid-body ligand displacement.
    Appendix~\ref{app:stability}.}
    \label{tab:stability}
    \begin{tabular}{@{}lccccc@{}}
        \toprule
        & \multicolumn{3}{c}{Across retraining} & \multicolumn{2}{c}{Rigid-body perturbation} \\
        \cmidrule(lr){2-4}\cmidrule(l){5-6}
        Model & Exact@5 $\uparrow$ & Overlap@5 $\uparrow$ & SD $\downarrow$ & $|\Delta\widehat{y}|$ $\downarrow$ & Exact@5 $\uparrow$ \\
        \midrule
        RF-Score & 0.104 & 0.592 & 0.0407 & \second{0.0286} & 0.203 \\
        SchNet & 0.019 & 0.538 & 0.1499 & 0.1107 & 0.376 \\
        EGNN & 0.019 & 0.537 & 0.1425 & 0.1416 & 0.291 \\
        IGN & 0.061 & 0.629 & 0.1187 & 0.0664 & 0.685 \\
        GIGN & 0.054 & 0.596 & 0.1473 & 0.1285 & 0.416 \\
        PIGNet2 & \second{0.579} & \second{0.907} & \second{0.0233} & 0.0919 & \second{0.752} \\
        CheapNet & 0.036 & 0.593 & 0.1196 & 0.1676 & 0.345 \\
        \midrule
        \textsc{Pact} & \best{0.834} & \best{0.966} & \best{0.0062} & \best{0.0270}$\,\pm\,0.0004$
        & \best{0.788}$\,\pm\,0.006$ \\
        \bottomrule
    \end{tabular}
\end{table}

The explanations are also stable under small changes in geometry. After a rigid
displacement of the ligand by $0.10\,\text{\AA}$ RMS, \textsc{Pact} keeps the
same top five residues in $78.8\pm0.6\%$ of cases, and the prediction changes
by $0.0270\pm0.0004$~pK on average. Pure translation gives almost the same
result ($80.2\pm1.4\%$, $0.0271\pm0.0003$~pK), so adding rotation makes no
difference.

\subsection{Intervention behavior}
\label{sec:results-interventions}

Because \textsc{Pact}'s contributions are in pK, they can be checked directly
against the model: we remove a residue's contacts, recompute the score at fixed
coordinates, and compare the change with the assigned contribution. Over
removals of $k\in\{1,3,5,8\}$ residues, \textsc{Pact}'s contributions differ
from the observed change by $0.191\pm0.013$~pK on average, with a regression
slope of $0.9139\pm0.0025$ and the correct sign in all 999 interventions for
every seed (Table~\ref{tab:interventions}). The next-best discrepancy is $1.7$
times larger, and the next-best slope is $0.13$ further from one.

This is not because \textsc{Pact}'s removal effects are small: at
$1.114\pm0.018$~pK they are mid-range for the table. Relative to the effect
size, \textsc{Pact}'s error is $17.2\pm1.0\%$, against $23.5\%$ for the
next-best model. RF-Score's small discrepancy ($0.323$~pK) is $70\%$ of its
effect ($0.461$~pK), and LINKER's ($0.0037$~pK) comes with a top-five effect of
only $0.0588$~pK (Appendix~\ref{app:linker-removal}).

\begin{table}[t]
    \centering
    \small
    \setlength{\tabcolsep}{4pt}
    \caption{Contribution--effect agreement under residue removal, pooled over
    $k\in\{1,3,5,8\}$. Discrepancy is the mean absolute difference between
    assigned contribution and observed effect in pK, relative divides it by the
    preceding column, and sign agreement is the fraction sharing a sign. Some models are excluded for the reasons given in
    Appendix~\ref{app:interventions}.}
    \label{tab:interventions}
    \begin{tabular}{@{}lccccc@{}}
        \toprule
        Model & Mean $|$effect$|$ (pK) & Discrepancy (pK) $\downarrow$
        & Relative $\downarrow$ & Slope (target 1) & Sign agr.\ $\uparrow$ \\
        \midrule
        RF-Score & 0.461 & \second{0.323} & 0.701 & 0.410 & 0.890 \\
        CheapNet & 1.370 & 0.328 & 0.239 & \second{0.780} & 0.973 \\
        EGNN & 1.247 & 0.342 & 0.274 & 0.654 & 0.972 \\
        IGN & 1.942 & 0.457 & \second{0.235} & 0.763 & \second{0.999} \\
        SchNet & 1.123 & 0.634 & 0.565 & 0.460 & 0.955 \\
        GIGN & 1.110 & 0.938 & 0.845 & 0.371 & 0.910 \\
        \midrule
        PIGNet2 & 1.171 & 0.891 & 0.761 & 0.694 & 0.928 \\
        \textsc{Pact} & $1.114\pm0.018$ & \best{0.191}$\,\pm\,0.013$
        & \best{0.172}$\,\pm\,0.010$ & \best{0.9139}$\,\pm\,0.0025$
        & \best{1.000} \\
        \bottomrule
    \end{tabular}
\end{table}

\begin{wraptable}{r}{0.5\linewidth}
    \centering
    \small
    \setlength{\tabcolsep}{4pt}
    \caption{AUROC against ProLIF annotations on 62,552 ligand-atom--residue
    candidate pairs from 600 complexes. Distance ranks by proximity.
    Appendix~\ref{app:chemical-agreement}.}
    \label{tab:chemical-agreement}
    \begin{tabular}{@{}lccc@{}}
        \toprule
        Interaction & \textsc{Pact} & PIGNet2 & Distance \\
        \midrule
        Aromatic & \best{0.972} & -- & \second{0.637} \\
        Cation--aromatic & \best{0.967} & -- & \second{0.636} \\
        Halogen & \second{0.9327} & -- & \best{0.9334} \\
        Hydrogen bond & 0.844 & \second{0.963} & \best{0.979} \\
        Hydrophobic & \second{0.910} & \best{0.963} & 0.659 \\
        Metal & \best{0.9996} & 0.9828 & \second{0.9982} \\
        Van der Waals & \second{0.734} & 0.686 & \best{0.946} \\
        \bottomrule
    \end{tabular}
\end{wraptable}

If anything, the comparison favors the baselines above the rule: six of the
seven rank residues by their own measured deletion effects, so their agreement
at $k=1$ is exact by construction. PIGNet2 is the most informative comparison,
because it is the only other model whose contributions are not derived from
deletions. Its per-pair energies sum to the prediction to $4\cdot10^{-6}$~pK,
yet removing pairs changes the prediction by a different amount: it prices each
selection at about $1.7$ times what removing it actually changes, with a slope
of $0.694$ against \textsc{Pact}'s $0.914$. An exact sum is therefore not
enough: the contributions must also match what happens when contacts are
removed.

Rankings differ much less between methods. Removing \textsc{Pact}'s five
highest-ranked residues changes the prediction $1.534\pm0.007$ times as much as
removing the five nearest, and \textsc{Pact} beats this proximity baseline for
every $k$. Ranking \textsc{Pact}'s residues by occlusion instead gives almost
the same ratio ($1.524\pm0.008$), although it changes the discrepancy
(Appendices~\ref{app:selection-nulls} and~\ref{app:ranking-rules}). The methods
thus differ in the values they assign, not in which residues they rank first.

\begin{figure}[t]
    \centering
    \includegraphics[width=\linewidth]{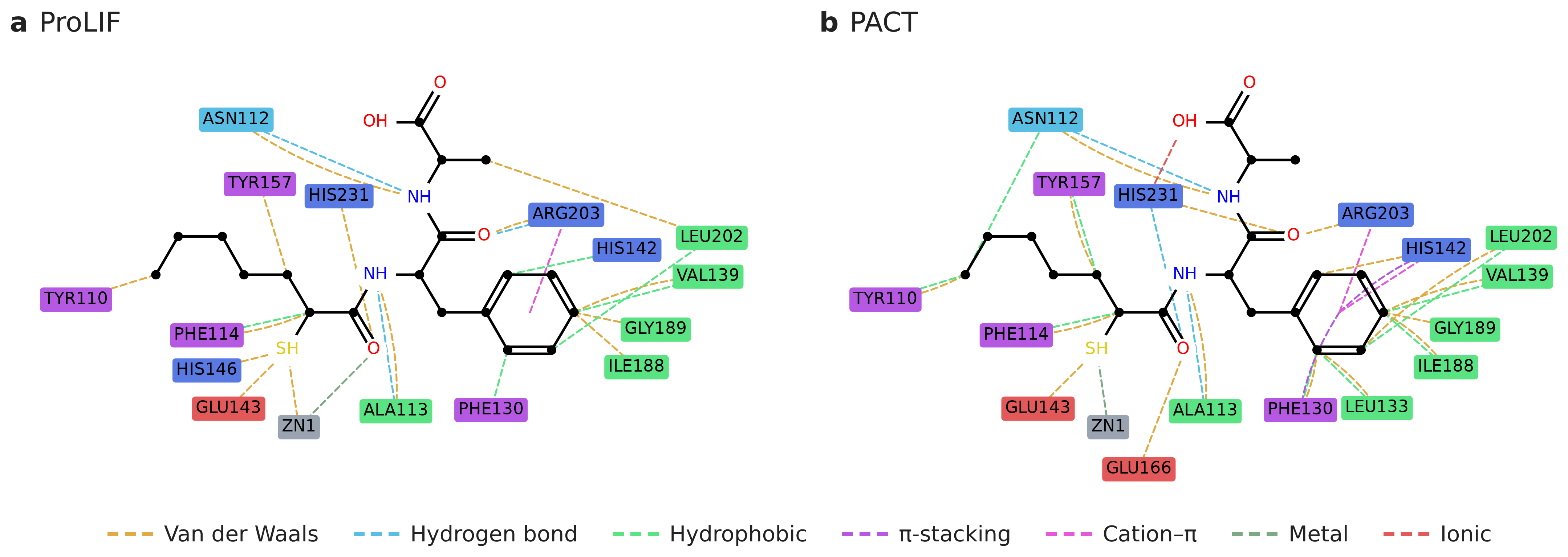}
    \caption{Thermolysin--thiol inhibitor contacts (PDB 1QF1, test set) from
    (a)~ProLIF and (b)~\textsc{Pact}.}
    \label{fig:chemical-agreement}
\end{figure}
\subsection{Chemical agreement}
\label{sec:results-chemistry}

\textsc{Pact}'s channels agree well with ProLIF annotations of the same
interactions (Table~\ref{tab:chemical-agreement}; example in
Figure~\ref{fig:chemical-agreement}), with AUROC above $0.9$ for aromatic,
cation--aromatic, halogen, hydrophobic and metal contacts. ProLIF is a standard
detector, not ground truth, so this is only a consistency check.

Agreement depends on the interaction: distance alone ranks hydrogen bonds and
van der Waals contacts better, and PIGNet2 does better on hydrogen bonds and
hydrophobic contacts. Much of the agreement is already present in the untrained
chemical bases (Appendix~\ref{app:chemical-agreement}). When poses change,
however, six of eight channels track the recovery of their own interaction
class better than the total score or the contact count
(Appendix~\ref{app:interaction-recovery}). On two published lead-optimization programs, held out from training, the per-residue
contributions follow the medicinal chemists' own account of which groups matter (Appendix~\ref{app:design-cases}).

\subsection{Correspondence with MM/PBSA interaction energies}
\label{sec:results-energies}

\textsc{Pact}'s contributions are expressed in pK and are fitted to affinity alone, never to
interaction energies. We test them directly against PLAS-20k~\citep{korlepara2024plas20k}, which reports
MM/PBSA components from molecular dynamics for 19,500 PDBbind complexes: gas-phase van der Waals
(VDWAALS) and electrostatics (EEL), polar solvation (EPB) and nonpolar solvation (ENPOLAR). Of our
2,171 test complexes, 990 appear in that dataset and 888 carry identical component values in its
current and superseded releases. Those 888 form the cohort. We assigned each of the twelve channels
to one component before computing any correlation (Appendix~\ref{app:energy-agreement}), and report
the signed Spearman $\rho$ between the six-seed mean group total and its component.

Both quantities scale with the size of the complex, so we report partial correlations holding
contact count and heavy-atom count fixed beside the raw values, and read the partials as the result.

All four pairings carry their expected sign, and each retains it under either size control alone and
under both together, with $p < 10^{-3}$ throughout (Table~\ref{tab:mmpbsa}). The four differ in
strength for a structural reason: EEL is matched here by the hydrogen-bond channel almost alone,
since the metal, zinc, halogen and ionic channels are inactive in 97.2, 99.1, 84.7 and 69.6 percent
of these complexes.

\begin{table}[t]
\centering\small
\setlength{\tabcolsep}{6pt}
\renewcommand{\arraystretch}{1.08}
\caption{Signed Spearman $\rho$ between each MM/PBSA component of PLAS-20k and the \textsc{Pact}
channel group assigned to it, over the 888-complex cohort. ``Size-controlled''
is the partial correlation holding contact count and heavy-atom count fixed. Favorable
contributions are positive in pK and negative in kcal/mol, so a negative $\rho$ is the expected sign
for the three attractive components and a positive $\rho$ for the polar-solvation penalty. Every
entry satisfies $p < 10^{-3}$.}
\label{tab:mmpbsa}
\begin{tabular}{@{}llrr@{}}
\toprule
Component & \textsc{Pact} channel group & $\rho$ & Size-controlled $\rho$ \\
\midrule
VDWAALS & vdW, repulsion, aromatic       & $-0.779$ & $-0.504$ \\
ENPOLAR & hydrophobic, apolar burial     & $-0.595$ & $-0.406$ \\
EPB     & polar burial                   & $+0.459$ & $+0.400$ \\
EEL     & six directional polar channels & $-0.220$ & $-0.124$ \\

\bottomrule
\end{tabular}
\end{table}

MM/PBSA carries no entropy term and averages over a trajectory, while \textsc{Pact} scores the
deposited pose, so the two quantities are computed from different information about the same
complex. The correspondence holds across that gap: the terms \textsc{Pact} names after physical
interactions move with the matching force-field components, in the expected direction, and do so
for reasons that survive controlling for size.

\subsection{Architectural ablations}
\label{sec:results-ablations}

Most of the accuracy gain comes from the per-group local coefficient, which
lowers RMSE from $1.579$ to $1.513$~pK; the contact multiplier and group update
add a further $0.005$~pK (Table~\ref{tab:ablations}). The model with global
weights only is the most reproducible, so accuracy and reproducibility trade off
along the ladder.

\begin{wrapfigure}{r}{0.4\linewidth}
    \centering
    \includegraphics[width=\linewidth]{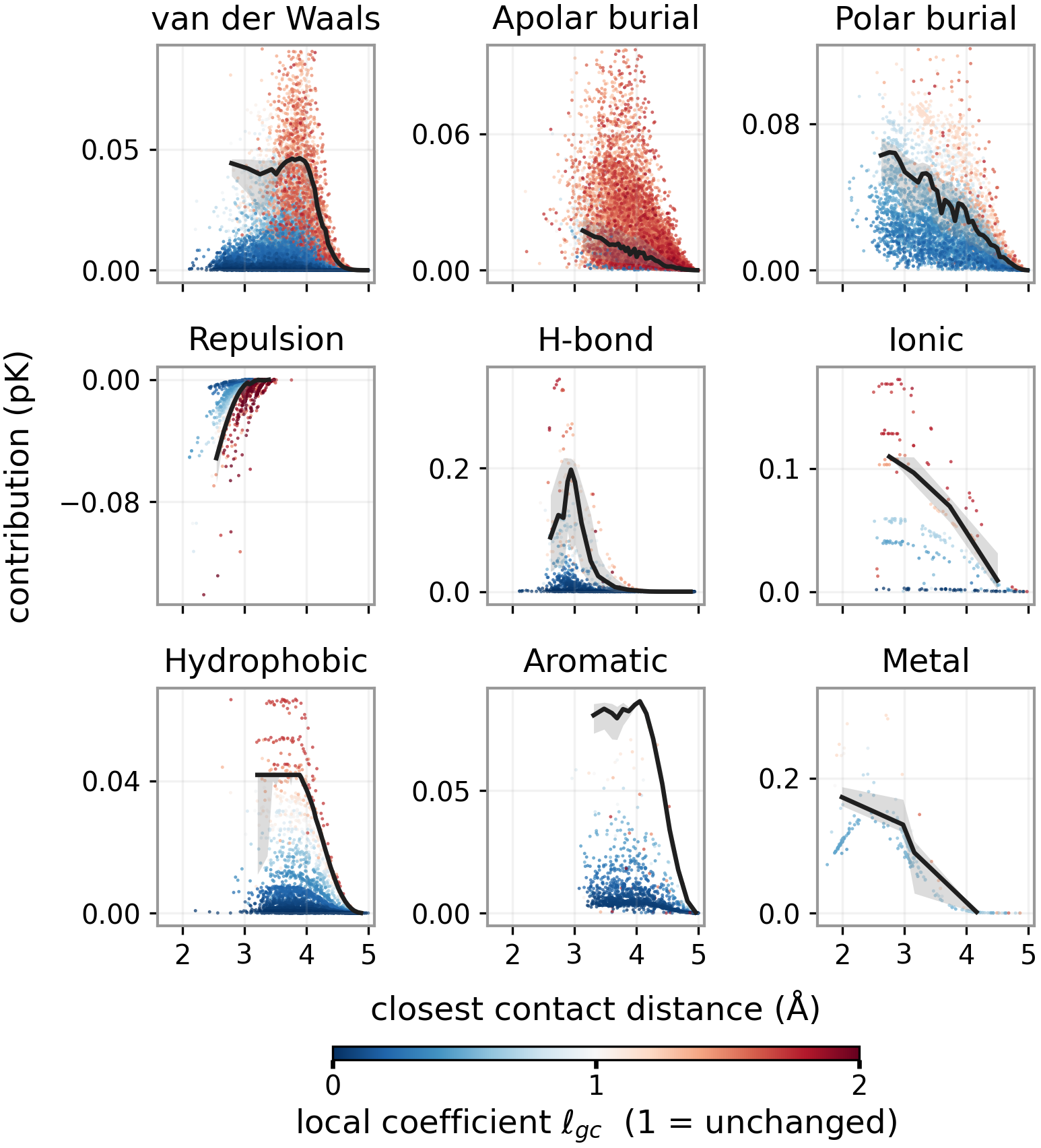}
    \caption{Contributions against contact distance.}
    \label{fig:channel-correction-main}
\end{wrapfigure}
Relaxing the constraints mainly costs reproducibility. Signed channel weights
give the lowest RMSE we measured ($1.4925$~pK), but lower top-five agreement
from $0.834$ to $0.636$ and more than double the cross-seed variability.
Free-form terms outside the named channels lower agreement to $0.666$ and
$0.603$ and do not improve RMSE. Letting the local coefficient reverse a basis
lowers agreement to $0.792$ without improving RMSE.
Appendix~\ref{app:coefficient-ladder} reports the width ladders, component
removals, and the fidelity evaluation of the attribution objectives.

Figure~\ref{fig:channel-correction-main} shows how the local coefficient is
applied. Each point is one contact's final contribution, colored by
$\ell_{gc}$; the line is the contribution without context (basis times channel
weight). The coefficient varies between contacts at the same distance in the
same channel, amplifying some and damping others, which a channel average would
hide. Its typical size depends on the channel: the median is $1.32$ for apolar
burial and $0.74$ for van der Waals attraction, but only $0.08$ for hydrophobic
and $0.09$ for aromatic contacts, which the model effectively switches off.
Appendix~\ref{app:local-correction} shows all twelve channels.

\begin{table}[t]
\centering\small
\setlength{\tabcolsep}{4pt}
\caption{Ablations on all 2,171 test complexes, six seeds, so the \textsc{Pact} row differs slightly from Table~\ref{tab:prediction} (2,133 complexes). RMSE is mean $\pm$ SD. Exact@5 and contribution SD are agreement across seed pairs. Each constraint row relaxes one setting, except the last, which combines two.}
\label{tab:ablations}
\begin{tabular}{@{}lcccc@{}}
\toprule
Configuration & RMSE $\downarrow$ & Pearson $r$ $\uparrow$
& Exact@5 $\uparrow$ & SD (pK) $\downarrow$ \\
\midrule
\multicolumn{5}{@{}l}{\emph{Coefficient ladder}}\\
Global weights + allocation & $1.5793\pm0.0041$ & 0.5383 & \best{0.9138} & \best{0.00299} \\
\quad + local coefficient & $1.5131\pm0.0050$ & 0.5798 & 0.8322 & 0.00613 \\
\textsc{Pact}               & $1.5084\pm0.0052$ & \second{0.5828} & 0.8343 & 0.00620 \\
\midrule
\multicolumn{5}{@{}l}{\emph{Constraints relaxed}}\\
Signed channel weights & \best{1.4925}$\pm$0.0050 & \best{0.5860} & 0.6365 & 0.01329 \\
$\ell$ may reverse sign & $1.5159\pm0.0064$ & 0.5745 & 0.7919 & 0.00716 \\
$+$ free-form ligand term & $1.5267\pm0.0121$ & 0.5627 & 0.6660 & 0.00977 \\
$+$ two free-form terms & $1.5189\pm0.0068$ & 0.5672 & 0.6028 & 0.01281 \\
\bottomrule
\end{tabular}
\end{table}

\section{Discussion and limitations}
\label{sec:discussion}

\textsc{Pact}'s explanations are faithful to the model in three measurable
ways: they add up exactly to the prediction, they survive retraining, and they
match the effect of removing contacts. Only the first follows from the additive
form. The other two are measured, and the ablations of
Table~\ref{tab:ablations} show why that matters: the sum and the accuracy hold
while the explanations move. The contributions are not an energy decomposition
of binding: the channels are components of a model fitted to affinity, and
solvation, entropy and induced fit are not pairwise. Much of the agreement with
ProLIF is also already present in the untrained bases
(Appendix~\ref{app:chemical-agreement}). The channel groups do correlate with
the matching MM/PBSA components in the expected direction, and the dispersion
and apolar-burial groups do so moderately once complex size is controlled
(Section~\ref{sec:results-energies}), but that is a consistency check against
one approximate calculation on a different pose, not evidence that a
contribution is an interaction energy; the electrostatic pairing is weak, and we
do not test whether a design decision taken from the contributions would be
correct. The contributions should therefore still be read as a chemically
labeled account of what the model computes, not as measured interaction
energies \citep{jacovi2020towards}.

The constraint ablations point to a lesson beyond affinity prediction. Relaxed
variants of \textsc{Pact} reach similar accuracy, yet their contributions change
much more between retrainings. Accuracy alone therefore does not fix the
explanation: the constraints choose among decompositions that fit the data
about equally well. Self-explaining models should report reproducibility and
intervention agreement alongside accuracy, because a lower loss can come from a
less stable decomposition.

We retrain every baseline on this split and select its checkpoint on this split's validation set, with the two upstream exceptions noted in
Appendix~\ref{app:baseline-reproduction}. We keep each method's published hyperparameters, and we searched no baseline's hyperparameters here. Table~\ref{tab:prediction} therefore compares
architectures under one common protocol, not each method at its best after equal split-specific tuning.

Several baselines were developed and tuned on other splits, and we run them
with their published settings, so their accuracy here is probably below their
best. Table~\ref{tab:prediction} therefore compares architectures under one
leakage-reduced protocol, not each method at its best. The explanation
comparison is more robust: ranking each baseline by its own attribution method
instead of occlusion leaves the conclusions unchanged
(Appendix~\ref{app:ranking-rules}). Path gradients rank slightly better than
occlusion for the geometric networks when several residues are removed
together, and attention ranks much worse for the two models that provide it, so
using occlusion does not disadvantage the baselines.

Two limitations apply to the explanation results. Contact removal changes the
model's input at fixed coordinates, so it ignores structural relaxation and
does not simulate a real molecular edit. Low cross-seed variability is
necessary but not sufficient, since a constant explanation would also have it
\citep{yeh2019infidelity}; we therefore interpret it together with the
intervention and chemical-agreement results.

\section{Conclusions}
\label{sec:conclusion}

We introduced \textsc{Pact}, an affinity model in which every contact-level
factor, including the bounded local corrections, rescales a named chemical
basis. This makes \textsc{Pact} interpretable without losing accuracy: it
matches the strongest baselines we evaluated on LP-PDBbind.
Additivity alone does not make its contributions trustworthy, so we measured
their reproducibility across retraining and agreement with interventions.
Relaxed variants show why: they keep their
accuracy but become much less reproducible. Being interpretable by design,
rather than explained post hoc, did not exempt \textsc{Pact}'s explanations
from testing, nor should it exempt other self-explaining models.

\subsection*{Acknowledgments}

This study was carried out within the ``AI-Based Virtual Screening Assistant'' project (LIDER15/0033/2024) funded by the National Center for Research and Development (Poland) under the LIDER XV program. This work was carried out as part of the RICA (Research Internships in Credible AI) fellowship program at the Jagiellonian Center for Artificial Intelligence (JCAI), Jagiellonian University, Kraków, Poland. The computations for this work were carried out using resources provided by the BIT Student Scientific Group (KN BIT) at AGH University of Krakow.

\subsection*{AI use statement}
In this work, we used generative AI tools to improve the clarity and English of the manuscript, assist in drafting and revising portions of the text, identify and analyze existing literature, and implement parts of the code. We did not use generative AI tools for other tasks requiring disclosure; the remaining required disclosure tasks are not applicable to this work. We reviewed all AI-assisted work. We take responsibility for the final content of this work, including text, claims, and artifacts produced with the aid of generative AI.

\subsection*{Ethics statement}
This study uses existing protein-ligand structure and affinity datasets and involves no human
participants or personal data. The model is intended to support the faithful evaluation of affinity
explanations, rather than deployment or drug generation.

\subsection*{Reproducibility statement}
We report the data splits, preprocessing, model configurations, baseline source revisions, and
evaluation procedures in the paper and appendix. Experiments were run on an AMD EPYC 7763 CPU with
two NVIDIA A4000 GPUs. The full code and instructions for reproducing the results are available at \url{https://github.com/gmum/pact}.

\bibliographystyle{arxiv}
\bibliography{references}

\clearpage
\appendix

\setcounter{figure}{0}
\setcounter{table}{0}
\renewcommand{\thefigure}{S\arabic{figure}}
\renewcommand{\thetable}{S\arabic{table}}
\renewcommand{\theHfigure}{S\arabic{figure}}
\renewcommand{\theHtable}{S\arabic{table}}
\numberwithin{equation}{section}

\newcommand{\pactpm}[2]{\ensuremath{#1\,{\scriptstyle\pm\,#2}}}

\section{Model specification and chemical motivation}
\label{app:model}

\textsc{Pact} first computes chemically defined interaction features and then learns how strongly they contribute to affinity. Distance functions describe candidate interactions, the predefined hydrogen-bond basis includes donor direction, and bounded contextual factors adjust interaction strength. We specify these steps below, followed by the training objectives. Interaction features are not themselves energies: their learned, scaled contributions are expressed in pK units.

\subsection{Molecular representation}
\label{app:representation}

The graph contains ligand heavy atoms, protein heavy atoms, and nearby metal ions. Whole residues within $6\,\text{\AA}$ of the ligand are retained, while scored ligand--protein contacts are restricted to $5\,\text{\AA}$ (Appendix~\ref{app:graph}). Water molecules are excluded. We use the supplied coordinates and chemical assignments without optimizing the structure or enumerating alternative protonation states.

Each atom has twelve features: heavy-atom degree, hydrogen count, formal charge, ring membership, aromaticity, partial charge, hydrogen-bond donor and acceptor indicators, hydrophobicity, positive and negative ionizability, and halogen identity. Ligand features are obtained with RDKit~\citep{rdkit}; protein features use residue templates and charge assignments for charged side chains.

Let $i$ denote a ligand atom and $j$ a protein atom or metal. Their center distance and surface separation are
\begin{equation}
d_{ij}=\|\mathbf p_i-\mathbf p_j\|_2,
\qquad
s_{ij}=d_{ij}-r_i-r_j,
\label{eq:app-distances}
\end{equation}
where $\mathbf p_i$ is the coordinate vector and $r_i$ is the van der Waals radius. Thus, $s_{ij}=0$ corresponds to touching nominal atomic surfaces, while $s_{ij}<0$ indicates overlap.

Chemical eligibility is determined before learning. For example, the hydrogen-bond channel requires a donor--acceptor pair, and the hydrophobic channel requires two hydrophobic atoms. Contextual adjustments multiply these bases, so they cannot create a nonzero contribution where the corresponding base is zero.

\subsection{Graph construction}
\label{app:graph}

Each complex is converted once into a graph, which is cached and reused for
training and evaluation. All 7,393 training, 958 validation and 2,171 test
complexes were converted without failure.

\paragraph{Input files.} The ligand is read from the PDBbind SDF file with
RDKit~\citep{rdkit} and the protein from the PDB file with
Biopython~\citep{cock2009biopython}, using the first model. Ligand hydrogens
are kept while the molecule is sanitized and its Gasteiger partial charges are
computed, and are then dropped, so every node is a heavy atom or a metal ion.
Coordinates are used as supplied and only translated to the ligand centroid;
no structure is minimized and no alternative protonation state is generated.

\paragraph{Ligand nodes.} Each ligand heavy atom receives the twelve features
of Appendix~\ref{app:representation}. Degree, hydrogen count, formal charge,
ring membership and aromaticity come from RDKit, the partial charge is the
Gasteiger charge clipped to $[-2,2]$, and the donor, acceptor, hydrophobe and
ionizable flags come from RDKit's base pharmacophore definitions. The halogen
flag marks Cl, Br and I. Bonds are kept with their RDKit bond order, and the
six ligand descriptors used by $G$ (Appendix~\ref{app:architecture}) are
computed from the same molecule.

\paragraph{Protein nodes.} Every heavy atom of a standard or modified amino
acid becomes a protein node. Its features are looked up by residue and atom
name in templates built with RDKit from G--X--G tripeptides, which fixes one
protonation state per residue type: Asp and Glu carboxylates are deprotonated,
Lys and Arg side chains are protonated, and histidine is neutral. Atoms without
a template entry, such as those of modified residues, get zero features, except
the C-terminal OXT oxygen, which has its own entry. Mg, Ca, Mn, Fe, Co, Ni, Cu
and Zn ions become metal nodes with a fixed feature vector of charge $+2$.
Water, cofactors and all other hetero groups are discarded.

\paragraph{Burial.} Buried areas are computed before the pocket is cut. For
each ligand atom, the Shrake--Rupley area in the isolated ligand minus its area
in the presence of all protein atoms and metal ions within $10\,\text{\AA}$
gives the buried area of Appendix~\ref{app:distance-functions}. Atoms flagged
as donor or acceptor contribute polar area and all others apolar area.
Discarded water and hetero groups do not occlude.

\paragraph{Pocket.} The pocket keeps every residue with at least one heavy atom
within $6\,\text{\AA}$ of a ligand atom, with all of its heavy atoms, so side
chains are never cut, and every metal ion within $3.6\,\text{\AA}$ of the
ligand.

\paragraph{Edges.} Three edge sets are stored. Ligand edges join bonded atoms,
and also any other ligand pairs closer than $2.5\,\text{\AA}$. Protein edges
join pocket atoms closer than $4.5\,\text{\AA}$. \textsc{Pact} uses these two
sets only to find covalent neighbors for the donor axes of
Appendix~\ref{app:geometry}: ligand bonds, and protein edges shorter than
$1.95\,\text{\AA}$. Contact edges join each ligand atom to every pocket atom
and metal ion within $5\,\text{\AA}$; the twelve channels are evaluated on
these contacts.

\paragraph{Groups and residue types.} Contacts are grouped by ligand atom and
residue into the ligand-atom--residue groups of
Appendix~\ref{app:architecture}. Each metal ion is its own residue, so its
contacts form separate groups. Each node also stores a residue type for the
contact multiplier: one of the twenty standard amino acids, one class shared by
modified residues and metal ions, or a ligand class. These are the 22 rows of
the residue-type table in Equation~\ref{eq:app-contact-context}.

\subsection{Distance functions and interaction bases}
\label{app:distance-functions}

Most channels use a Gaussian response or a decreasing ramp:
\begin{equation}
\phi(v;\mu,w)=\exp\!\left[-\left(\frac{v-\mu}{w}\right)^2\right],
\qquad
R(v;a,b)=\operatorname{clip}\!\left(\frac{b-v}{b-a},0,1\right).
\label{eq:app-radial-functions}
\end{equation}
The Gaussian emphasizes a distance range, while the ramp gives full response at short distances and decreases linearly to zero. The parameters in Table~\ref{tab:appendix-channels} are fixed model settings; they are not measured interaction energies.

The attraction, repulsion, and hydrophobic functions follow the general design of empirical scoring functions such as AutoDock Vina~\citep{trott2010autodock}. Gaussian attraction and quadratic overlap penalties offer inexpensive, nonsingular contact features. Our attraction center differs from Vina's original parameterization, and we do not include its second, broader attractive component. The analysis underlying Vinardo showed that numerous distant atom pairs can contribute substantially to such a broad term and motivated a revised short-range scoring function~\citep{quiroga2016vinardo}. These studies motivate the functional forms rather than establish our particular parameter values as optimal.

Every channel uses the same cutoff envelope:
\begin{equation}
E(d)=1-3t^2+2t^3,
\qquad
t=\operatorname{clip}\!\left(\frac{d-4\,\text{\AA}}{1\,\text{\AA}},0,1\right).
\label{eq:app-cutoff}
\end{equation}
The envelope is one up to $4\,\text{\AA}$ and reaches zero at $5\,\text{\AA}$. For contact $e=(i,j)$ and channel $c$, the base is $b_{ec}=E(d_{ij})f_c(i,j)$, where $f_c$ is the eligible response in Table~\ref{tab:appendix-channels}. Ineligible responses are zero.

\begin{table}[t]
\centering\small
\setlength{\tabcolsep}{4pt}
\renewcommand{\arraystretch}{1.12}
\caption{Interaction responses before the common cutoff and learned modifiers. Distance parameters are in \AA. $h_{ij}$ combines donor--acceptor eligibility with donor orientation. $S_i^{\mathrm{ap}}$ and $S_i^{\mathrm{pol}}$ are buried ligand-atom areas, and $o_{ij}$ is the pairwise occlusion fraction. Metal contacts activate only the metal and, where applicable, zinc channels.}
\label{tab:appendix-channels}
\begin{tabularx}{\linewidth}{@{}p{2.65cm}Xp{3.15cm}@{}}
\toprule
Channel & Eligible contacts & Response $f_c(i,j)$ \\
\midrule
van der Waals attraction & Ligand--protein atom pairs & $\phi(s_{ij};0.5,0.5)$ \\
Steric repulsion & Ligand--protein atom pairs & $-\max(-s_{ij},0)^2$ \\
Hydrophobic & Two hydrophobic atoms & $R(s_{ij};0.5,1.5)$ \\
Hydrogen bond & Donor--acceptor pairs & $h_{ij}\phi(d_{ij};2.9,0.55)$ \\
Ionic & Oppositely ionizable atoms & $R(d_{ij};3.0,5.0)$ \\
Aromatic proximity & Two aromatic atoms & $\phi(d_{ij};4.2,1.0)$ \\
Halogen--acceptor proximity & Ligand Cl, Br, or I with a protein acceptor & $\phi(s_{ij};-0.2,0.5)$ \\
Metal coordination & Eligible ligand atom with a metal & $\phi(d_{ij};2.4,0.8)$ \\
Cation--aromatic proximity & Cationic and aromatic atoms, in either orientation & $\phi(d_{ij};4.3,1.1)$ \\
Apolar burial & Ligand--protein atom pairs & $\dfrac{S_i^{\mathrm{ap}}}{20\,\text{\AA}^2}o_{ij}$ \\
Polar burial & Ligand--protein atom pairs & $\dfrac{S_i^{\mathrm{pol}}}{20\,\text{\AA}^2}o_{ij}$ \\
Zinc coordination & Eligible ligand atom with zinc & $\phi(d_{ij};2.4,0.8)$ \\
\bottomrule
\end{tabularx}
\end{table}

\begin{figure}[t]
\centering
\raisebox{-\height}{\includegraphics[width=\linewidth]{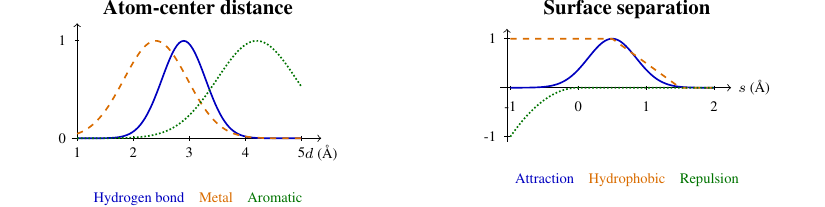}}
\caption{Representative interaction responses before eligibility, orientation, the common cutoff, and learned scaling. Curve heights are feature values rather than affinity contributions. Repulsion is negative because larger pK values indicate stronger binding.}
\label{fig:appendix-distance-functions}
\end{figure}

Figure~\ref{fig:appendix-distance-functions} plots representative responses. The ionic channel is a short-range feature between oppositely ionizable atoms, rather than a Coulomb potential. Aromatic and cation--aromatic bases describe eligible atom proximity, following the structural roles established for $\pi$-stacking~\citep{mcgaughey1998pi} and cation--$\pi$ interactions~\citep{gallivan1999cation}, with orientation refined separately. The halogen response favors slightly negative surface separations, consistent with observations of short halogen--acceptor contacts~\citep{auffinger2004halogen}. Since the active model does not apply a halogen-angle modifier, this channel is described as proximity rather than a complete halogen-bond potential.

Burial supplements pair distances with information about solvent exposure. For each ligand atom, we estimate solvent-accessible surface area in the isolated ligand and in the complex using the Shrake--Rupley method~\citep{shrake1973environment}, with a $1.4\,\text{\AA}$ probe, 128 surface points per atom, and a $10\,\text{\AA}$ protein shell:
\begin{equation}
S_i=\max\!\left(S_i^{\mathrm{free}}-S_i^{\mathrm{complex}},0\right),
\qquad
o_{ij}=\operatorname{clip}\!\left(\frac{h_{ij}^{\mathrm{cap}}}{2R_i},0,1\right),
\qquad
h_{ij}^{\mathrm{cap}}=R_i-\frac{d_{ij}^{2}+R_i^{2}-R_j^{2}}{2d_{ij}}.
\label{eq:app-burial}
\end{equation}
Here $R_i=r_i+1.4\,\text{\AA}$ is the probe-expanded radius. The buried area is assigned to polar or apolar features according to atom typing. The cap fraction associates it with individual contacts, following the motivation of pairwise accessible-area approximations~\citep{wodak1980analytical}. Overlapping caps are not partitioned into disjoint areas, so the contact values are descriptors rather than an exact surface-area decomposition. Both burial channels have nonnegative bases; polar burial is not an unsatisfied-polar or desolvation penalty.

\subsection{Hydrogen-bond direction and residue context}
\label{app:geometry}

Distance alone cannot distinguish favorable and unfavorable hydrogen-bond
arrangements. Orientation-dependent hydrogen-bond potentials have demonstrated
the value of angular information for recognizing compatible structures
\citep{kortemme2003simple,zheng2011hydrogen}. We therefore include a fixed
donor-direction factor in the hydrogen-bond basis.

For each atom, a local axis points opposite to the sum of unit vectors towards
its covalent heavy-atom neighbors. Let $\mathbf u_{ij}$ point from ligand atom
$i$ to protein atom $j$, and let $\mathbf v_i$ be the reconstructed axis. Its
directional response is
\begin{equation}
H_i(\mathbf u)=\operatorname{clip}\!\left(
\frac{\mathbf v_i^\top\mathbf u-\cos60^\circ}{\cos60^\circ},0,1\right),
\qquad
h_{ij}=\min\!\left(D_i A_j H_i(\mathbf u_{ij})+
A_i D_j H_j(-\mathbf u_{ij}),1\right),
\label{eq:app-hbond-direction}
\end{equation}
where $D_i$ and $A_i$ indicate donor and acceptor eligibility. The response is
one for alignment and zero at angles of $60^\circ$ or greater. If an axis cannot
be reconstructed, $H$ is set to one and only distance is considered. The
factor is only an approximation: it uses a heavy-atom axis in place of the
donor--hydrogen direction, not an explicit donor--hydrogen--acceptor angle.

Let $r(e)$ identify the residue type of contact $e$. The contact-level context
multiplier in \textsc{Pact} is
\begin{equation}
m_{ec}=1+0.25\tanh\!\left(t_{r(e),c}\right),
\label{eq:app-contact-context}
\end{equation}
where $t$ is a learned $22\times12$ residue-type table. Consequently,
$m_{ec}\in[0.75,1.25]$. It changes the strength of an eligible interaction
before pooling, but cannot activate an absent chemical basis or reverse its
sign.

\subsection{Metal coordination and zinc}
\label{app:zinc}

Metal eligibility includes ligand acceptors and nonpositively charged nitrogen, oxygen, or sulfur atoms. The latter condition covers potential coordinators missed by ordinary hydrogen-bond acceptor typing, although it can also admit unsuitable candidates. The broad response centered at $2.4\,\text{\AA}$ therefore represents coordination proximity rather than a preferred bond length shared by all metals.

Specialized metal scoring illustrates the limitations of distance-only treatment. AutoDock4Zn improved docking and affinity estimation by explicitly modeling zinc coordination geometry~\citep{santosmartins2014autodock4zn}. Binding can also involve protonation changes absent from a static contact graph. For carbonic-anhydrase inhibitors, experimental work identifies coupled protonation processes involving sulfonamide ligands and zinc-bound solvent~\citep{baronas2021structure}. A short zinc--ligand distance alone does not determine binding free energy.

The zinc base is the generic metal base restricted to zinc:
\begin{equation}
b_{e,\mathrm{Zn}}=b_{e,\mathrm{metal}}\,\mathbf{1}[Z_j=30].
\label{eq:app-zinc}
\end{equation}
Both channels can contribute to the same contact. The additional zinc term is nonnegative, providing an explicit zinc-specific adjustment while retaining shared metal information. These are overlapping model components, not two independent physical interactions.

Development analyses also identified a substantial shift in zinc-binding chemotypes from other metals. Its contribution should not be interpreted as a uniquely recovered zinc bond energy.

\subsection{Grouping, contextual coefficients, and prediction}
\label{app:architecture}

A group $g$ contains contacts between one ligand atom and one protein residue. We retain the strongest response within each channel, using the most negative response for steric repulsion. We distinguish the raw pooled bases $z_{gc}$ from the bases $B_{gc}$ after contact-level adjustment:
\begin{equation}
z_{gc}=\operatorname{pool}_{e\in g}(b_{ec}),
\qquad
B_{gc}=\operatorname{pool}_{e\in g}(m_{ec}b_{ec}),
\label{eq:app-pooling}
\end{equation}
where $\operatorname{pool}$ is maximum pooling except for repulsion, which uses minimum pooling. This reduces repeated counting within a residue without discarding ligand-atom identity.

The local chemistry vector $\mathbf x_g$ concatenates the ligand atom's features with a weighted average of the group's protein-atom features, weighted by the contact proximity weight
\begin{equation}
c_{ij}=E(d_{ij})\exp\!\left(-\frac{d_{ij}-4\,\text{\AA}}{1.5\,\text{\AA}}\right),
\qquad
C_g=\sum_{e\in g}c_{ij}.
\label{eq:app-proximity}
\end{equation}
The weight is one at the envelope plateau and decays with a $1.5\,\text{\AA}$ length scale; a weighted average is unchanged by the common factor, so only the decay length affects $\mathbf x_g$. A linear map gives the local chemistry multiplier, and a small neural network computes the group update from the group's raw interaction profile:
\begin{equation}
\ell_{gc}=1+\tanh(\mathbf x_g^\top\mathbf u_c),
\qquad
q_{gc}=0.25\tanh\!\left(\bigl[\mathrm{MLP}(\mathbf z_g)\bigr]_c\right).
\label{eq:app-group-context}
\end{equation}
Thus, $\ell_{gc}$ lies between zero and two, and the neural factor $1+q_{gc}$ lies between $0.75$ and $1.25$.

A single MLP is shared by all twelve channels: a linear map takes the group's twelve raw pooled bases and a constant to a 24-dimensional state, one residual block of two two-layer SiLU networks follows, and a linear readout returns all twelve corrections. Its weight and bias start at zero, so training begins at the fixed-coefficient scoring function. It sees only the channels of its own group, so no information passes between groups. It holds $4{,}188$ of the $4{,}784$ parameters (Table~\ref{tab:app-model-size}).

Van der Waals contributions also compete among the groups of one ligand atom:
\begin{equation}
u_g=\log C_g+\mathbf w_z^\top\mathbf z_g+\mathbf w_x^\top\mathbf x_i+b_u ,
\end{equation}
with $C_g$ the proximity mass of Equation~\ref{eq:app-proximity} and $\mathbf x_i$ the ligand atom's features. Sparsemax~\citep{martins2016sparsemax} on $\tfrac12\mathbf u$, against a null entry fixed at $u_0=0.5$, returns weights $\alpha_{g,\mathrm{vdW}}$ that sum to one and are exactly zero on losing groups; the null may take some, leaving it unassigned. Other channels use $\alpha_{gc}=1$. The neural update is local, but this allocation couples competing groups.

Targets are standardized as $y'=(y-\mu_y)/\sigma_y$ on the training set, and
\begin{equation}
a_{gc}=w_c B_{gc}\ell_{gc}\alpha_{gc}(1+q_{gc}),
\qquad w_c=\operatorname{softplus}(v_c),
\qquad f(x)=b_0+g(x)+\sum_{g,c}a_{gc}.
\label{eq:app-prediction}
\end{equation}
pK values follow as $\widehat y=\mu_y+\sigma_y f$, $A_{gc}=\sigma_y a_{gc}$, $b=\mu_y+\sigma_y b_0$ and $G=\sigma_y g$, the last two being the intercept and ligand correction of Equation~\ref{eq:pact}. Softplus weights and nonnegative multipliers preserve each base's sign.

The ligand correction is computed from six scaled descriptors $\mathbf v$ --- rotatable bonds$/10$, $\log(1+\text{heavy atoms})/4$, heteroatom fraction, aromatic fraction, net charge$/3$, $|$net charge$|/3$ ---
\begin{equation}
g(x)=\beta\tanh\bigl((\mathbf w_G^\top\mathbf v-c_0)/\beta\bigr),
\qquad \beta=0.3 ,
\end{equation}
with $c_0$ fixed by the initialization fit. It is bounded by $0.3$ standardized units and reported separately, which does not remove size dependence from the interaction contributions.

Residue and fragment explanations sum the matching $A_{gc}$. Atom-pair pictures split a group's contribution by absolute contextualized bases and proximity weights: the total is preserved, the parts are not independent removal effects. The ligand-atom--residue group is the primary unit of the decomposition.

\subsection{Training objectives}
\label{app:training}

The objective combines affinity regression, pairwise ranking and two attribution regularizers. All of them use standardized affinity units, so the training formulas stay separate from the pK values reported in explanations.

For a minibatch $\mathcal B$, let $\omega_n$ be inversely proportional to the number of training complexes that share example $n$'s protein sequence. The affinity loss is a weighted mean squared error,
\begin{equation}
L_{\mathrm{aff}}=\frac{\sum_{n\in\mathcal B}\omega_n\bigl(f(x_n)-y'_n\bigr)^2}{\sum_{n\in\mathcal B}\omega_n} .
\end{equation}
Computed from the training split and normalized inside each minibatch, they reduce the influence of sequences that appear often.

The ranking term pushes predictions to follow the observed order. Averaging over the ordered pairs $(n,m)$ of the minibatch, those with $y'_n>y'_m$,
\begin{equation}
L_{\mathrm{rank}}=\operatorname*{mean}_{y'_n>y'_m}\ \log\bigl[1+e^{-(f(x_n)-f(x_m))/T}\bigr],
\qquad T=0.25 .
\end{equation}
It is zero when no ordered pair exists, and uses every ordered pair, including pairs from different proteins, so it is not a matched-molecular-pair objective.

The two attribution terms regularize the explanation during learning~\citep{alvarezmelis2018towards}. For a group--channel entry, the effective coefficient relative to the raw pooled base is
\begin{equation}
\theta_{gc}(x)=a_{gc}(x)/z_{gc}(x) ,
\end{equation}
which absorbs the contact adjustment, the channel weight, the local chemistry factor, the allocation and the group update. An entry is \emph{active} when $|z_{gc}|>10^{-9}$; the rest are left out of both attribution losses.

The local term makes this coefficient agree with the prediction's sensitivity to the same pooled feature, averaged over the entries active across the minibatch:
\begin{equation}
L_{\mathrm{local}}=\operatorname*{mean}_{(g,c)\ \text{active}}\Bigl(\frac{\partial F(\mathbf z)}{\partial z_{gc}}-\theta_{gc}\Bigr)^2 .
\end{equation}
$F(\mathbf z)$ reconstructs the standardized interaction readout at the current example, holding the contact-adjustment ratios $B_{gc}/z_{gc}$, the local chemistry factors and the distance priors fixed while the group update and the allocation are recomputed from $\mathbf z$. This is the derivative the implementation takes: it constrains contextual repricing inside the group readout, not the model's full coordinate sensitivity. Gradients flow through both the sensitivity and the effective coefficients.

The transport term compares nearby geometries. We build $x'$ by perturbing every atomic coordinate with independent Gaussian noise of standard deviation $0.05\,\text{\AA}$, keeping the cached contact connectivity and buried areas and recomputing the distance-dependent responses, hydrogen-bond direction included. The original coefficients then meet the perturbed bases:
\begin{equation}
L_{\mathrm{transport}}=\operatorname*{mean}_{(g,c)\ \text{active in both}}\bigl[a_{gc}(x')-z_{gc}(x')\operatorname{stopgrad}\bigl(\theta_{gc}(x)\bigr)\bigr]^2 .
\end{equation}
The average runs over entries active in both geometries and is zero if there are none. $\operatorname{stopgrad}$ makes the original coefficient a fixed target. The reference therefore lets a contribution change when its basis changes, and penalizes only the extra change from moving the effective coefficient, weighted by the perturbed basis. It does not ask explanations to stay constant under perturbation, and is not the rigid ligand translation used in evaluation.

The full objective is
\begin{equation}
L=L_{\mathrm{aff}}+0.2\,L_{\mathrm{rank}}+800\,L_{\mathrm{local}}+10{,}000\,L_{\mathrm{transport}} .
\end{equation}
The large multipliers offset the small numerical scale of the raw attribution losses, so they should not be read as importance. Neither attribution loss supervises experimental interaction energies or residue-removal effects. Table~\ref{tab:appendix-training} lists the remaining implementation and optimization settings.

\begin{table}[t]
\centering\small
\setlength{\tabcolsep}{6pt}
\renewcommand{\arraystretch}{1.1}
\caption{Principal implementation and optimization settings. Validation sequence-balanced RMSE is the square root of the mean per-sequence mean squared error.}
\label{tab:appendix-training}
\begin{tabular}{@{}ll@{}}
\toprule
Setting & Value \\
\midrule
Optimizer & AdamW~\citep{loshchilov2019decoupled} \\
Batch size & 32 \\
Initial learning rate & $10^{-3}$ \\
Weight decay & $5\times10^{-4}$; channel-weight logits excluded \\
Gradient-norm clipping & 5 \\
Maximum epochs & 400 \\
Minimum training epochs & 25 \\
Early-stopping patience & 20 epochs \\
Learning-rate reduction & Factor $0.5$ after 5 plateau epochs \\
Checkpoint selection & Validation sequence-balanced RMSE \\
Ranking temperature & $0.25$ standardized units \\
Transport perturbation SD & $0.05\,\text{\AA}$ per coordinate \\
Active-base threshold & $10^{-9}$ \\
\bottomrule
\end{tabular}
\end{table}

The architecture guarantees an explicit decomposition of the prediction, while the regularizers encourage consistency of its contextual coefficients. Reproducibility, chemical agreement, and intervention behavior remain empirical properties evaluated separately in the following sections.

\section{Predictive evaluation and molecular changes}
\label{app:predictive-results}

This section evaluates whether the restrictions used to obtain an explicit
interaction decomposition preserve useful affinity prediction. We first report
performance on LP-PDBbind and external datasets, and then evaluate affinity
differences between related molecules. The latter is a separate question:
an inspectable decomposition of an absolute prediction does not imply accurate
prediction of a chemical modification.

\subsection{Evaluation cohorts and baseline protocol}
\label{app:protocol}

LP-PDBbind~\citep{li2026leakproof} assigns 11,513 training, 2,422 validation,
and 4,860 test complexes. We use its noncovalent complexes at clean level
CL1 for training and CL2 for validation and test,
which leaves 7,393 training, 958 validation, and 2,171 test
complexes. CL1 removes complexes with clashing atoms (protein and ligand heavy atoms closer
than $1.75\,\text{\AA}$), ligands with low drug-likeness (QED below $0.2$), and
rare elements. CL2 also keeps only $K_\mathrm{d}$ or $K_\mathrm{i}$ values given
as a single number (for example $K_\mathrm{d}=5$~nM, not $K_\mathrm{d}<5$~nM).
The training set therefore also contains 2,921 IC$_{50}$ values and 241 values
given only as a bound or an estimate, which we use as recorded. The main predictive table uses the intersection of complexes for
which all models in that comparison produced verified predictions
($n=2{,}133$). Results from different subsets are not used for paired claims.

BDB2020+ and Mpro are external evaluations without the identifier and
protein-sequence overlap identified for the other reference sets. EGFR is
retained as a supplementary target-specific evaluation with known overlap.
The independent CASF-2016~\citep{su2019comparative} result uses a separate CleanSplit training protocol~\citep{graber2025resolving}
and 144 complexes. It is not pooled with evaluations of LP-PDBbind-trained
models on the complete CASF collection.

Table~\ref{tab:app-baseline-protocol} summarizes the experimental role and
available explanation interface of the baselines used in these comparisons.
Exact upstream revisions, and any deviation from the published configuration of
each baseline, are recorded in the released artifact manifest.

\begin{table}[t]
\centering\small
\setlength{\tabcolsep}{3.5pt}
\renewcommand{\arraystretch}{1.08}
\caption{Baseline evaluation protocol: experimental role, explanation interface,
and removal operator used in the intervention experiments. Checkpoints are
selected on the corresponding validation split.}
\label{tab:app-baseline-protocol}
\begin{tabularx}{\linewidth}{@{}llXX@{}}
\toprule
Model & Experimental role & Explanation & Removal operator \\
\midrule
RF-Score    & Statistical scoring control
    & Residue occlusion & Remove residue contact counts \\
SchNet      & Continuous-filter 3D model
    & Residue occlusion & Remove protein atoms \\
EGNN        & Equivariant geometric model
    & Residue occlusion & Remove ligand--protein edges \\
IGN         & Interaction-graph model
    & Residue occlusion & Remove ligand--protein edges \\
GIGN        & Geometric interaction graph
    & Residue occlusion & Remove ligand--protein edges \\
PIGNet2     & Physics-informed scoring model
    & Native contributions & Remove residue contacts \\
CheapNet    & Hierarchical interaction model
    & Residue occlusion & Remove intermolecular edges \\
CENsible    & Context-weighted named terms
    & Residue occlusion & Remove residue atoms, rebuild terms and grid \\
\textsc{Pact} & Proposed structured predictor
    & Native contributions & Remove ligand--residue contact edges \\
\bottomrule
\end{tabularx}
\end{table}

The baseline reproduction specification in Appendix~\ref{app:reproduction}
identifies the source revisions, preprocessing, hyperparameters, selection
rules, and execution commands required to reconstruct each reported experiment.

\subsection{External transfer}

Table~\ref{tab:app-external} reports external Pearson correlation and
concordance index. BDB2020+ and Mpro provide the overlap-free transfer
evaluations. EGFR is reported separately because overlap prevents treating it
as an independent generalization test. The two metrics agree on the ordering:
\textsc{Pact} is second to last on BDB2020+ and second on Mpro under both.

\begin{table}[t]
\centering\small
\setlength{\tabcolsep}{3pt}
\caption{External transfer, mean $\pm$ sample SD across training seeds.
BDB2020+ and Mpro are free of the identified sequence overlap; EGFR is a
supplementary overlapping target-specific evaluation, and at $n=23$ its
concordance indices are not separated by their own seed spread.}
\label{tab:app-external}
\begin{tabular}{@{}lcccccc@{}}
\toprule
& \multicolumn{2}{c}{BDB2020+ ($n=115$)} & \multicolumn{2}{c}{Mpro ($n=40$)}
& \multicolumn{2}{c}{EGFR ($n=23$)} \\
\cmidrule(lr){2-3}\cmidrule(lr){4-5}\cmidrule(l){6-7}
Model & $r$ $\uparrow$ & CI $\uparrow$ & $r$ $\uparrow$ & CI $\uparrow$
      & $r$ $\uparrow$ & CI $\uparrow$ \\
\midrule
RF-Score & \pactpm{0.461}{0.005} & \pactpm{0.631}{0.005}
         & \pactpm{\best{0.613}}{0.010} & \pactpm{\best{0.770}}{0.010}
         & \pactpm{\second{0.475}}{0.031} & \pactpm{\second{0.657}}{0.022} \\
SchNet & \pactpm{0.338}{0.057} & \pactpm{0.593}{0.022}
       & \pactpm{0.264}{0.025} & \pactpm{0.591}{0.010}
       & \pactpm{0.420}{0.084} & \pactpm{0.622}{0.057} \\
EGNN & \pactpm{\second{0.465}}{0.041} & \pactpm{\second{0.640}}{0.016}
     & \pactpm{0.459}{0.068} & \pactpm{0.671}{0.034}
     & \pactpm{\best{0.574}}{0.100} & \pactpm{\best{0.697}}{0.054} \\
GIGN & \pactpm{\best{0.479}}{0.038} & \pactpm{\best{0.648}}{0.018}
     & \pactpm{0.386}{0.115} & \pactpm{0.636}{0.044}
     & \pactpm{0.232}{0.279} & \pactpm{0.587}{0.076} \\
IGN & \pactpm{0.462}{0.025} & \pactpm{0.632}{0.022}
    & \pactpm{0.339}{0.135} & \pactpm{0.641}{0.064}
    & \pactpm{0.273}{0.216} & \pactpm{0.577}{0.070} \\
\midrule
\textsc{Pact} & \pactpm{0.379}{0.004} & \pactpm{0.594}{0.005}
              & \pactpm{\second{0.582}}{0.014} & \pactpm{\second{0.705}}{0.007}
              & \pactpm{0.421}{0.002} & \pactpm{0.636}{0.005} \\
\bottomrule
\end{tabular}
\end{table}

\textsc{Pact} transfers substantial ranking signal to Mpro, reaching
$r=0.582$, but does not dominate the external datasets. On the 144-complex
independent CASF-2016 subset, CheapNet leads at $r=0.831\pm0.003$, followed by
\textsc{Pact} at $0.795\pm0.003$, RF-Score at $0.794\pm0.005$, EGNN at
$0.771\pm0.054$, CENsible at $0.770\pm0.005$, GIGN at $0.759\pm0.014$, SchNet at
$0.756\pm0.040$, and IGN at $0.702\pm0.016$. Ligand size alone reaches
$r=0.632$, so \textsc{Pact} separates from the size control by $0.163$ and from
RF-Score by $0.001$. The column is therefore a
conventional reference point rather than evidence that the decomposition
generalizes better. Fold SD describes training-fold variation rather than
uncertainty over the 144 test complexes; \textsc{Pact} and the size control
cover all five CleanSplit folds and the retrained baselines folds 0--2.

\subsection{Externally curated matched molecular pairs}
\label{app:molecular-pairs}

The 3D-MMP benchmark of \citet{kalinowsky2018mmp} contains 99 molecular
pairs, 178 crystal structures, and 33 target clusters. We use the supplied
structures and affinities and orient each difference as the right-hand
compound minus the left-hand compound. Predictions are averaged over six
seeds before computing differences.

Training membership is determined from the graph cache actually used for
training. Of the 99 pairs, 42 contain at least one training structure; the
``no training member'' subset contains the remaining 57 pairs.

\begin{table}[t]
\centering\small
\setlength{\tabcolsep}{3.5pt}
\renewcommand{\arraystretch}{1.08}
\caption{External 3D-MMP evaluation: directional accuracy of \textsc{Pact}, the
fraction of pairs with a nonzero observed difference whose sign \textsc{Pact}
predicts correctly. $N/N_{\mathrm{dir}}$ gives the number of pairs and of pairs
with a nonzero observed difference. Subsets overlap.}
\label{tab:app-mmp}
\begin{tabular}{@{}lrrc@{}}
\toprule
Subset & $N/N_{\mathrm{dir}}$ & Targets & Directional accuracy \\
\midrule
All pairs & 99/93 & 33 & 0.688 \\
No training member & 57/53 & 22 & 0.736 \\
Equal heavy atoms & 23/22 & 20 & 0.682 \\
Gap $\geq1$ pK & 39/39 & 30 & 0.718 \\
\bottomrule
\end{tabular}
\end{table}

As shown in Table~\ref{tab:app-mmp}, \textsc{Pact} predicts the direction of
$0.736$ of the nonzero differences among pairs without a training member, and
$0.688$ over all pairs.

For the historical subset in which both compounds bind below $1\,\mu$M,
\textsc{Pact} predicts $19/25$ directions correctly at a minimum observed gap of
$0.5$ pK and $10/13$ at a gap of $1.0$ pK. Table~\ref{tab:app-mmp-published}
places these rates beside the scoring functions evaluated on the same two
cohorts by \citet{kalinowsky2018mmp}, whose published sizes of 25 and 13 pairs
are reproduced exactly here. \textsc{Pact} matches the highest published point
estimate for structures scored before geometry optimization on both subsets. Both datasets are small
enough that one pair moves the first column by four points and the second by
almost eight, and this is a historical comparison rather than a common-training
one: the published functions were not retrained on our split.

\begin{table}[t]
\centering\small
\setlength{\tabcolsep}{6pt}
\renewcommand{\arraystretch}{1.08}
\caption{Directional accuracy (\%) on the historical 3D-MMP subsets in which
both compounds bind below $1\,\mu$M, ordered by the first column. Published
values are the better of the two columns reported for each scoring function by
\citet{kalinowsky2018mmp}, which report no error metric for these cohorts.
Nothing is highlighted: the published functions were not retrained on the split
used here, and the cohorts are too small to separate the leading entries.}
\label{tab:app-mmp-published}
\begin{tabular}{@{}lcc@{}}
\toprule
Method & Gap $\geq0.5$ pK ($n=25$) & Gap $\geq1.0$ pK ($n=13$) \\
\midrule
Affinity dG    & 76.0 & 76.9 \\
ASE            & 76.0 & 76.9 \\
Consensus      & 76.0 & 69.2 \\
Alpha HB       & 68.0 & 76.9 \\
GBVI/WSA dG    & 68.0 & 76.9 \\
London dG      & 68.0 & 69.2 \\
ChemScore      & 68.0 & 61.5 \\
ChemPLP        & 60.0 & 61.5 \\
ASP            & 56.0 & 53.9 \\
GOLDScore      & 52.0 & 61.5 \\
\midrule
\textsc{Pact}  & 76.0 & 76.9 \\
\bottomrule
\end{tabular}
\end{table}

\subsection{Matched molecular pairs at channel level}
\label{app:mmp-channels}

Appendix~\ref{app:molecular-pairs} tests the sign of the predicted affinity difference on the pairs
of \citet{kalinowsky2018mmp}. This section asks a different question of the same pairs: when an edit
adds or removes a chemical feature, does the responsible channel move as the chemistry implies? The
benchmark contains 99 matched pairs, 178 structures and 33 target clusters, and it was curated
independently of this work.

\paragraph{Labels.} For each pair we first find what the edit changed. We take the maximum common
substructure of the two ligands with RDKit \texttt{rdFMCS}, matching elements, comparing bonds
permissively, and matching ring atoms only to ring atoms. It is found for all 99 pairs and has a
median of 21 heavy atoms. The atoms outside it are what the edit added or removed.

We then label those atoms. Each class counts one input feature column over them, and it is the
same column the matching channel's basis function reads (Appendix~\ref{app:distance-functions}).
The label and the channel therefore read one perception of the chemistry, and nothing learned
enters the label. Table~\ref{tab:app-mmp-labels} lists the six classes and what each one counts. A
class fires when its net count changes by at least one atom. The threshold is the same for every
class, with no per-class tuning. A pair may fire several classes and we keep all of them. This
gives 171 class events over the 86 labelled pairs with a non-zero affinity gap, seven further
pairs with a non-zero gap fire no class and are not scored.

\begin{table}[t]
\centering\small
\setlength{\tabcolsep}{6pt}
\renewcommand{\arraystretch}{1.08}
\caption{The six labelling rules. Each class counts atoms outside the maximum common substructure,
on each ligand of the pair, and the label is the difference between the two counts. No class reads
anything the model learned.}
\label{tab:app-mmp-labels}
\begin{tabular}{@{}lll@{}}
\toprule
Class & Counts & Channel \\
\midrule
Donor         & atoms with the donor flag                & hydrogen bond \\
Acceptor      & atoms with the acceptor flag             & hydrogen bond \\
Charged       & atoms with the positive or negative flag & ionic \\
Halogen       & atoms with the halogen flag              & halogen acceptor proximity \\
Apolar bulk   & carbon atoms                             & hydrophobic \\
Aromatic ring & whole rings, all atoms aromatic          & aromatic proximity \\
\bottomrule
\end{tabular}
\end{table}

The expected direction follows from the chemistry alone: a feature added should raise its channel,
and a feature removed should lower it. The measured affinity never enters. We fixed every label,
every expected channel and every expected direction before we read any channel value.

Deltas are differences in pK, averaged over six seeds. All intervals are 95\% percentile
intervals from a cluster bootstrap over the 33 target clusters with 10,000 resamples.

\paragraph{Result.} The responsible channel moves as the chemistry implies in 111 of 171 class
events, that is 0.649 [0.576, 0.728], at exact one-sided $p = 5.9 \cdot 10^{-5}$.
Table~\ref{tab:app-mmp-class} breaks the same events down by class.

\begin{table}[t]
\centering\small
\setlength{\tabcolsep}{4pt}
\renewcommand{\arraystretch}{1.08}
\caption{The direction test by class. $N$ counts the events in which the expected channel moved at
all, so a channel that stays at zero is not scored as an error. ``Remaining'' applies the same
labels and the same test to each of the remaining channels and reports their mean. The $p$-value is
exact and one sided against one half.}
\label{tab:app-mmp-class}
\begin{tabular}{@{}llrrrr@{}}
\toprule
Class & Expected channel & $N$ & Implied way & Remaining & $p$ \\
\midrule
Halogen       & halogen acceptor proximity & 10 & 1.000 & 0.506 & 0.00098 \\
Charged       & ionic                      & 15 & 0.867 & 0.539 & 0.0037 \\
Acceptor      & hydrogen bond              & 43 & 0.674 & 0.491 & 0.016 \\
Aromatic ring & aromatic proximity         &  6 & 0.667 & 0.478 & 0.34 \\
Apolar bulk   & hydrophobic                & 60 & 0.633 & 0.522 & 0.026 \\
Donor         & hydrogen bond              & 31 & 0.548 & 0.526 & 0.36 \\
\bottomrule
\end{tabular}
\end{table}

We can also ask which channel moves most, not only whether the responsible one moves. Five channels
read a chemical type flag from the ligand: hydrogen bond, ionic, aromatic proximity, halogen
acceptor proximity and hydrophobic. No edit in this benchmark belongs to the other seven, so the
question is asked among those five. That restriction follows from the model's equations rather than
from the result. The responsible channel is the largest mover in 0.409 [0.350, 0.473] of events,
against a chance rate of 0.200, and it is the top responder for five of the six classes, at
$p = 0.0016$ against a uniform one in five.

Table~\ref{tab:app-mmp-controls} splits the same events three ways. Across
different heavy-atom counts the result stays flat, at 0.618, 0.771 and 0.618. If the agreement came
from ligands' sizes, it would be larger where the larger compound is more potent and go down where the
smaller one wins, and it does not. On the complexes that are only in the test set the result is
0.652 [0.570, 0.750] over 22 target
clusters, at exact one-sided $p = 0.0023$, against 0.646 on the remainder. The agreement is
therefore neither from size nor from training subset membership.

\begin{table}[t]
\centering\small
\setlength{\tabcolsep}{5pt}
\renewcommand{\arraystretch}{1.08}
\caption{The direction test under three splits of the same 171 events.}
\label{tab:app-mmp-controls}
\begin{tabular}{@{}llrrl@{}}
\toprule
Split & Subset & Events & Pairs & Implied direction \\
\midrule
Heavy atoms & larger compound more potent   & 102 & 50 & 0.618 [0.52, 0.73] \\
            & smaller compound more potent  &  35 & 19 & 0.771 [0.65, 0.89] \\
            & equal heavy atom count        &  34 & 17 & 0.618 [0.50, 0.76] \\
\midrule
Edit        & adds atoms                    & 118 & -- & 0.669 \\
            & removes atoms                 &  53 & -- & 0.604 \\
\midrule
Training    & neither structure in training &  92 & 49 & 0.652 [0.570, 0.750] \\
            & one or both in training       &  79 & 37 & 0.646 \\
\bottomrule
\end{tabular}
\end{table}

\section{Explanation reproducibility and contextual behavior}
\label{app:stability}

This section asks whether independently trained models reproduce the same
explanations, whether apparent top-$k$ agreement survives inspection of the
selection boundary, and whether the learned contextual coefficients materially
change the decomposition.

All cross-seed statistics intersect complexes and residues across checkpoints
before comparison. Residues are ranked by absolute contribution, while
numerical variability retains the signed contribution in pK.

\subsection{Reproducibility across retraining}

Across the six \textsc{Pact} checkpoints, mean
absolute-contribution rank correlation is high and the exact top-five set is
preserved in $83.4\%$ of seed-pair comparisons. Mean signed residue-contribution
SD is $0.00620$ pK. Exact agreement is stricter than overlap and full-vector
rank correlation; all three should therefore be reported together.

Only $9.45\times10^{-5}$ of residue contributions are exactly zero, so the
agreement is not caused by a predominantly zero attribution vector.
Contribution magnitude and cross-seed SD correlate at $r=0.681$, although
relative variability decreases with magnitude.

The retraining columns of Table~\ref{tab:stability} use the full test subsets. Baseline rows use one seed unless a spread is
reported. \textsc{Pact} and PIGNet2 compare native contributions; the other
populated rows compare occlusion explanations, and GRIPHIN and CENsible have no
native residue-level decomposition to compare across seeds.

\subsection{Selection-boundary sensitivity}

The gap between the $k$th and $(k+1)$th mean absolute contribution is compared
with the root-sum-square of their signed cross-seed standard deviations. This quantity is a
descriptive noise reference and not a confidence interval because it does not
model covariance between the two residues.

\begin{table}[t]
\centering\small
\setlength{\tabcolsep}{7pt}
\caption{Selection-boundary sensitivity. The final column reports the fraction
of complexes in which the contribution gap at the selection boundary is smaller
than the root-sum-square SD reference.}
\label{tab:app-boundaries}
\begin{tabular}{@{}rrrr@{}}
\toprule
$k$ & Complexes & Median gap (pK) & Gap below noise reference \\
\midrule
1  & 2,171 & 0.1140 & 12.1\% \\
2  & 2,171 & 0.0543 & 21.7\% \\
3  & 2,170 & 0.0346 & 24.8\% \\
5  & 2,169 & 0.0184 & 35.1\% \\
8  & 2,158 & 0.0109 & 41.1\% \\
10 & 2,112 & 0.0090 & 40.1\% \\
\bottomrule
\end{tabular}
\end{table}

Table~\ref{tab:app-boundaries} shows that high aggregate agreement can coexist
with an uncertain selection boundary. At $k=5$, the fifth--sixth contribution
gap is below the noise reference in $35.1\%$ of eligible complexes. The
top-five set is therefore useful as a reproducibility summary but should not
always be interpreted as a sharp distinction between residue ranks.

\subsection{Coefficient ladder and constraint ablations}
\label{app:coefficient-ladder}

All configurations share the chemical bases, optimisation protocol and
six-seed evaluation.
Unless stated, each differs from \textsc{Pact} by exactly one setting. The
ladder cells are:

\begin{itemize}
    \item \textbf{Global weights + allocation}: $m_{ec}=\ell_{gc}=1$ and
    $q_{gc}=0$, leaving twelve learned global channel coefficients.
    Input-dependent allocation and the ligand correction are retained.
    \item \textbf{$+$ local coefficient}: restores the per-group local chemistry
    coefficient $\ell_{gc}$ while retaining no contact-level context.
    \item \textbf{\textsc{Pact}}: adds the residue-conditioned contact
    multiplier and the local within-group update.
\end{itemize}

\paragraph{Exact@5 intervals.}
Exact@5 averages a per-complex indicator over seed pairs, and the pairs within
one complex are correlated because they share seeds and describe the same
pocket. We therefore report a cluster bootstrap over complexes (2,000
resamples), pairing each configuration against \textsc{Pact} on the same
resample. The interval treats the trained seeds as fixed and so does not express
seed sampling; differences below roughly $0.03$ should be read as provisional.
All configurations are compared at equal seed count, since Exact@5 rises
mechanically when fewer pairs are available.

\begin{table}[t]
\centering\small
\setlength{\tabcolsep}{4pt}
\renewcommand{\arraystretch}{1.06}
\caption{Complete ablations on all 2,171 test complexes, six seeds. On the
2,133-complex cohort of Table~\ref{tab:prediction}, \textsc{Pact} reaches
$1.5043\pm0.0053$~pK.}
\label{tab:app-ablations}
\begin{tabular}{@{}lccccc@{}}
\toprule
Configuration & RMSE $\downarrow$ & $r$ $\uparrow$ & Exact@5 $\uparrow$
& $\Delta$ Exact@5 & res. \\
\midrule
Global weights + allocation & $1.5793\pm0.0041$ & 0.5383 & 0.9138 & --- & --- \\
\quad + local coefficient   & $1.5131\pm0.0050$ & 0.5798 & 0.8322 & --- & --- \\
\textsc{Pact}               & $1.5084\pm0.0052$ & 0.5828 & 0.8343 & --- & --- \\
\midrule
Signed channel weights      & $1.4925\pm0.0050$ & 0.5860 & 0.6365 & $-0.1978$ & yes \\
$\ell$ may reverse sign     & $1.5159\pm0.0064$ & 0.5745 & 0.7919 & $-0.0424$ & yes \\
$+$ free-form ligand term   & $1.5267\pm0.0121$ & 0.5627 & 0.6660 & $-0.1683$ & yes \\
$+$ two free-form terms     & $1.5189\pm0.0068$ & 0.5672 & 0.6028 & $-0.2315$ & yes \\
\midrule
$-$ ligand correction $G$   & $1.5276\pm0.0065$ & 0.5671 & 0.9161 & $+0.0818$ & yes \\
$-$ allocation              & $1.5268\pm0.0062$ & 0.5657 & 0.8372 & $+0.0029$ & no \\
$-$ ranking term            & $1.5182\pm0.0048$ & 0.5753 & 0.8553 & $+0.0210$ & yes \\
$-$ both attribution terms  & $1.5001\pm0.0067$ & 0.5895 & 0.8345 & $+0.0002$ & no \\
\bottomrule
\end{tabular}
\end{table}

\paragraph{Nonnegative channel coefficients.}
The softplus on $w_c$ fixes each channel's sign by its basis function. Removing
it gives the lowest RMSE of any configuration we trained, $1.4925$~pK, and the
largest loss of reproducibility among bounded cells, Exact@5 $0.6365$
($-0.1978$), with cross-seed contribution SD rising from
$0.0062$ to $0.0133$~pK.

\paragraph{Free-form neural terms.}
Every learned factor in \textsc{Pact} multiplies a named basis, so the reported
contributions reconstruct the prediction exactly. We add a neural term on the
ligand descriptors whose output is added to the prediction and belongs to no
channel. Its output layer is zero-initialised, so the configuration begins
identical to \textsc{Pact} and the comparison isolates the addition. Exact@5
falls to $0.6660$ ($-0.1683$), and with a second free-form
term to $0.6028$ ($-0.2315$) against an additive
expectation of $-0.1778$, so the two compound rather than add. Neither
improves RMSE. About $10\%$ of the prediction's standard deviation moves outside
the named decomposition; the term's mean is larger, but that part is a constant
the intercept would otherwise carry, and only its varying part is unattributable.

\paragraph{Permitted widths.}
Both bounds were fixed during development on the validation split, the
test-set comparisons below are reported for completeness.
For the within-group update, single-contact infidelity is lowest at the $\pm0.25$ we use
and higher on both sides: it rises by $0.0017$ at $\pm0.10$ and by
$0.0171$ at $\pm4$. The large degradation appears where the factor may become negative. At $\pm1$
the factor spans $[0,2]$ and may extinguish a contact without inverting it, and
the change is not resolved; at $\pm4$ it may invert, and fidelity degrades
sharply. For the local coefficient, tightening to $[0.5,1.5]$ costs $0.016$~pK
of RMSE, while widening to $[-1,3]$ costs $0.042$ of Exact@5 without a resolved
accuracy gain, so our $[0,2]$ lies between the two failure modes.

\paragraph{Attribution objectives.}
The attribution terms target agreement between reported contributions and the
model's response to removing a contact, so cross-seed agreement does not test
them. Measured on single-contact infidelity over six seeds, with interventions
held fixed across configurations and differences paired by seed, removing both
terms degrades infidelity by $0.0085$ and removing the
transport term alone by $0.0021$. The two are super-additive:
removing both costs more than three times the sum of removing each alone, so they are
complementary and retained together. Removing both, however, improves RMSE by
$0.008$~pK.

\paragraph{Component removals.}
The ligand correction, the allocation and the ranking term each improve
predictive accuracy significantly, by $0.019$, $0.018$ and $0.010$~pK
respectively. Removing the ligand correction raises Exact@5 to $0.9161$, so our configuration trades some
reproducibility for accuracy.

\subsection{Use of the permitted coefficient ranges}
\label{app:coefficient-ranges}

Coefficient usage is measured on 600 test complexes, one per exact protein
sequence, across six training seeds. Statistics for a channel include only
entries where its chemical basis is nonzero. The contact multiplier has
permitted range $[0.75,1.25]$, while the per-group local coefficient has range
$[0,2]$.

\begin{table}[t]
\centering
\small
\setlength{\tabcolsep}{5pt}
\renewcommand{\arraystretch}{1.05}
\caption{Use of the contextual coefficient ranges. Values are averaged across
six seeds on 600 sequence-distinct complexes. ``Live'' is the fraction of
evaluated entries with a nonzero basis for the channel. The 90\% span is
$p_{95}-p_5$ divided by the permitted range.}
\label{tab:app-coefficient-use}
\begin{tabular}{@{}lrrrrrrrr@{}}
\toprule
& \multicolumn{4}{c}{Contact multiplier $[0.75,1.25]$}
& \multicolumn{4}{c}{Local coefficient $[0,2]$} \\
\cmidrule(lr){2-5}\cmidrule(l){6-9}
Channel & Live & Mean & SD & 90\% span
        & Live & Mean & SD & 90\% span \\
\midrule
Apolar burial       & .687 & 1.034 & .123 & .667 & .698 & 1.345 & .285 & .457 \\
Aromatic            & .060 & 1.010 & .075 & .438 & .052 & .224 & .300 & .429 \\
Cation--aromatic    & .022 & .971 & .089 & .587 & .024 & .222 & .293 & .475 \\
Halogen             & .002 & 1.020 & .094 & .625 & .004 & 1.361 & .218 & .353 \\
Hydrogen bond       & .025 & .995 & .120 & .820 & .057 & .335 & .411 & .578 \\
Hydrophobic         & .132 & .990 & .098 & .717 & .164 & .286 & .369 & .519 \\
Ionic               & .012 & .968 & .100 & .609 & .012 & .804 & .569 & .828 \\
Metal               & .002 & 1.024 & .000 & .000 & .006 & .752 & .250 & .413 \\
Polar burial        & .279 & .997 & .116 & .605 & .253 & .684 & .352 & .553 \\
Repulsion           & .030 & 1.024 & .097 & .509 & .066 & 1.176 & .561 & .867 \\
van der Waals       & .986 & 1.012 & .139 & .773 & .982 & .809 & .465 & .746 \\
Zinc                & .002 & 1.036 & .000 & .000 & .004 & .822 & .163 & .199 \\
\bottomrule
\end{tabular}
\end{table}

Table~\ref{tab:app-coefficient-use} shows that the permitted ranges are used
substantially for common channels. For example, the middle $90\%$ of the
contact multiplier spans $77.3\%$ of its permitted range for van der Waals
and $82.0\%$ for hydrogen bonds. The local coefficient spans $74.6\%$ of its
range for van der Waals and $82.8\%$ for ionic interactions. The metal and
zinc contact multipliers are effectively constant in this test, their
contextual variation instead enters through the local coefficient.

\subsection{Where the contextual correction is applied}
\label{app:local-correction}

\begin{figure}[t]
\centering
\includegraphics[width=\linewidth]{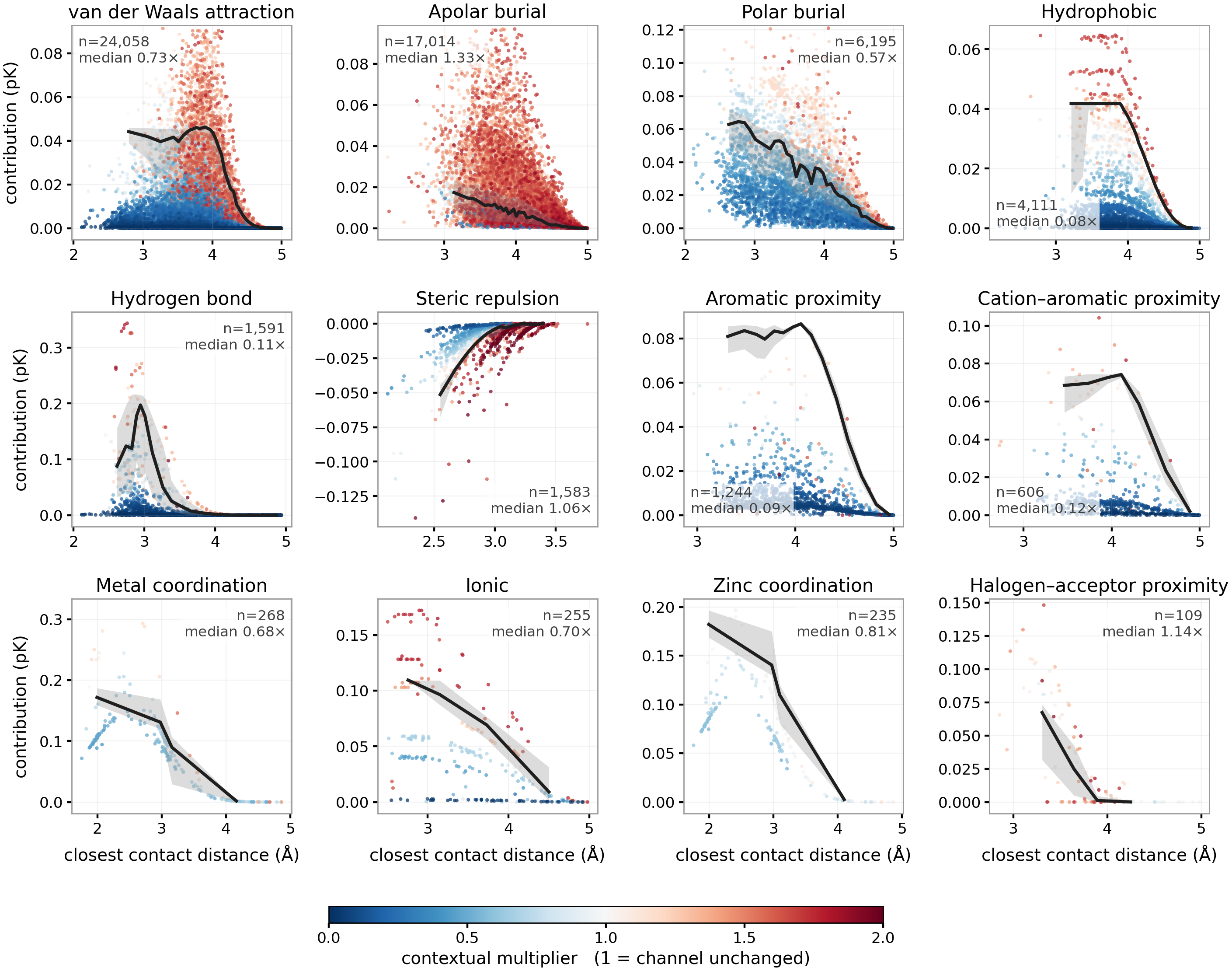}
\caption{Contextual corrections are applied per contact and differ by channel.
The dark line is the uncorrected profile (geometric basis times the dataset-wide
channel weight), a median over equal-count bins with the interquartile range
shaded; each point is one contact, coloured by its contextual multiplier, where
one leaves the term unchanged. Vertical scales are independent and clipped to
the 0.2--99.8 percentile. One checkpoint, 250 test complexes, 57,269 contacts.
Figure~\ref{fig:channel-correction-main} shows nine of these channels in the
main text.}
\label{fig:channel-correction}
\end{figure}

The range-use figures are averages, and an average cannot tell apart three
cases: a correction applied uniformly across a complex, one applied to only a
few contacts, and one that damps some contacts while amplifying others in the
same channel.
Figure~\ref{fig:channel-correction} separates them by plotting every contact.

Each point is one (ligand atom, residue) contact at the value the model adds to
the prediction, coloured by its contextual multiplier; the line is the same
quantity before that multiplier is applied, which is the geometric basis of
Table~\ref{tab:appendix-channels} times the single learned weight for that
channel. The multiplier is bounded to $[0,2]$ and zero-initialized, so an
untrained model applies exactly one everywhere and training begins at the
constant-coefficient configuration; any departure from one is learned. It is
read from the forward pass rather than recovered by division, because the
correction enters both before pooling and again through the interaction graph,
so the ratio of the realized to the uncorrected term is not the multiplier.
The line is a pooled group basis rather than the per-contact response $f_c$, so
the Gaussian channels appear flatter than their definitions: a group takes the
largest response among its contacts, and a second contact a few tenths of an
\AA{} further away holds that maximum near its peak.

Three properties are visible that the tabulated averages do not show. The
correction is applied per contact rather than per complex, so contacts at the
same distance in the same channel receive different multipliers. It is
bidirectional within a single channel, damping some contacts and amplifying
others, which a channel-level mean cancels. And its typical magnitude is
channel-specific: apolar burial carries a median multiplier of $1.32$ and van
der Waals attraction $0.74$, while hydrophobic contacts are reduced to $0.08$
and aromatic proximity to $0.09$, the difference between a channel the model
keeps and one it effectively switches off for most contacts.

This establishes that the contextual pathway is active and non-uniform. It does
not establish that the correction improves predictions, which is what the
fixed-coefficient ladder in Appendix~\ref{app:coefficient-ladder} measures, nor
that the resulting reranking is chemically sensible, which is
Appendix~\ref{app:chemical-agreement}.

\subsection{Does context alter residue prioritization?}

We compare each trained model's contribution ledger with component
counterfactuals: global weights and allocation alone, local chemistry alone,
or contextual adjustment alone. Here contextual adjustment includes both
the contact multiplier and the within-group update; allocation is held fixed. The same trained weights and the same
forward pass supply both ledgers, so this diagnostic measures how much the
contextual factors move the displayed decomposition. It does not measure the
accuracy of a separately retrained ablation.

\begin{table}[t]
\centering\small
\setlength{\tabcolsep}{4pt}
\caption{Change in residue prioritization after freezing contextual
multipliers. Means and SDs use six trained seeds on 600 sequence-distinct
complexes.}
\label{tab:app-context-reranking}
\begin{tabular}{@{}lcccc@{}}
\toprule
Removed factors & Top-1 changes & Top-5 set changes
& Top-5 Jaccard & Residue Spearman \\
\midrule
Contact/group + local
    & $0.462\pm0.016$ & $0.826\pm0.024$ & 0.634 & 0.8775 \\
Contact adjustment + group update
    & $0.175\pm0.032$ & $0.387\pm0.039$ & 0.866 & 0.9805 \\
Local coefficient only
    & $0.388\pm0.012$ & $0.783\pm0.027$ & 0.669 & 0.8980 \\
\bottomrule
\end{tabular}
\end{table}

Table~\ref{tab:app-context-reranking} reports the effect of freezing the
contextual multipliers. Removing both coefficient pathways changes the
highest-ranked residue in $46.2\%$ of complexes and changes the top-five set in
$82.6\%$. Most of this reranking is
associated with the local coefficient. These results show that context is
active and materially affects which residues receive contribution mass.

\subsection{Sparsity and concentration of explanation mass}
\label{app:sparsity}

Exact zeros are not a useful sparsity measure, because almost every contact receives a nonzero contribution. We measure concentration instead. Over the $n_x$ ligand-atom--residue contacts of complex $x$, write $p_u=|A_u|/\sum_j|A_j|$ and $H=-\sum_u p_u\log p_u$. We report normalized entropy $H/\log n_x$, effective support $e^{H}/n_x$, and the smallest fraction of contacts carrying $50\%$, $80\%$ and $90\%$ of the absolute mass. Lower means more concentrated. Each statistic is computed per complex and then averaged.

The contact is \textsc{Pact}'s native group. PIGNet2's interaction pairs are summed to it, and CheapNet's is obtained by occluding the intermolecular edges that join one ligand atom to one residue.

\begin{table}[t]
\centering\small
\setlength{\tabcolsep}{5pt}
\caption{Concentration of explanation mass over ligand-atom--residue contacts,
The last three columns give the smallest fraction of contacts carrying $50\%$, $80\%$ and $90\%$ of the absolute mass; $n$ is the mean number of contacts per complex.}
\label{tab:app-sparsity}
\begin{tabular}{@{}lcccccc@{}}
\toprule
Model & $n$ & Entropy $\downarrow$ & Eff.\ support $\downarrow$
& $50\%$ $\downarrow$ & $80\%$ $\downarrow$ & $90\%$ $\downarrow$ \\
\midrule
PIGNet2 & 132.3 & 0.845 & 0.483 & 0.116 & 0.332 & 0.496 \\
CheapNet occlusion & 101.4 & 0.906 & 0.655 & 0.192 & 0.452 & 0.605 \\
\textsc{Pact} & 101.3 & 0.853 & 0.517 & 0.155 & 0.353 & 0.469 \\
\bottomrule
\end{tabular}
\end{table}

\textsc{Pact} carries $90\%$ of its mass in $46.9\%$ of contacts, against PIGNet2's $49.6\%$ and CheapNet's $60.5\%$. The comparison with CheapNet is the clean one, since the two read the same contact graph and average $101.3$ and $101.4$ contacts. PIGNet2 has $132.3$ such contacts per complex, which shifts every fraction it reports, so its fractions are not directly comparable with \textsc{Pact}'s.

Concentration is not a virtue on its own, so we make no claim of superior sparsity: a model that attributes less, or over more contacts, scores better on every column. These figures are read beside the attributed mass, $2.62$ pK for \textsc{Pact} against $5.65$ for PIGNet2 and $5.22$ for CheapNet, and beside the share of the prediction the attribution accounts for, which is $0.949$ for \textsc{Pact} and $0.928$ for PIGNet2 and undefined for occlusion explanations, CheapNet's included, since they provide no additive decomposition of which to take a share.

\subsection{Geometry and molecular preparation}
\label{app:preparation}

We use two rigid-body perturbations. The first translates and rotates the
ligand about its centroid with the protein fixed, splitting the displacement as
$\text{RMS}^2=\text{RMS}_{\text{rot}}^2+\lVert t\rVert^2$ with half assigned to
rotation; PIGNet2, CheapNet, CENsible and GRIPHIN are scored with it. The second
translates the ligand alone along three unit directions at the same amplitude
and rebuilds the contact graph, so that a displacement can create or break a
contact; RF-Score, SchNet, EGNN, IGN and GIGN are scored with it. Pure
translation is in principle the gentler perturbation, so \textsc{Pact} is scored
with both, on all six checkpoints, using the baselines' own implementation of
each. The two agree within the seed spread ($0.0270\pm0.0004$~pK and
$0.0271\pm0.0003$~pK), so the choice of perturbation does not matter at this
amplitude, and the main-table value can be compared with either group.

\begin{table}[t]
\centering\small
\setlength{\tabcolsep}{5pt}
\caption{Sensitivity to geometry and protonation edits. Rigid-body rows use
250 complexes and mean $\pm$ SD across six checkpoints: translation alone uses
three unit directions, translation with rotation uses four draws, following
the protocol of the baselines scored with it.}
\label{tab:app-preparation}
\begin{tabular}{@{}lrccc@{}}
\toprule
Perturbation & $n$ & Mean $|\Delta\widehat y|$ (pK)
& Exact@5 & Overlap@5 \\
\midrule
Translation $0.10\,\text{\AA}$ & 250 & $0.0271\pm0.0003$ & $0.802\pm0.014$ & $0.960\pm0.003$ \\
Translation $0.25\,\text{\AA}$ & 250 & $0.0716\pm0.0011$ & $0.556\pm0.010$ & $0.906\pm0.003$ \\
\midrule
Translation${}+{}$rotation $0.10\,\text{\AA}$ & 250 & $0.0270\pm0.0004$ & $0.788\pm0.006$
& $0.957\pm0.001$ \\
Translation${}+{}$rotation $0.25\,\text{\AA}$ & 250 & $0.0736\pm0.0016$ & $0.536\pm0.007$
& $0.901\pm0.002$ \\
\midrule
Deprotonate one acid & 82  & 0.0667 & 0.780 & 0.954 \\
Deprotonate all acids& 82  & 0.1152 & 0.720 & 0.939 \\
Neutralize cations   & 125 & 0.0674 & 0.776 & 0.954 \\
Protonate bases      & 40  & 0.0867 & 0.425 & 0.875 \\
\bottomrule
\end{tabular}
\end{table}

At $0.10\,\text{\AA}$ the prediction moves by under $0.03$ pK and $95.7$ to
$96.0\%$ of the top-five residues are retained; the two perturbations separate only
at $0.25\,\text{\AA}$, where adding rotation lowers Exact@5 from $0.556$ to
$0.536$. Whole-complex rigid transformations change the prediction by at most
about $1.4\times10^{-6}$ pK. Base protonation edits move exact selection more
than broad ranking, Exact@5 $0.425$ against Overlap@5 $0.875$; these are
controlled input edits rather than samples from a validated distribution of
protonation states.

The baseline rows use their own cohorts and are not paired with each other.
PIGNet2 changes by $0.0907$ pK with Exact@5 $0.753$ over four perturbations on
600 complexes, and by $0.0861$ pK and $0.805$ on the 71 complexes it shares
with the common 250-complex cohort. CheapNet changes by $0.1676$ pK over four
perturbations on 249 complexes, rebuilding pockets and graphs through its input
pipeline. CENsible changes by $0.0453$
pK on the same cohort. GRIPHIN changes by $0.0127$ pK over four draws on 250
complexes and six seeds, which is not comparable with the other rows because its GRAIL
interaction field is reused rather than recomputed, so its ligand moves within a
fixed protein field while the other rows re-derive the protein representation
around the displaced ligand. LINKER has no entry because its input contains
no coordinates: it uses a ligand graph, checkmol functional groups and ESM
sequence embeddings, so a rigid-body displacement cannot change its prediction.

Retraining is not the only source of variation. For shared structures processed
through two molecular-preparation pipelines, the median absolute prediction
difference is $0.0374$ pK and the 95th percentile is
$1.270$ pK, against a mean seed SD of $0.0662$ pK on identical graphs.

\section{Interventions and chemical agreement}
\label{app:interventions}

This section evaluates three distinct properties of an explanation.
Selection fidelity asks whether highly ranked residues strongly affect the
predictor. Quantitative fidelity asks whether the assigned pK contribution
matches the recomputed change. Chemical agreement asks whether named channels
track recognizable chemical interactions. None of these interventions
simulates structural relaxation or an experimental molecular modification.

\subsection{LINKER residue-removal protocol}
\label{app:linker-removal}

LINKER occlusion zeros the selected residue masks and cached stage-1 logits,
then recomputes the affinity head at batch size one. Stage 1 is held fixed.
Of 250 requested complexes, 240 have sufficient usable residue features;
179 satisfy the stricter requirement that top, random, and nearest-residue
plans each remove exactly five representable rows. On this matched subset,
Top/random is $1.814$, Top/nearest is $1.962$, and joint-removal discrepancy is
$0.0037$ pK. The top-five removal effect is only $0.0588$ pK, against
$1.338 \pm 0.022$ pK for \textsc{Pact} at the same $k$, so the small
absolute discrepancy should be interpreted alongside this small response.

A separate checkpoint audit found batch-composition dependence: changing
from recorded batch-16 inference to batch-one inference shifted predictions
by $0.217$ pK on average and up to $1.358$ pK on 2,141 complexes. The removal
evaluation therefore holds batching fixed at one. Six retraining prediction
sets are available for predictive evaluation, but their affinity-head weights
are unavailable for cross-seed occlusion comparisons.

\subsection{CENsible residue-removal protocol}
\label{app:censible-removal}

CENsible cannot be occluded in memory. Its input is a voxel grid together with
349 scoring terms computed by an external \texttt{smina} call, so deleting a
residue means deleting its atoms from the protonated receptor and rebuilding
both: the terms are recomputed by the same \texttt{smina} invocation the
dataset build uses, and the grid by the direct \texttt{.pdb}/\texttt{.mol2}
read that \texttt{censible/inference/inference.py} takes. Bond records are
rewritten, so that surviving atoms keep their perceived bonds and therefore
their gnina types.

The cohort is the 249 complexes of the shared 250 that CENsible's own reader
retains, scored from one checkpoint: 4,634 single-residue deletions for the
attribution and 1,245 joint removals for the five-residue sets. Recomputed
baseline predictions reproduce the recorded ones to at most $1.05\times10^{-3}$
pK, and the re-derived scoring terms are bit-identical to the build's, so the
reported changes are the deletions and not the re-featurisation. At $k=1$ the
discrepancy is $0.000$ pK, the agreement the occlusion rule builds in.

Top-five removal moves the prediction by $1.795$ pK, against
$1.338 \pm 0.022$ pK for \textsc{Pact} at the same $k$, so unlike LINKER's
the discrepancy of $0.743$ pK accompanies a large response rather than a small
one.

\subsection{Residue selection and joint removal}
\label{app:residue-removal}

For \textsc{Pact}, residue removal deletes its ligand--protein contact edges.
The controls remove the same number of residues with the same operator. We rank
native explanations by absolute contribution but keep the sign when computing
agreement. We also test an occlusion version of \textsc{Pact} on the same
cohort and nulls, ranked by individual deletion effects.

\begin{table}[t]
\centering\small
\setlength{\tabcolsep}{5pt}
\caption{Joint residue-removal diagnostics at $k=5$. Both \textsc{Pact} rows use
six checkpoints and 250 complexes, and differ only in how residues are ranked
and what is claimed. CheapNet uses five seeds and 249 complexes of
the shared 250-complex cohort. The one-complex coverage difference prevents a fully
paired comparison.}
\label{tab:app-joint-removal}
\begin{tabular}{@{}lccc@{}}
\toprule
Model & Top/random $\uparrow$ & Top/nearest $\uparrow$
& Contribution--effect discrepancy (pK) $\downarrow$ \\
\midrule
CheapNet occlusion & $2.195\pm0.106$ & $1.534\pm0.020$
                   & $0.395\pm0.061$ \\
\textsc{Pact} occlusion & $2.349\pm0.012$ & $1.524\pm0.008$ & $0.130\pm0.010$ \\
\textsc{Pact} & $2.365\pm0.011$ & $1.534\pm0.007$ & $0.231\pm0.015$ \\
\bottomrule
\end{tabular}
\end{table}

Table~\ref{tab:app-joint-removal} shows similar selection ratios for all three
rows. The main difference is numerical agreement: \textsc{Pact} occlusion is
better at $k=5$, but native contributions are better by $k=8$ because separate
deletion effects do not add well for larger sets.

Removal is architecture-specific: models remove atoms, edges, counts or rebuilt
features. These results therefore compare complete
model--explanation--intervention procedures. For PIGNet2 the pair energies are
divided by its rotor penalty, as its prediction is, so its contributions sum to
the prediction it makes. Appendix~\ref{app:ranking-rules}
also compares each model's native ranking.

\subsection{Ranking rules other than occlusion}
\label{app:ranking-rules}

The selection experiment reaches its ranking through one function, which orders
residues by the magnitude of their assigned score. Replacing that score with a
different attribution, while holding the cohort, the removal operator, the
proximity null and the re-forward fixed, isolates the ranking rule. We re-rank
each model by its own native attribution: a path-gradient attribution
\citep{sundararajan2017axiomatic} for the geometric networks, with its endpoints
matched to the intervention the removal operator performs, and attention mass in
the ligand-to-protein direction, mapped onto residues through the model's own
pooling, for the attention models. Both alternatives reproduce their occlusion
baselines before being compared, and the residue universe is identical under
either rule.

\begin{table}[t]
\centering\small
\setlength{\tabcolsep}{4pt}
\caption{Selection fidelity under ranking rules other than occlusion, on each
model's own cohort and removal operator; only the rule ordering residues
changes.}
\label{tab:app-ranking-rules}
\begin{tabular}{@{}llcccc@{}}
\toprule
Model & Ranking & $k{=}1$ & $k{=}3$ & $k{=}5$ & $k{=}8$ \\
\midrule
IGN & occlusion & \best{2.510} & 2.020 & 1.585 & 1.260 \\
    & path gradient & 2.385 & \best{2.152} & \best{1.732} & \best{1.356} \\
GIGN & occlusion & \best{2.513} & 1.646 & 1.220 & 1.064 \\
     & path gradient & 1.947 & 1.694 & \best{1.500} & \best{1.279} \\
EGNN & occlusion & \best{2.379} & 1.778 & 1.400 & 1.205 \\
     & path gradient & 1.973 & 1.754 & \best{1.473} & \best{1.305} \\
\midrule
CheapNet & occlusion & \best{1.779} & \best{1.746} & \best{1.489} & \best{1.232} \\
         & attention & 0.783 & 0.891 & 0.896 & 0.858 \\
LINKER & occlusion & \best{2.812} & \best{2.325} & \best{1.962} & \best{1.653} \\
       & attention & 0.777 & 0.621 & 0.594 & 0.633 \\
\bottomrule
\end{tabular}
\end{table}

Occlusion wins at $k=1$ for every model, but that column is close to a
tautology: the occlusion score for a residue is its own single-residue removal
effect, which is exactly the quantity $k=1$ measures, so ordering by it
maximises that numerator by construction. The comparison becomes informative
once removal is joint and the sum of single effects is no longer the joint
effect. There the alternative is the better ranking for the three edge-mode
models, leading at $k=5$ by $0.147$ (IGN), $0.281$ (GIGN) and $0.073$ (EGNN),
and at $k=8$ by $0.096$, $0.215$ and $0.101$. At $k=3$ the difference is unresolved for GIGN and
EGNN. SchNet is excluded from that reading, because its evaluation removes atoms
while its attribution is over edges, so the two rows attribute different
interventions.

Attention does much worse than occlusion. For both attention models it is
below occlusion at every $k$ and below one throughout, so the residues it
selects move the prediction less than the nearest residues do.

\subsection{Selection fidelity across removal sizes and null models}
\label{app:selection-nulls}

A selection ratio depends on its reference, so we compare the top residues
with random, nearest and next-ranked residues. Occlusion explanations rank by
deletion effect, so their agreement at $k=1$ is built in. Cohorts and removal
operators also differ between models.

\begin{table}[t]
\centering\small
\setlength{\tabcolsep}{4pt}
\caption{Selection fidelity at $k$ residues: mean absolute prediction change for
the top $k$ residues over that for the $k$ nearest. Operators differ by row
(Appendix~\ref{app:residue-removal}).}
\label{tab:app-selection-k}
\begin{tabular}{@{}llrlcccc@{}}
\toprule
Model & Unit & Claim & $k{=}1$ & $k{=}3$ & $k{=}5$ & $k{=}8$ \\
\midrule
IGN & edge &   occlusion-derived & 2.510 & 2.020 & 1.585 & 1.260 \\
GIGN & edge &   occlusion-derived & 2.513 & 1.646 & 1.220 & 1.064 \\
EGNN & edge &   occlusion-derived & 2.379 & 1.778 & 1.400 & 1.205 \\
SchNet & atom &   occlusion-derived & 1.997 & 1.831 & 1.802 & 1.609 \\
RF-Score & count &   occlusion-derived & 2.728 & 1.587 & 1.293 & 1.138 \\
CheapNet & residue & occlusion-derived & 1.779 & 1.746 & 1.489 & 1.232 \\
\textsc{Pact} & edge &   occlusion-derived & $1.865$ & $1.758$ & $1.524$ & $1.276$ \\
\midrule
PIGNet2 & residue & independent & 0.980 & 1.168 & 1.273 & 1.305 \\
\textsc{Pact} & edge &   independent & $1.816$ & $1.749$ & $1.534$ & $1.290$ \\
\bottomrule
\end{tabular}
\end{table}

Table~\ref{tab:app-selection-k} shows that \textsc{Pact}'s independent ranking
beats the nearest-residue baseline at every $k$. PIGNet2 is level with this
baseline at $k=1$ ($0.98$) and above it from $k=3$. \textsc{Pact} occlusion gains at $k=1$, but
the gap from its native ranking is within the seed spread by $k=5$.

We also compare top, next-ranked and random fractions of the pocket. Since
removal cannot change the intercept or ligand correction, we report the
remaining attributable part $A(x)=\sum_r A_r(x)$:
\[
\rho^{\mathrm{del}}_f(x)=\frac{A(x\setminus S_f)}{A(x)},
\qquad
\rho^{\mathrm{pre}}_f(x)=
\frac{A\!\left(x\setminus(\mathcal R_x\setminus S_f)\right)}{A(x)},
\]
where $S_f$ contains the largest $|A_r|$ values. Lower deletion and higher
preservation scores are better. The denominator is safe because $A(x)$ is at
least $0.52$ pK on this cohort.

\begin{table}[t]
\centering\small
\setlength{\tabcolsep}{6pt}
\caption{Bias-free deletion and preservation fidelity for \textsc{Pact}, one
checkpoint on 250 complexes: the attributable part of the prediction surviving
removal, over the same part before removal. Delete removes the selected
residues, preserve removes all others. ``Next'' takes the $k\%$ ranked
immediately below the selected set, ``random'' draws $k\%$ uniformly with five
draws per complex. Every complex is scored at every fraction.}
\label{tab:app-selection-frac}
\begin{tabular}{@{}lcccccc@{}}
\toprule
& \multicolumn{3}{c}{Delete $\downarrow$} & \multicolumn{3}{c}{Preserve $\uparrow$} \\
\cmidrule(lr){2-4}\cmidrule(l){5-7}
Fraction & Top & Next & Random & Top & Next & Random \\
\midrule
0.05 & 0.802 & 0.878 & 0.943 & 0.293 & 0.216 & 0.105 \\
0.10 & 0.701 & 0.837 & 0.901 & 0.436 & 0.279 & 0.174 \\
0.20 & 0.546 & 0.799 & 0.816 & 0.609 & 0.332 & 0.299 \\
0.30 & 0.422 & 0.789 & 0.733 & 0.725 & 0.348 & 0.406 \\
\bottomrule
\end{tabular}
\end{table}

Table~\ref{tab:app-selection-frac} shows that the ordering matters at every
fraction. For example, deleting the top $5\%$ removes $19.8\%$ of attributable
prediction, compared with $12.2\%$ for next-ranked and $5.7\%$ for random
residues. PIGNet2 is absent because its recorded runs do not provide the
attributable part required by this ratio.

Selection and numerical calibration are different. Table~\ref{tab:interventions}
compares assigned contributions with removal effects, pooled over
$k\in\{1,3,5,8\}$, on the cohorts and removal operators of
Table~\ref{tab:app-selection-k}. \textsc{Pact} has the lowest discrepancy and a
slope closest to one. PIGNet2 shows that an exact additive decomposition can
still disagree with removal effects: its pair energies sum to its prediction to
$4\cdot10^{-6}$~pK, yet its relative discrepancy is $0.76$ against
\textsc{Pact}'s $0.17$. CENsible and LINKER are absent there
because their removal evaluations cover $k\in\{1,5\}$ only and cannot be pooled
on this grid; their values at those two sizes are in
Appendices~\ref{app:censible-removal} and~\ref{app:linker-removal}, and GRIPHIN
is absent for the reason given in Appendix~\ref{app:residue-removal}.

\subsection{Quantitative contribution--effect agreement}
\label{app:quantitative-fidelity}

For single-contact evaluation, each complex contributes up to eight
interventions: the four contacts with the largest absolute assigned
contributions and four sampled without replacement from the rest, giving 2,000
interventions per seed over the 250-complex cohort. The observed effect is
$e_i=\widehat y(x)-\widehat y(x\setminus\{i\})$ and the displayed contribution
is $a_i$. Instantiating infidelity \citep{yeh2019infidelity} for contact removal
with the displayed contribution as the assigned effect, our normalized estimator
is specific to the sampled interventions:
\[
\mathrm{Infid}=\frac{\sum_i(a_i-e_i)^2}{\sum_i e_i^2}.
\]
The calibration slope is from an ordinary least-squares regression of $e_i$ on
$a_i$ with an intercept, and calibration requires a slope near one with an
intercept near zero. Discrepancy is $\frac1N\sum_i|a_i-e_i|$ in pK, and sign
agreement is computed over interventions where both quantities are nonzero.

\begin{table}[t]
\centering\small
\setlength{\tabcolsep}{5pt}
\caption{Quantitative agreement with contact removal. Single-contact values
are mean $\pm$ sample SD across six seeds. The top-five row uses joint
residue removal for six checkpoints and should not be compared directly with
the single-contact row.}
\label{tab:app-effect}
\begin{tabular}{@{}lcccc@{}}
\toprule
Intervention & Slope (target 1)
& Normalized infidelity $\downarrow$
& Discrepancy (pK) $\downarrow$
& Sign agreement $\uparrow$ \\
\midrule
Single contact
& $0.9627\pm0.0018$ & $0.0499\pm0.0018$
& $0.01113\pm0.00014$ & 0.807 \\
Top-five residues
& $0.8598\pm0.0043$ & $0.0357\pm0.0030$ & $0.231\pm0.015$ & -- \\
\bottomrule
\end{tabular}
\end{table}

Table~\ref{tab:app-effect} shows close numerical agreement for individual
contact interventions. It does not imply that every weak effect has a reliable
sign, nor that removing a contact at fixed coordinates represents an
experimental energetic perturbation. For an occlusion explanation the agreement
with the corresponding individual removal is built in; joint removals stay
informative because the sum of individual effects need not equal the jointly
recomputed one.

\subsection{Chemical agreement and the predefined bases}
\label{app:chemical-agreement}

We evaluate 62,191 ligand-atom--residue pairs from 600 complexes and six seeds.
ProLIF 2.2.1~\citep{bouysset2021prolif} provides binary interaction labels.
All variants use the
same candidates; ``raw'' uses only the predefined chemical basis.

\begin{table}[t]
\centering\scriptsize
\setlength{\tabcolsep}{2.8pt}
\renewcommand{\arraystretch}{1.06}
\caption{Average precision against ProLIF annotations, averaged over six seeds on
one candidate universe. ``Raw'' is the predefined channel basis, ``fixed'' adds
the global channel coefficient and allocation, ``contact'' retains contact
adjustment and the within-group update. These are component counterfactuals,
not retrained architectures. Ionic AP is undefined, as the cohort has no ionic
positives.}
\label{tab:app-raw-basis}
\begin{tabular}{@{}lrrrrrrr@{}}
\toprule
Interaction & $n_+$ & Raw & Fixed & Local & Contact & Distance & Random \\
\midrule
Aromatic          & 511   & \best{0.2283} & 0.2282 & 0.1725 & 0.2133 & 0.0104 & 0.0082 \\
Cation--aromatic  & 135   & \best{0.1282} & 0.1276 & 0.0733 & 0.0912 & 0.0029 & 0.0019 \\
Halogen           & 43    & 0.4631 & 0.4631 & \best{0.4672} & 0.3293 & 0.0049 & 0.0005 \\
Hydrogen bond     & 1,623 & 0.5687 & 0.5687 & 0.5285 & \best{0.5783} & 0.4085 & 0.0257 \\
Hydrophobic       & 2,831 & \best{0.3600} & 0.3600 & 0.2525 & 0.3237 & 0.0601 & 0.0448 \\
Metal             & 103   & \best{0.7908} & 0.7908 & 0.7738 & 0.7903 & 0.4377 & 0.0018 \\
van der Waals     & 10,107& 0.3065 & 0.3562 & 0.2977 & 0.3450 & \best{0.7967} & 0.1602 \\
\bottomrule
\end{tabular}
\end{table}

Table~\ref{tab:app-raw-basis} shows that the predefined representation provides
much of the chemical agreement. Contact context improves hydrogen-bond
and van der Waals scores, while the raw basis is better in four other classes.
Distance alone is strongest for van der Waals interactions. ProLIF labels
interaction presence, not energy, so this test shows chemical recognition but
not physical accuracy.

\subsection{Channel-to-component mapping for the MM/PBSA comparison}
\label{app:energy-agreement}

Section~\ref{sec:results-energies} compares channel groups with the four
MM/PBSA components PLAS-20k reports. The assignment in
Table~\ref{tab:energy-mapping} was fixed before any correlation was computed.
It is a judgment about which force-field term each chemical channel most nearly
corresponds to, not a physical partition: aromatic stacking is placed with
dispersion because it is dispersion-dominated in a fixed-charge force field,
and halogen bonding with electrostatics because the $\sigma$-hole interaction
is electrostatic. Other groupings are defensible and would give different
numbers, which is why this one is stated in advance.

\begin{table}[t]
\centering\small
\caption{Pre-registered assignment of the twelve channels to MM/PBSA
components, with how often each channel is active on the 888-complex cohort. A
channel that is almost always zero cannot carry a correlation.}
\label{tab:energy-mapping}
\begin{tabular}{llr}
\toprule
Component & Channel & Nonzero \\
\midrule
VDWAALS & van der Waals attraction      & $100.0\%$ \\
        & steric repulsion              & $99.1\%$ \\
        & aromatic                      & $55.0\%$ \\
\midrule
EEL     & hydrogen bond                 & $95.4\%$ \\
        & ionic                         & $30.4\%$ \\
        & cation--aromatic              & $43.4\%$ \\
        & halogen--acceptor             & $15.3\%$ \\
        & metal coordination            & $2.8\%$ \\
        & zinc coordination             & $0.9\%$ \\
\midrule
EPB     & polar burial                  & $99.1\%$ \\
\midrule
ENPOLAR & hydrophobic contact           & $92.8\%$ \\
        & apolar burial                 & $100.0\%$ \\
\bottomrule
\end{tabular}
\end{table}

Contributions in pK are positive when favorable, while MM/PBSA energies in
kcal\,mol$^{-1}$ are negative when favorable, so a faithful correspondence
gives a negative $\rho$ against VDWAALS, EEL and ENPOLAR and a positive $\rho$
against the EPB desolvation penalty. We report $\rho$ with its sign rather than
its magnitude, so that a correspondence of the wrong sign is visible.

The cohort is the 888 of our 2,171 test complexes that appear in PLAS-20k with
the same component values in both its releases. An Author Correction to that
dataset~\citep{korlepara2024plas20k} reports that the deposited files were
amended, we take values from the current deposit and
drop complexes whose numbers changed between releases.

\subsection{Interaction recovery across altered poses}
\label{app:interaction-recovery}

Static annotation agreement partly rewards chemical rules already present in the
input. The pose-recovery experiment, motivated by interaction-based pose
assessment~\citep{errington2025assessing}, asks whether a named channel responds
when its own interaction pattern changes. We score 22,487 redocked poses from
285 target groups and compare within-target pose pairs whose RMSD differs by at
most $0.5\,\text{\AA}$ and whose reference-interaction recovery differs by at
least $0.2$. The aggregate \textsc{Pact} score prefers the pose with greater
recovery in $62.5\%$ of 17,633 eligible comparisons, against $62.4\%$ for
contact count, so the total score alone separates little from that control. The
class-specific test asks the same question of each named channel.

\begin{table}[t]
\centering\small
\setlength{\tabcolsep}{5pt}
\caption{Preference for greater class-specific interaction recovery among
approximately RMSD-matched pose pairs. The named channel exceeds both controls
for hydrogen-bond, hydrophobic, ionic, metal, cation--aromatic, and aromatic recovery.}
\label{tab:app-pose-recovery}
\begin{tabular}{@{}lccc@{}}
\toprule
Recovered interaction & Named channel & Total score & Contact count \\
\midrule
van der Waals      & 0.524 & 0.608 & 0.649 \\
Metal              & \best{0.836} & 0.695 & 0.577 \\
Ionic              & \best{0.762} & 0.489 & 0.524 \\
Hydrophobic        & \best{0.622} & 0.533 & 0.589 \\
Hydrogen bond      & \best{0.655} & 0.607 & 0.509 \\
Halogen            & 0.596 & 0.648 & 0.583 \\
Cation--aromatic   & \best{0.658} & 0.574 & 0.584 \\
Aromatic           & \best{0.549} & 0.549 & 0.504 \\
\bottomrule
\end{tabular}
\end{table}

Six of eight named channels prefer greater recovery more often than either the
total score or contact count (Table~\ref{tab:app-pose-recovery}), led by metal
at $0.836$ and ionic at $0.762$. RMSD matching is only approximate: differences
up to $0.5\,\text{\AA}$ remain and RMSD itself reaches preference $0.652$ over
the whole pose-pair set, so the analysis reduces geometric confounding without
eliminating it. Multiple pairs can share poses and targets, so pair counts are
not independent sample sizes.

\subsection{Worked molecular explanation}
\label{app:examples}

The complex 1c7e illustrates the distinction between an assigned contribution
and a recomputed intervention effect. For the evaluated checkpoint, predicted
affinity is $6.91$ pK against an observed $6.30$ pK. That error of $0.61$ pK is
well below the $1.506$ pK test-set RMSE of the same checkpoint without being
negligible, so the example is neither a best case nor one in which the
explanation describes a badly wrong prediction.

\begin{table}[t]
\centering\small
\caption{Five largest residue-level contributions for 1c7e, seed 0. Residue
identifiers come from the verified graph-to-PDB mapping and all lie in chain A.
Removal deletes all ligand-contact edges involving the selected group while
holding coordinates fixed.}
\label{tab:app-example}
\begin{tabular}{@{}lcc@{}}
\toprule
Residue & Assigned contribution (pK) & Individual removal effect (pK) \\
\midrule
Tyr98  & 0.651 & 0.396 \\
Trp60  & 0.545 & 0.433 \\
Gly61  & 0.337 & 0.322 \\
Tyr100 & 0.287 & 0.286 \\
Thr59  & 0.252 & 0.180 \\
\bottomrule
\end{tabular}
\end{table}

Table~\ref{tab:app-example} spans the whole range of agreement inside one
complex. Tyr100 is assigned $0.287$ pK and its removal moves the prediction by
the same amount to within $0.001$ pK; Gly61 agrees to $0.015$ pK; Tyr98 is
assigned $0.651$ pK against a removal effect of $0.396$ pK. The gap is
contextual redistribution: deleting a group recomputes the contextual terms of
the groups that remain, so part of the deleted group's assigned value is taken
up by them rather than lost. Neither quantity is an experimental residue
binding free energy.

\subsection{Two published lead optimization programs}
\label{app:design-cases}

In this section, we explore the practical applicability of our model in a drug discovery campaign where analogs of the lead molecule are analyzed. Section~\ref{sec:results-chemistry} scores the decomposition against annotations. This section
checks it against two published structural analyses instead, on complexes the model has not seen.
We selected two published papers, each of which deposits several ligand analogs in complexes of one target and
names specific residues in its text.

\paragraph{Urokinase plasminogen activator.} \citet{buckley2018upa} replace the 6-Cl substituent of
hexamethylene amiloride with groups directed into the S1$\beta$ pocket, and deposit nine complexes.
Their analysis reports a hydrogen bond between the appended pyrimidine and Gly219, and an Arg217
polar interaction that depends on the ligand conformation. Every contribution in
Table~\ref{tab:app-upa} is restricted to the appended 6-substituent, so the unchanged core cannot
supply it.

\begin{table}[t]
\centering\small
\setlength{\tabcolsep}{4pt}
\renewcommand{\arraystretch}{1.08}
\caption{Urokinase plasminogen activator, four complexes of \citet{buckley2018upa}. Hydrogen-bond
contributions are restricted to the appended 6-substituent. The last three columns are properties
of the input, not of the model: heavy atoms in the whole ligand, the shortest ligand
nitrogen--Arg217 distance, and ligand--Arg217 heavy-atom contacts within 5\,\AA{} for the whole
residue. All nine deposited structures are held out; all nine appear in
Table~\ref{tab:app-upa-all}.}
\label{tab:app-upa}
\begin{tabular}{@{}llrrrrr@{}}
\toprule
Compound / PDB & 6-substituent & Gly219 & Arg217 & Heavy & N$\cdots$Arg217 & Arg217 \\
 & & H-bond & H-bond & atoms & (\AA) & contacts \\
\midrule
5 / 5ZA7  & Cl                      & 0      & 0      & 21 & --   & -- \\
25 / 5ZAG & pyrimidinyl             & 0.0538 & 0      & 26 & 4.853 & 8 \\
26 / 5ZAH & 2-methoxypyrimidinyl    & 0.0545 & 0.0250 & 28 & 3.425 & 15 \\
27 / 5ZAJ & 2,4-dimethoxypyrimidinyl& 0.0500 & 0.0011 & 30 & 4.262 & 17 \\
\bottomrule
\end{tabular}
\end{table}

\begin{figure}[t]
\centering
\begin{minipage}{0.47\linewidth}\centering
\includegraphics[width=\linewidth]{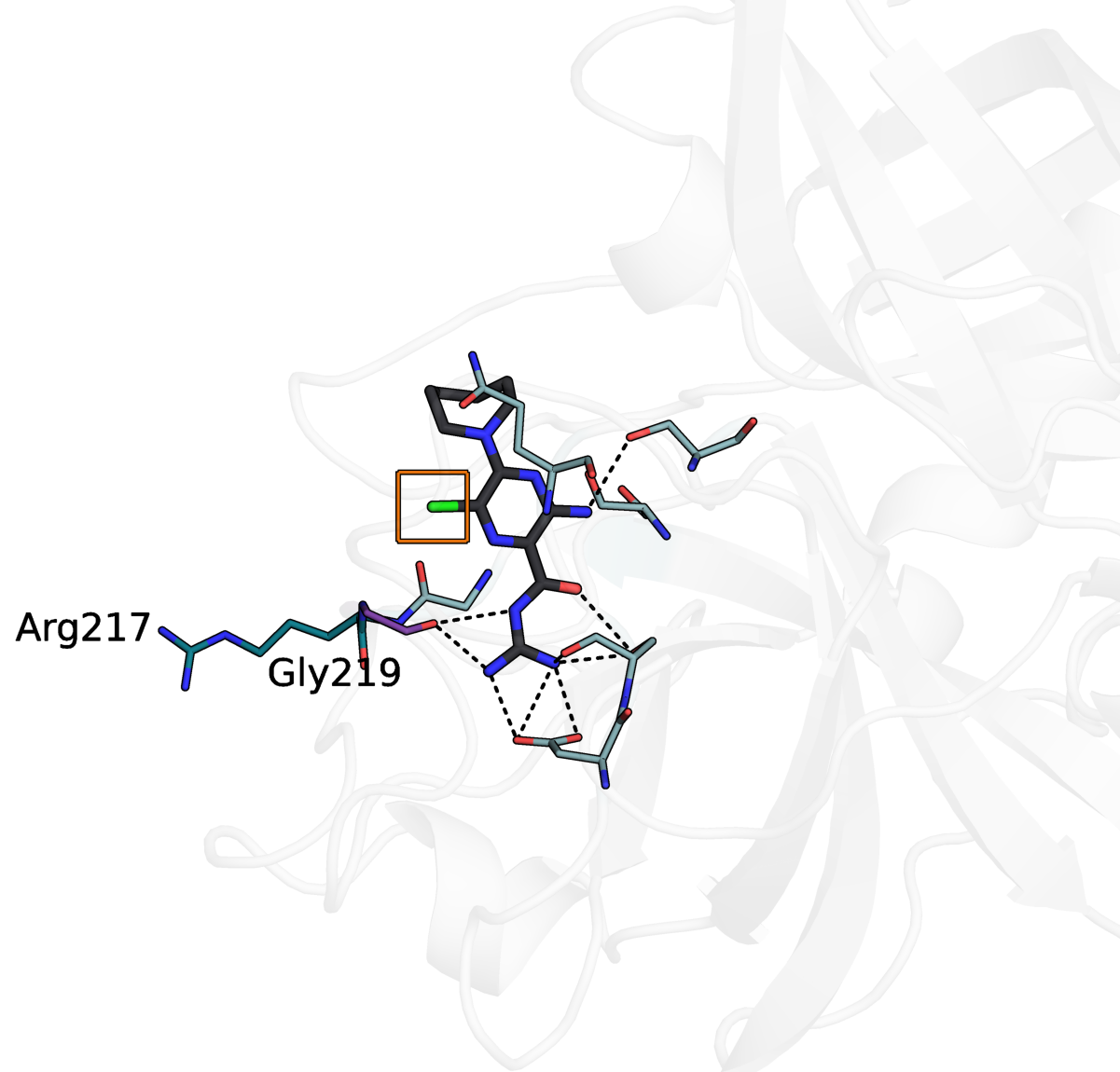}\\[1pt]{\small (a) 5, 5ZA7}
\end{minipage}\hfill
\begin{minipage}{0.47\linewidth}\centering
\includegraphics[width=\linewidth]{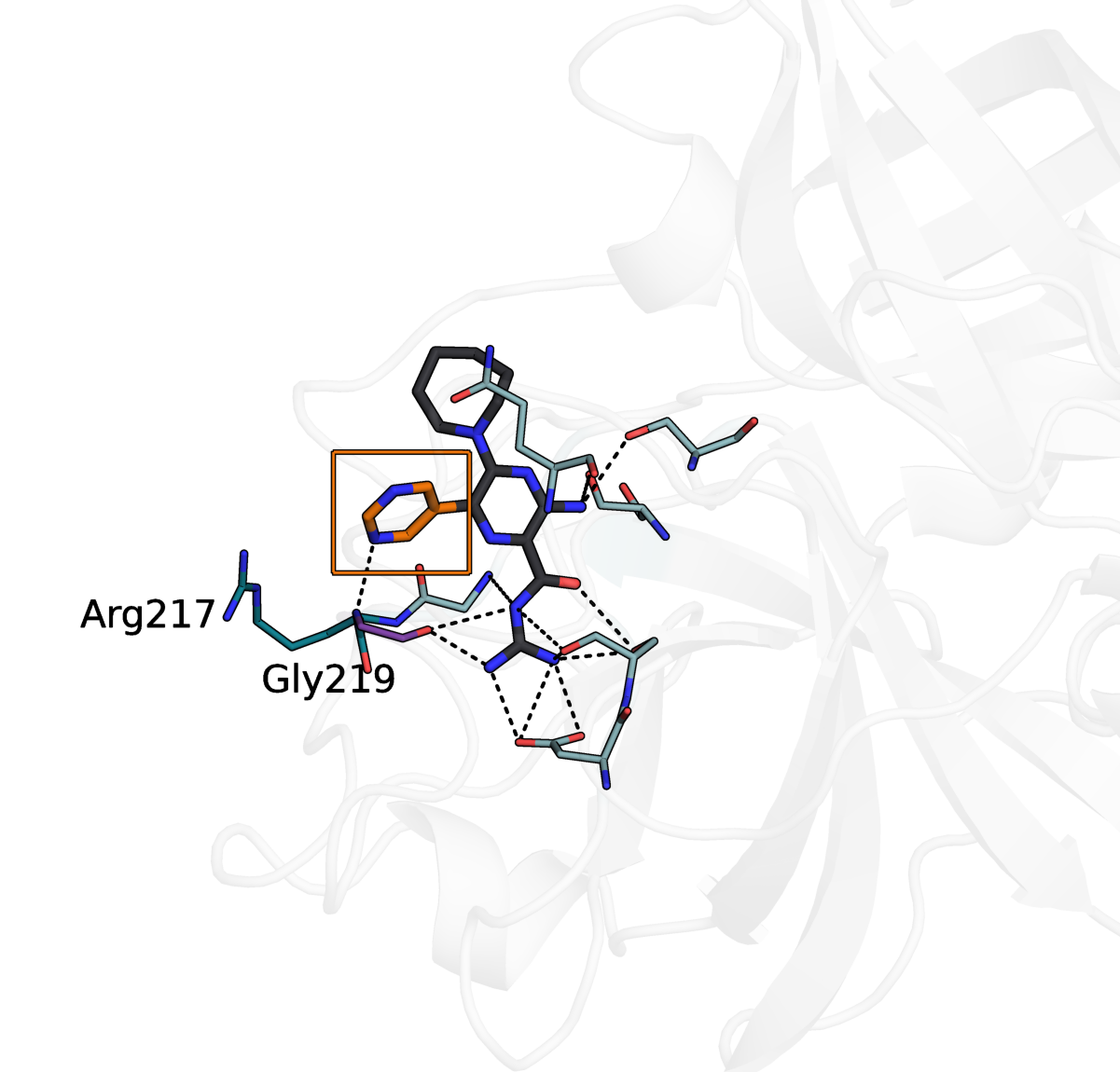}\\[1pt]{\small (b) 25, 5ZAG}
\end{minipage}

\vspace{4pt}
\begin{minipage}{0.47\linewidth}\centering
\includegraphics[width=\linewidth]{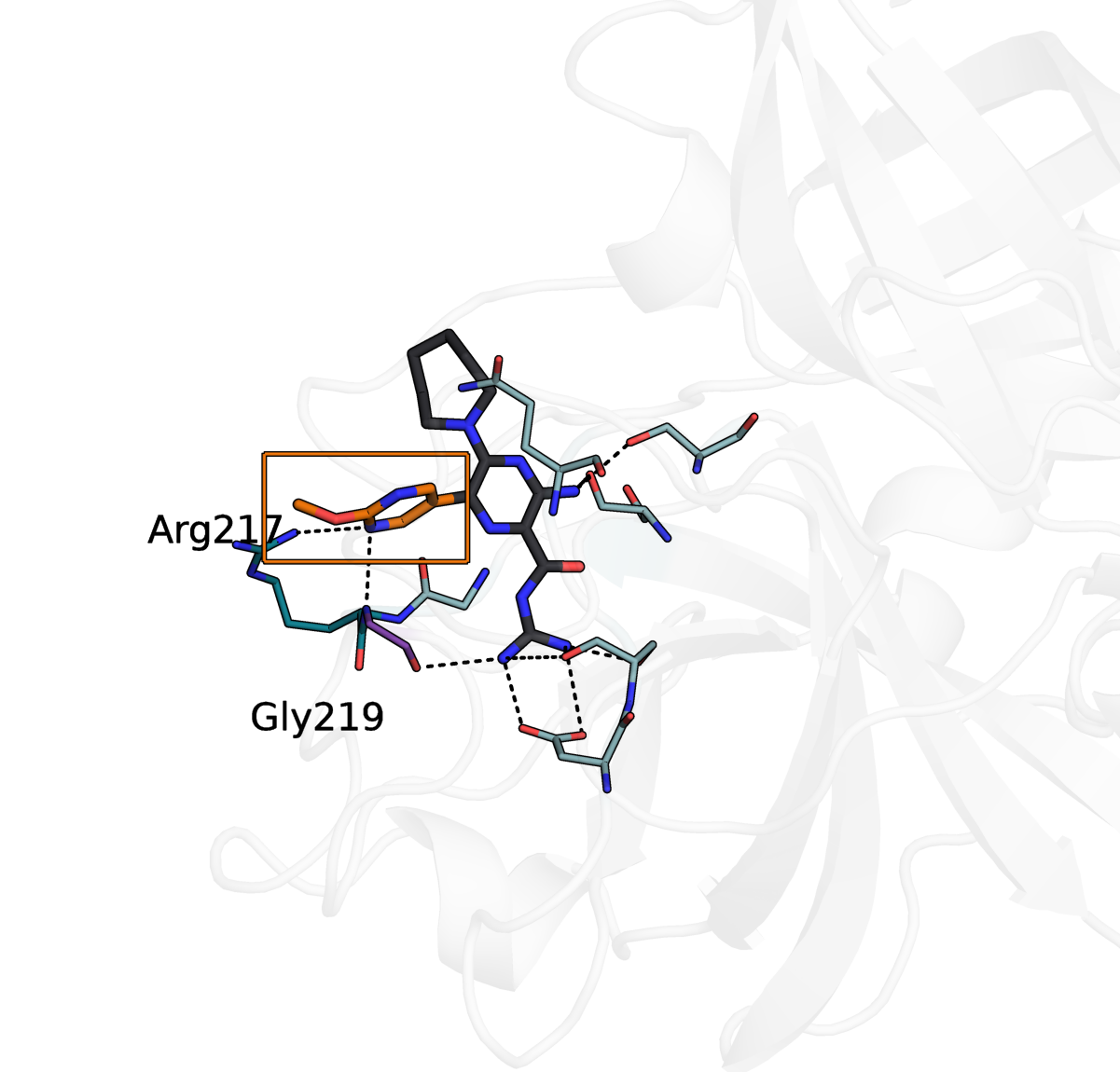}\\[1pt]{\small (c) 26, 5ZAH}
\end{minipage}\hfill
\begin{minipage}{0.47\linewidth}\centering
\includegraphics[width=\linewidth]{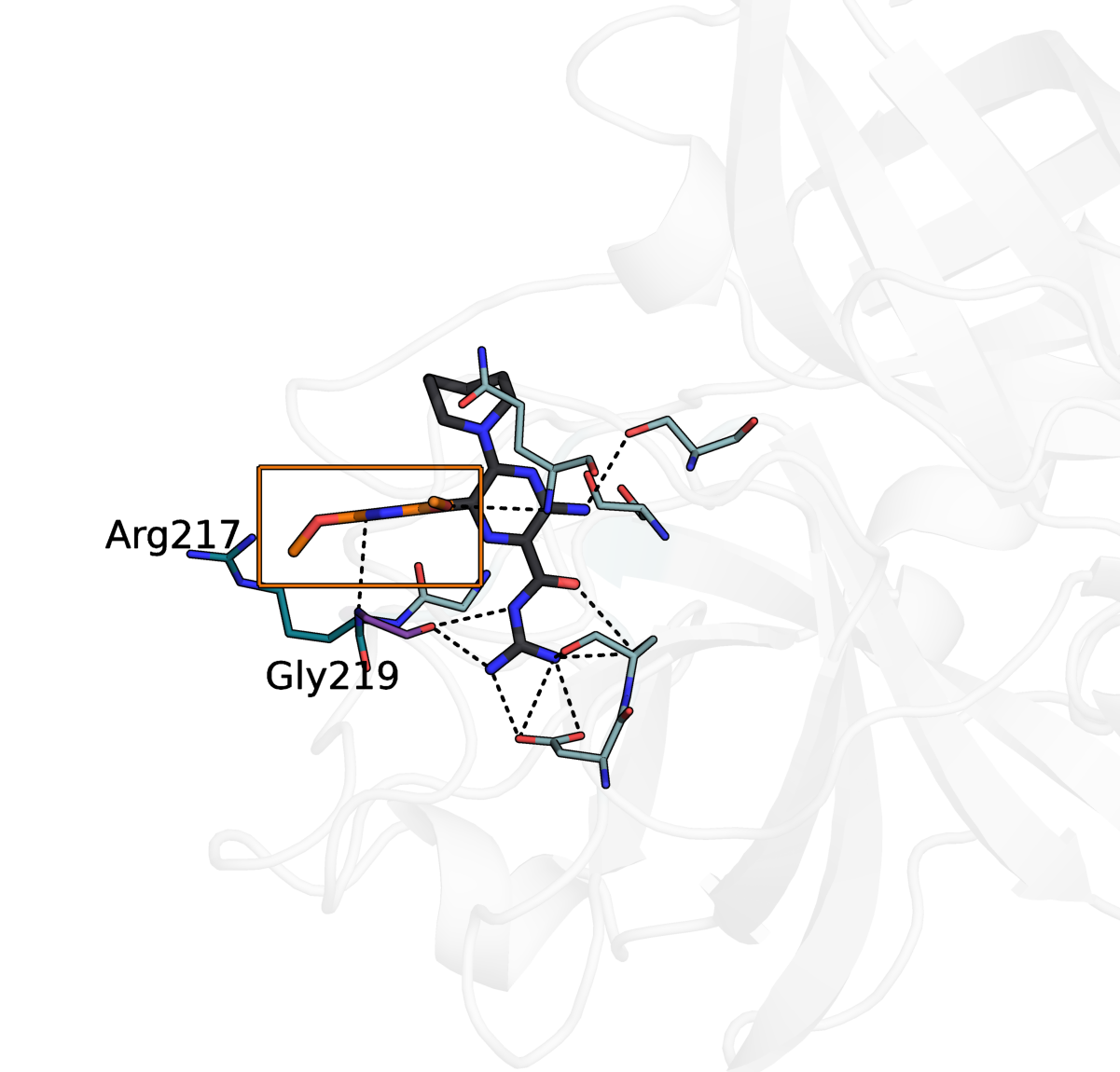}\\[1pt]{\small (d) 27, 5ZAJ}
\end{minipage}
\caption{The four structures of Table~\ref{tab:app-upa}, drawn in one orientation from the
coordinates \textsc{Pact} scored. The protein is a faint cartoon, the appended 6-substituent is
orange and boxed, and the rest of the ligand is grey, with the parent's chlorine in (a) green.
Arg217 (teal) and Gly219 (violet) are labeled the other residues that make a polar contact in this
series are drawn without labels. Every ligand--protein polar contact within 3.6\,\AA{} is dashed
and hydrogens are omitted. The boxed group makes no contact in (a), reaches Gly219 in (b), holds
Gly219 and gains Arg217 in (c), and in (d) has lost Arg217 while keeping Gly219. The remaining
dashes belong to the acylguanidine that every compound in the series shares, which anchors in S1.}
\label{fig:app-upa}
\end{figure}

Each channel follows the published results. Compound 5 is the negative control, since its
6-chlorine reaches neither residue and both terms are zero. The Gly219 term appears with the
pyrimidine and is retained through both methoxy analogues, while the Arg217 term appears with the
first methoxy group and is then lost at the second, as the interaction distance increases from 3.425 to
4.262\,\AA{} (Figure~\ref{fig:app-upa}). In compound 26 both new terms are assigned to the
pyrimidine nitrogen rather than to the added methoxy oxygen, matching the published rearrangement.
The source calls the Arg217 interaction tentative, and 5ZAH is a 2.98\,\AA{} structure.

The step from 26 to 27 separates attribution from counting. Two naive baselines both rise across
it: the ligand grows from 28 to 30 heavy atoms, and its heavy-atom contacts with Arg217 rise from
15 to 17. Any score that tracked ligand size, or occupancy at the residue, would therefore have to
increase here. The attributed Arg217 term instead falls by 95.8\%, to 0.0011\,pK, so the channel
is following the acceptor geometry rather than the atom count.

The core that the program does not change is also stable. Across all nine structures the
acylguanidine occupies S1, the ionic contribution at Asp189 has a coefficient of variation of
3.4\% while the ligand grows from 21 to 30 heavy atoms, and Ser190 and Ser195 carry a hydrogen-bond
contribution in every one (Table~\ref{tab:app-upa-all}).

\begin{table}[t]
\centering\small
\setlength{\tabcolsep}{4pt}
\renewcommand{\arraystretch}{1.08}
\caption{Urokinase plasminogen activator, all nine held-out structures of
\citet{buckley2018upa}. The three anchor columns are whole-residue contributions in pK; the
Gly219 column is restricted to the appended 6-substituent. Heavy atoms count the whole ligand.}
\label{tab:app-upa-all}
\begin{tabular}{@{}llrrrrr@{}}
\toprule
Compound / PDB & 6-substituent & Heavy & Asp189 & Ser190 & Ser195 & Gly219 \\
 & & atoms & ionic & H-bond & H-bond & H-bond \\
\midrule
5 / 5ZA7  & Cl                       & 21 & 0.2996 & 0.0061 & 0.0341 & 0 \\
14 / 5ZA8 & N-methylpyrazolyl        & 26 & 0.2873 & 0.0062 & 0.0131 & 0 \\
18 / 5ZA9 & benzofuranyl             & 29 & 0.3041 & 0.0035 & 0.0110 & 0 \\
19 / 5ZC5 & fluorobenzofuranyl       & 30 & 0.2923 & 0.0066 & 0.0226 & 0.0006 \\
22 / 5ZAE & 2-furanyl                & 25 & 0.2930 & 0.0072 & 0.0294 & 0 \\
23 / 5ZAF & 3-furanyl                & 25 & 0.2882 & 0.0041 & 0.0203 & 0 \\
25 / 5ZAG & pyrimidinyl              & 26 & 0.2847 & 0.0058 & 0.0120 & 0.0538 \\
26 / 5ZAH & 2-methoxypyrimidinyl     & 28 & 0.2673 & 0.0045 & 0.0085 & 0.0545 \\
27 / 5ZAJ & 2,4-dimethoxypyrimidinyl & 30 & 0.2922 & 0.0081 & 0.0130 & 0.0500 \\
\bottomrule
\end{tabular}
\end{table}

\paragraph{BACE1.} \citet{mandal2012bace} report a bicyclic iminopyrimidinone series and deposit
six complexes, all held out: 4H1E, 4H3F, 4H3G, 4H3I, 4H3J and 4HA5, spanning pK 7.05 to 9.00. The
warhead engages the catalytic aspartate dyad throughout while the authors optimize the biaryl and
prime-side substituents, so the behavior to look for is an anchor term that does not move beside
terms that do.

\begin{table}[t]
\centering\small
\setlength{\tabcolsep}{5pt}
\renewcommand{\arraystretch}{1.08}
\caption{BACE1, the six held-out complexes of \citet{mandal2012bace}. The first two rows are
summed over Asp93 and Asp289 and reported as a mean with its coefficient of variation across the
series; the last two are series totals, reported as the value at the weakest and the strongest
compound with the Spearman correlation against measured potency. Measured potency spans 1.95\,pK.}
\label{tab:app-bace}
\begin{tabular}{@{}llll@{}}
\toprule
Channel & Residues & Across the series & Dispersion \\
\midrule
Ionic              & Asp93, Asp289 & mean 0.493 pK, span 0.019 & CV 1.38\% \\
Hydrogen bond      & Asp93, Asp289 & mean 0.413 pK             & CV 6.0\% \\
Aromatic proximity & all           & 0.026 $\rightarrow$ 0.151 pK & $\rho = +0.90$ \\
Apolar burial      & all           & 1.318 $\rightarrow$ 1.662 pK & $\rho = +0.75$ \\
\bottomrule
\end{tabular}
\end{table}

\begin{figure}[p]
\centering
\begin{minipage}{0.42\linewidth}\centering
\includegraphics[width=\linewidth]{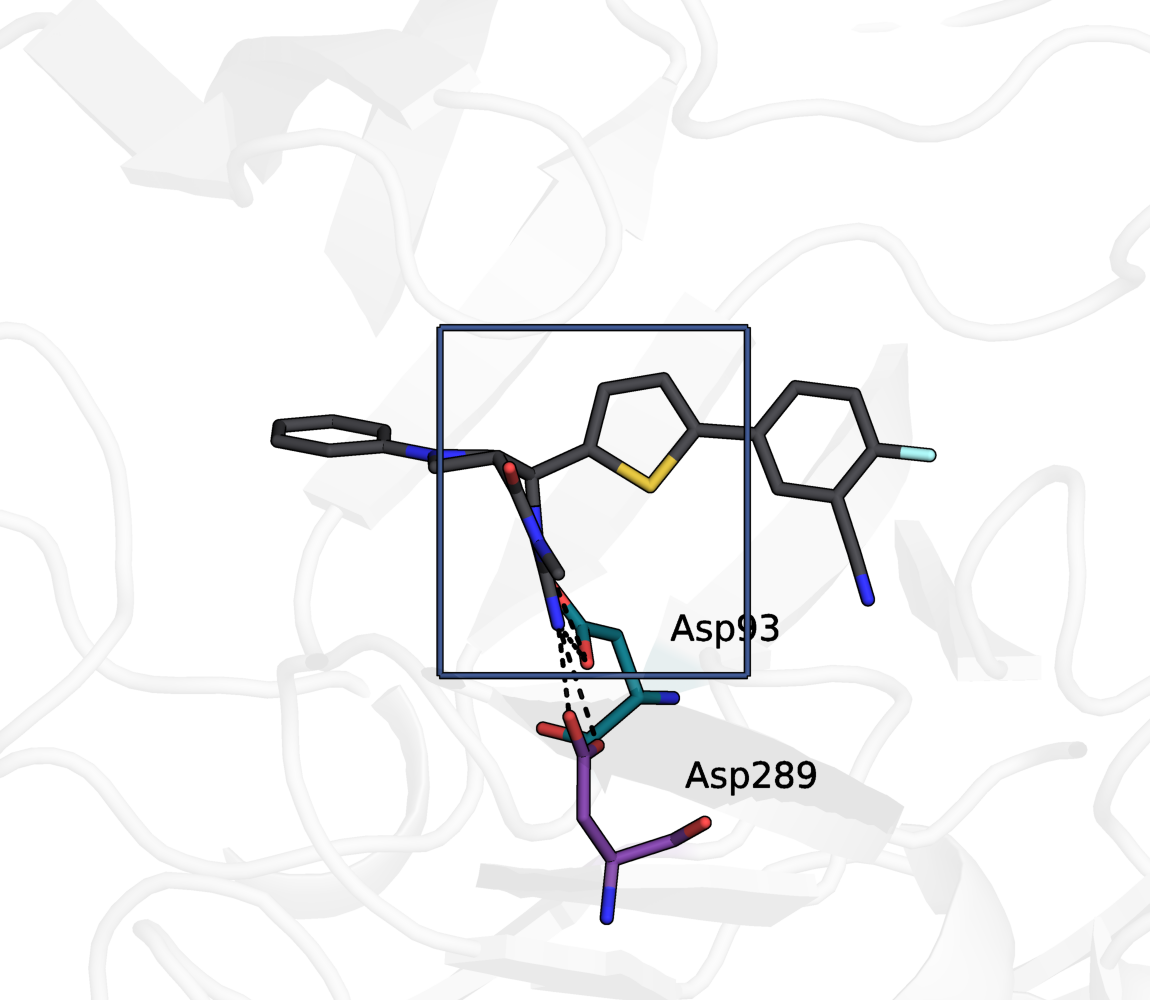}\\[1pt]
{\small (a) 4H3J, pK 7.05}
\end{minipage}\hfill\begin{minipage}{0.42\linewidth}\centering
\includegraphics[width=\linewidth]{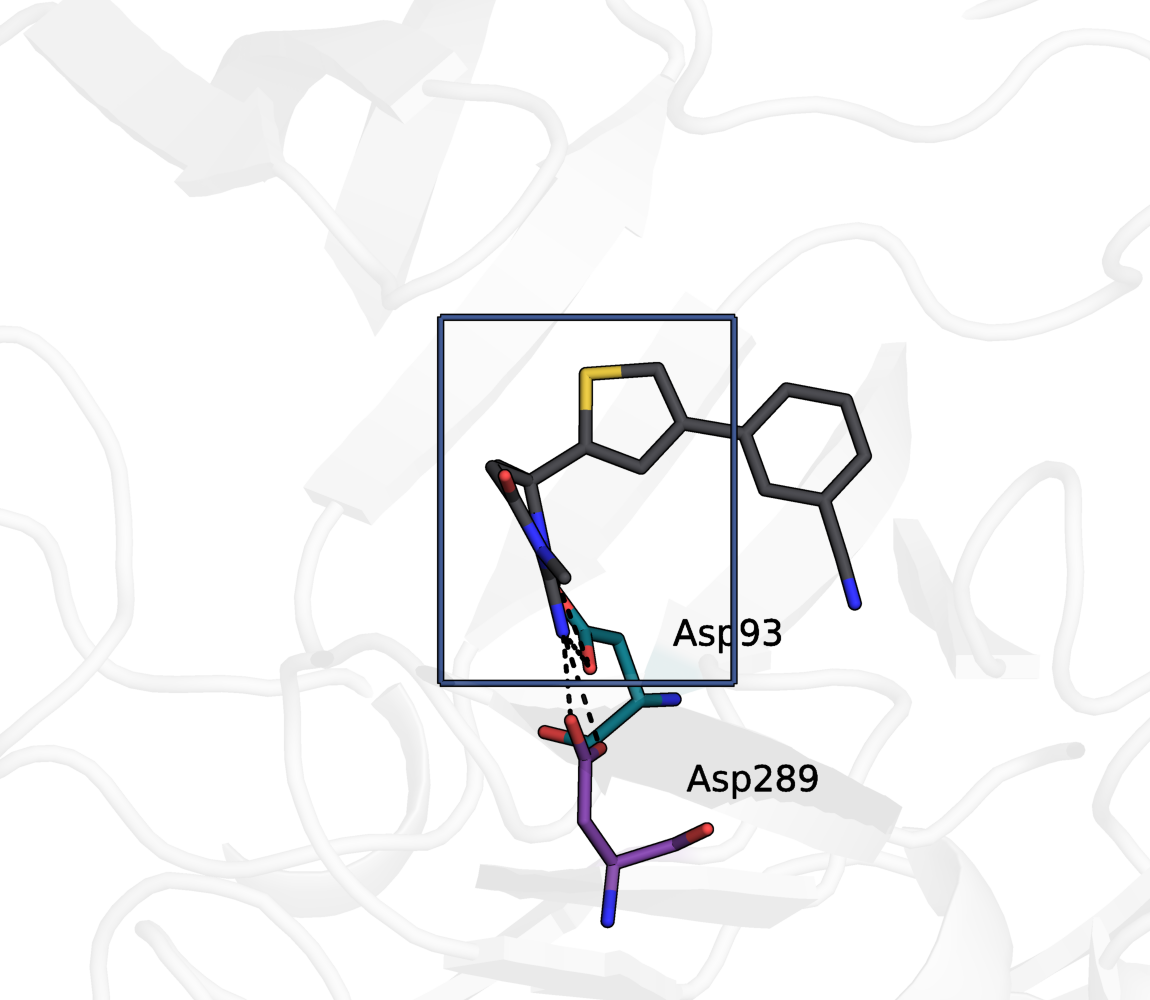}\\[1pt]
{\small (b) 4HA5, pK 7.24}
\end{minipage}

\vspace{4pt}
\begin{minipage}{0.42\linewidth}\centering
\includegraphics[width=\linewidth]{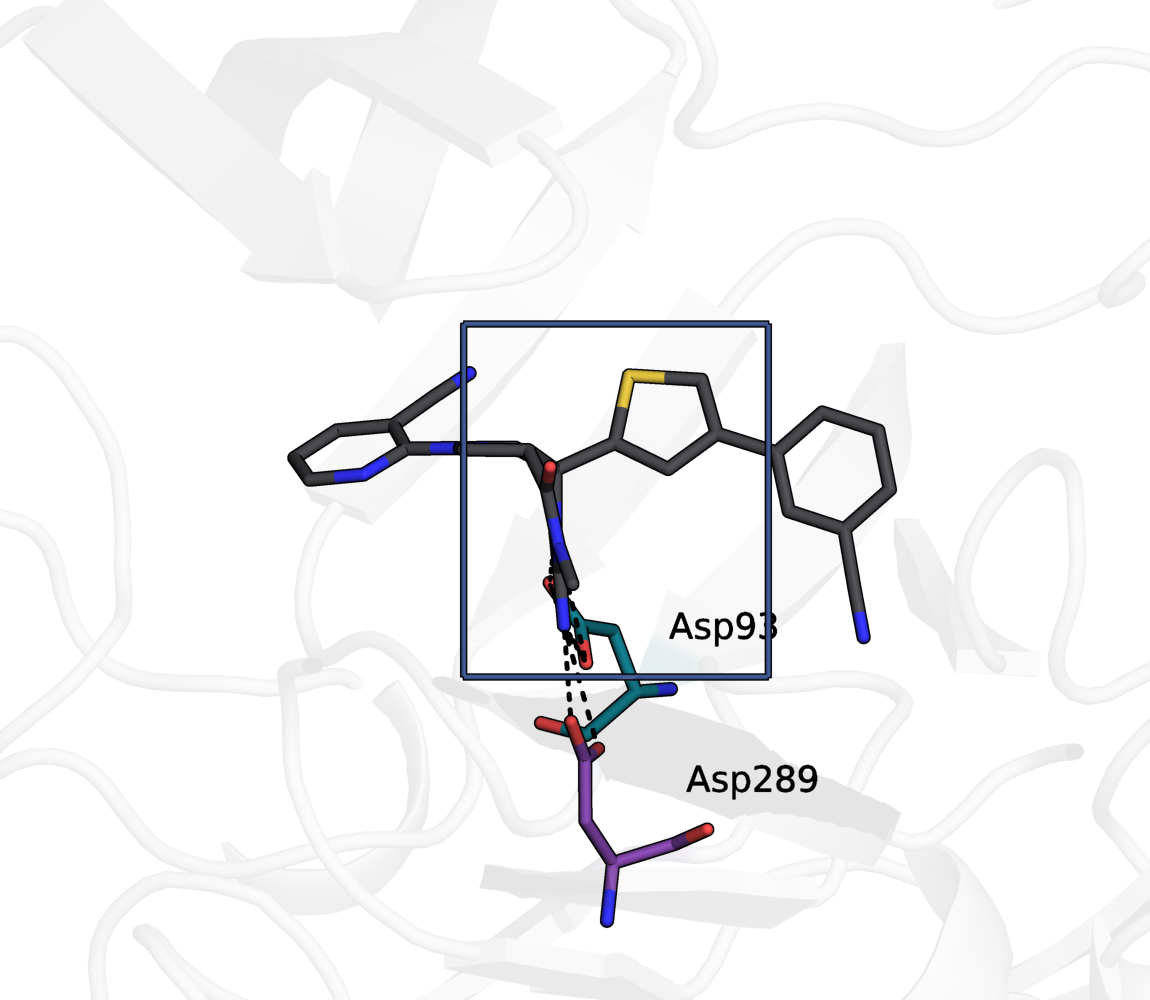}\\[1pt]
{\small (c) 4H3G, pK 8.22}
\end{minipage}\hfill\begin{minipage}{0.42\linewidth}\centering
\includegraphics[width=\linewidth]{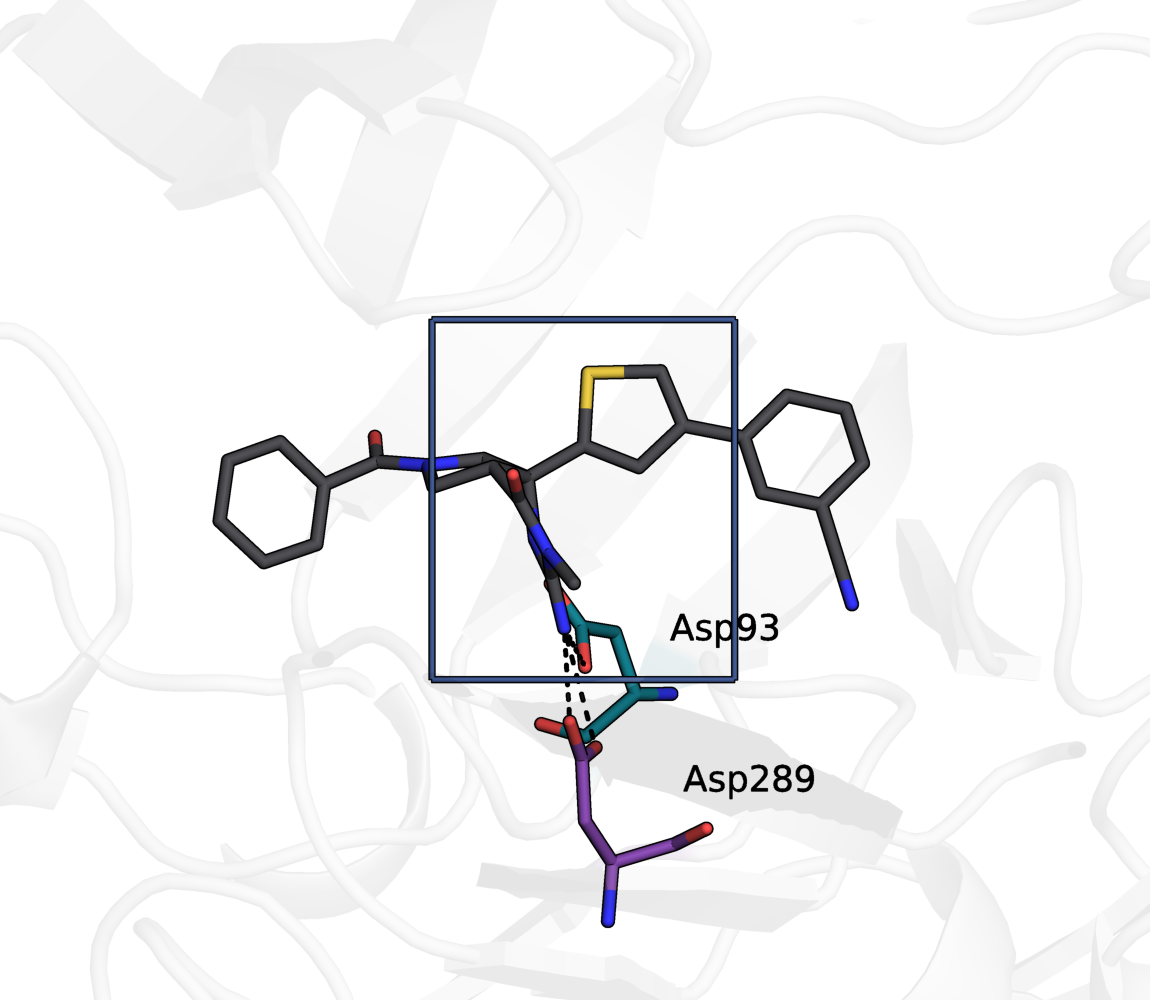}\\[1pt]
{\small (d) 4H1E, pK 8.52}
\end{minipage}

\vspace{4pt}
\begin{minipage}{0.42\linewidth}\centering
\includegraphics[width=\linewidth]{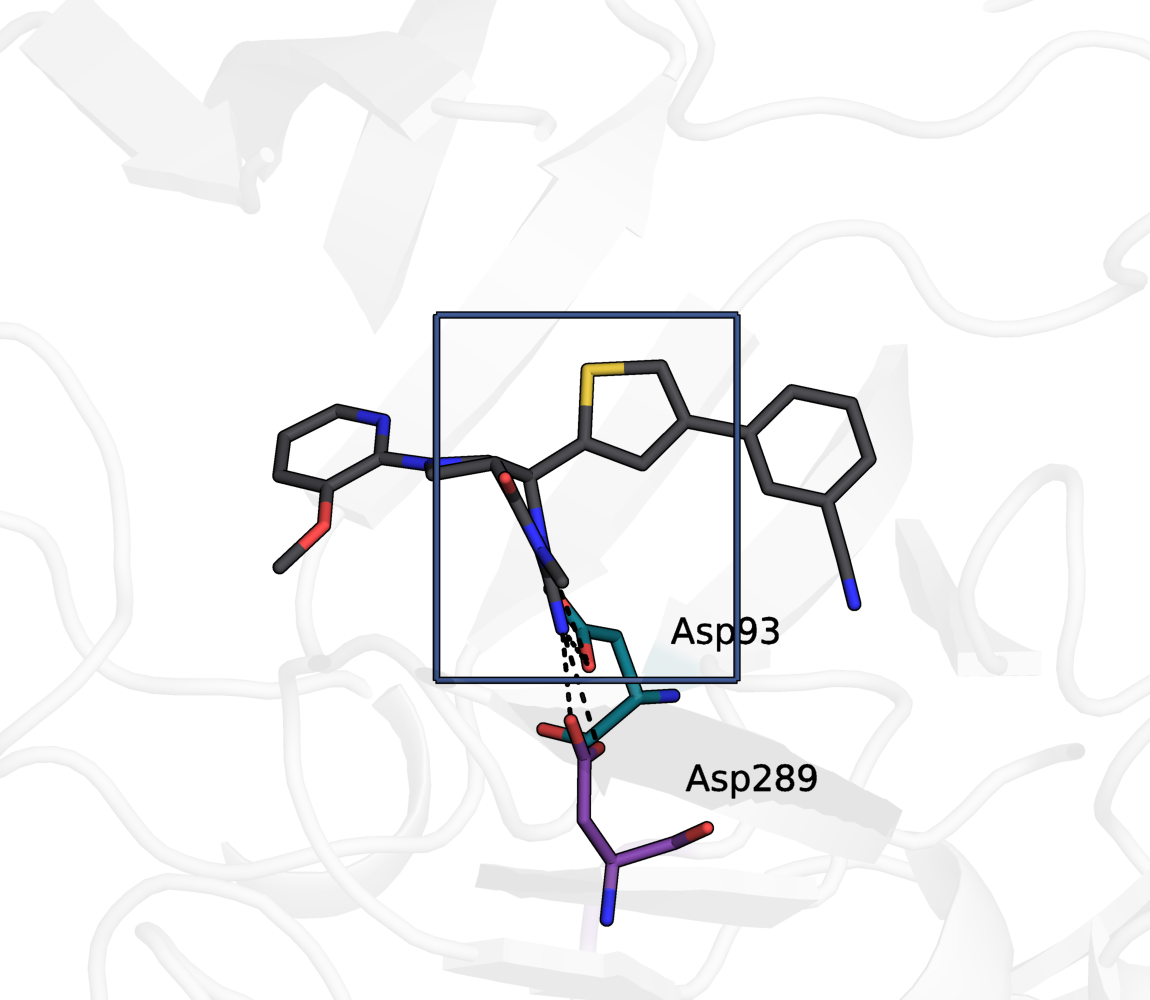}\\[1pt]
{\small (e) 4H3I, pK 8.52}
\end{minipage}\hfill\begin{minipage}{0.42\linewidth}\centering
\includegraphics[width=\linewidth]{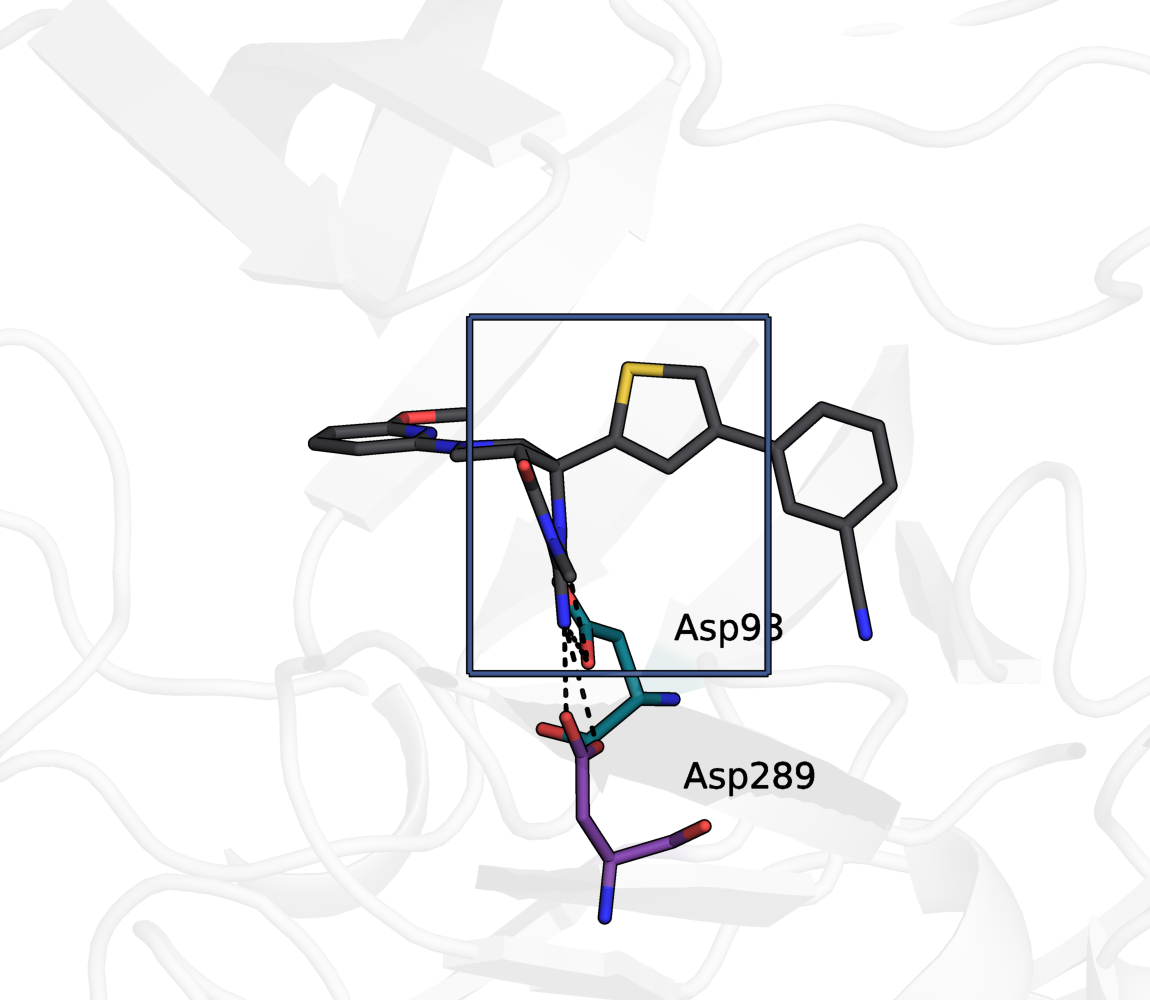}\\[1pt]
{\small (f) 4H3F, pK 9.00}
\end{minipage}
\caption{\small The six held-out complexes of \citet{mandal2012bace}, ordered by measured potency and drawn in one
orientation from the coordinates \textsc{Pact} scored, each superimposed on 4H1E by protein
C$\alpha$. The protein is a faint cartoon and the ligand grey. The blue box marks the warhead
common to all six, the part the series does not change; the orange box in
Figure~\ref{fig:app-upa} marks the part that does. Asp93 is teal and Asp289 violet, and the dashes
are their polar contacts with the ligand within 3.6\,\AA{}. Hydrogens are omitted and distances
are given in the text.}
\label{fig:app-bace}
\end{figure}

The series is shown in Figure~\ref{fig:app-bace}. The anchor channel is flat while potency moves by a factor near 90, a second channel on the same
two residues is not, and the two channels that track the optimized substituents rise with potency.

The dyad is identified from outside the model. The test set numbers this target three different
ways, so rather than trusting a residue index, we locate the two aspartates in each entry from the
DTGS and DSGT sequence motifs of pepsin-family aspartic proteases. In the numbering used here they
are Asp93 and Asp289, which are the residues conventionally called Asp32 and Asp228.

Two properties hold beyond this series. The first is that the flatness is not particular to these six complexes. Every BACE1 series in the test set with at least six complexes and a potency span
above 0.8\,pK gives an ionic coefficient of variation between 0.33 and 1.38\%, and the series
reported here sits at the top of that range, so it is the least flat of the five. An independent
iminoheterocyclic series of eight further held-out complexes gives 0.57\%.

The second is that the channel does not fire on just any charged residue nearby. Across all 56
BACE1 complexes in the test set, every non-zero ionic contribution sits on one of the two dyad
aspartates. In 46 of those complexes another charged residue also touches the ligand, and the
channel gives it nothing. The channel is not locked to aspartate either. Across all 2,171 test
complexes, arginine and lysine carry 27\% of the ionic signal.

The rest of the attribution falls on residues that the literature already names. Under the
numbering used here these are Tyr132 in the flap, Phe169 in S1, Trp176 and Ile179 in S3, and
Gly291. In the numbering used in the BACE1 literature they are Tyr71, Phe108, Trp115, Ile118 and Gly230. Four of them touch
the ligand: Tyr132 at 3.30\,\AA{}, Trp176 at 3.43\,\AA{}, Phe169 at 3.82\,\AA{} and Ile179 at
3.93\,\AA{}.

The largest gain from the weakest to the strongest compound is at Trp137, or Trp76, in the S2$'$
region. This is the region the authors credit for the potency gain, but they explain it by the
displacement of two conserved water molecules. The graph carries no explicit water, so the model
reaches the right region and not the mechanism. One contact at the same residue is also missing.
In 4H3G the nitrile nitrogen of compound 38 lies 2.905\,\AA{} from Trp137 NE1 at a donor-axis
angle of 14.9$^\circ$, and both numbers sit well inside the limits of the hydrogen-bond basis, so
the geometry is not what blocks it. The contribution is zero because the ligand typing of
Appendix~\ref{app:representation} does not treat a nitrile nitrogen as an acceptor.

\section{Baseline reproduction and model size}
\label{app:reproduction}

This section specifies the information needed to reconstruct the baseline
experiments: where each implementation was obtained, what was changed relative
to it, and how large each model is. The \textsc{Pact} experiments are
identified by their saved configuration and checkpoint manifests. All models
were trained on two NVIDIA RTX A4000 GPUs.

\subsection{Baseline source code and retraining}
\label{app:baseline-reproduction}

Every baseline was retrained from scratch from its released implementation, at the revisions of Table~\ref{tab:app-baseline-source}, on the noncovalent LP-PDBbind cohort of Appendix~\ref{app:protocol} (7,393 training, 958 validation, 2,171 test), which supplied membership, labels, and the validation set wherever the source procedure requires one. No baseline was started from a published model checkpoint. We reused only the published hyperparameter settings and training strategies, and we did not run a hyperparameter search for any baseline in Table~\ref{tab:prediction}. Architectures and configurations were kept as released, except where noted below, and repeated runs use five explicit seeds. Complexes that a model's input processing rejects are dropped from that model's cohort rather than replaced.

\begin{table}[t]
\centering\footnotesize
\setlength{\tabcolsep}{5pt}
\caption{Baselines code sources: the first row is for RF-Score, SchNet,
EGNN, IGN and GIGN. Model definitions were used as released in every
case, any modifications are described in the text.}
\label{tab:app-baseline-source}
\begin{tabular}{@{}ll@{}}
\toprule
Source & Revision \\
\midrule
\href{https://github.com/guaguabujianle/GIGN}{guaguabujianle/GIGN} & \texttt{ef514d326202d71b0674ae20e95456454bf10c6e} \\
\href{https://github.com/mseok/PIGNet2}{mseok/PIGNet2} & \texttt{6cf5a26789c021fa01dcb49696ffa0cd1f2ab44b} \\
\href{https://github.com/durrantlab/censible}{durrantlab/censible} & \texttt{9038756cf0e9759b462e38f448c647a751725c73} \\
\href{https://github.com/molinfo-vienna/GRIPHIN}{molinfo-vienna/GRIPHIN} & \texttt{3a12278d614c854c22a05e3361a8b19080a2f0be} \\
\href{https://github.com/HySonLab/LINKER}{HySonLab/LINKER} & \texttt{d7a6e9e2eac6dd7c861fd65548773b72a1275d81} \\
\href{https://github.com/hyukjunlim/CheapNet}{hyukjunlim/CheapNet} & \texttt{de9e5b3c30d6e9f707250e370d8fad076d3e571e} \\
\bottomrule
\end{tabular}
\end{table}

\paragraph{Checkpoint selection.}
For every baseline that is trained over epochs, we report the checkpoint with the best result on the LP-PDBbind validation split. RF-Score is fitted once per seed and has no checkpoint to select. There are two exceptions, and both keep the selection procedure of the original authors. CENsible has no validation-based selection upstream, so we report the model from the final epoch. LINKER's published second stage selects the epoch on the test set, and we reproduced this step as released. Neither exception favors \textsc{Pact}: LINKER's rule can only help LINKER, and CENsible is trained exactly as its authors trained it.

\paragraph{RF-Score, SchNet, EGNN, IGN and GIGN.}
All five come from the GIGN benchmark repository with its files unchanged --
\href{https://github.com/guaguabujianle/GIGN/tree/main/RF-Score}{RF-Score}~\citep{ballester2010machine},
\href{https://github.com/guaguabujianle/GIGN/tree/main/SchNet}{SchNet}~\citep{schutt2017schnet},
\href{https://github.com/guaguabujianle/GIGN/tree/main/EGNN}{EGNN}~\citep{satorras2021egnn},
\href{https://github.com/guaguabujianle/GIGN/tree/main/IGN}{IGN}~\citep{jiang2021ign} and
\href{https://github.com/guaguabujianle/GIGN/tree/main/GIGN}{GIGN}~\citep{yang2023gign}
-- using the supplied features, model classes, interaction layers, graph builders and readouts; RF-Score's random state is set per replicate. Three adaptations concern input preparation and execution rather than architecture: a local data adapter using a whole-residue $6\,\text{\AA}$ pocket shell and deposited ligand SDF files, which differs from the source preprocessing and aligns the contacted-residue population for the explanation comparisons; compatibility shims restoring renamed DGL and NumPy symbols; and SchNet's radius-graph adapter, which keeps the nearest neighbors when the cap is exceeded and caches the graph at fixed coordinates.

\paragraph{PIGNet2.}
A local adapter supplies the split and labels; atom features, physical energy terms, interaction graph and loss come from the pinned release~\citep{moon2024pignet2}. Labels are converted once from pK to kcal/mol at $298.15$\,K, instead of with the fixed factor used upstream. Its native interaction-term contributions serve as the explanation, converted to the common pK scale. Our runs differ from the published PIGNet2 in the six ways below, whose measured cost is given after the list.
(i)~The release contains two model classes. We use \texttt{PIGNet} with its released configuration, whose van der Waals term is a Lennard-Jones potential; the published training scripts use \texttt{PIGNetMorse}, which uses a Morse potential.
(ii)~Weights use the PyTorch default initialization, not the Xavier initialization of the release.
(iii)~Training starts from scratch, not from the published weights, and uses crystal poses only. The pose augmentation, redocking, cross-docking and random-negative data of the published system are not used.
(iv)~Training stops early on validation RMSE, after at most 400 epochs, while the release trains for 5,000 epochs without a validation set. Each seed is scored alone, not in the four-model ensemble the authors recommend.
(v)~Pockets are the whole-residue $6\,\text{\AA}$ shell used for the other baselines, and the release's protonation step is skipped. The release uses a $5\,\text{\AA}$ shell and protonates both the protein and the ligand.
(vi)~Ligands are read from the SDF files only. Complexes without a processed input are dropped, almost all because RDKit cannot sanitize the SDF ligand: 1,022 training, 122 validation and 309 test complexes. This leaves 6,371 of 7,393 training, 836 of 958 validation and 1,862 of 2,171 test complexes.

\paragraph{What those differences cost.}
Only (i) and (ii) are specific to PIGNet2; (iii)--(vi) are protocol-wide and
apply to every baseline in Table~\ref{tab:prediction}. We measured (i) and (ii)
directly, on one graph cache and the same 1,862-complex test cohort, and we also
ran upstream's own trainer and model end to end as the reference point. Five
seeds per arm, except upstream's own trainer at three.

\begin{center}
\begin{tabular}{@{}lc@{}}
\toprule
Variant & Test RMSE (pK) $\downarrow$ \\
\midrule
Upstream's own trainer and model, unmodified (Morse) & $1.892 \pm 0.039$ \\
Morse, our pipeline & $1.877 \pm 0.043$ \\
Lennard-Jones without Xavier (the submitted baseline, reproduced) & $1.837 \pm 0.045$ \\
Lennard-Jones with Xavier (strongest PIGNet2 by any route) & $1.764 \pm 0.025$ \\
\bottomrule
\end{tabular}
\end{center}

The van der Waals substitution (i) is the larger of the two and moves PIGNet2
the wrong way: restoring the Morse potential raises RMSE by $0.11$ pK, so the
submitted baseline was already stronger than published PIGNet2. The initializer
(ii) is the difference that did cost PIGNet2, worth $0.07$ pK. Restoring it
gives $1.764$ pK, better than any configuration upstream publishes, and that is
the configuration reported in Table~\ref{tab:prediction} and used for every
PIGNet2 row elsewhere in this paper. The reproduction control matches the
submitted numbers seed for seed, so each contrast is attributable to the arm
rather than to the harness. The three-seed figures quoted in our response are
superseded by the five-seed values above; no contrast changes sign.

\paragraph{CENsible.}
Its scoring-term preparation, voxel representation, coefficient network and training procedure were used on the shared cohort, through the source CUDA path with upstream files unchanged~\citep{bhatt2024censible}. Two preparation steps do not run as released and were bridged at call time: scoring-term extraction redirects to a null device the output it then parses, so that redirection was removed while its parsing, concurrency and output format were left intact; and atom typing requires a binary that cannot be installed here, so the same typing was produced through the gridding library the model already depends on, with the resulting voxel grids verified identical to those from the read path used at inference. Upstream seeds no randomness, so explicit seeding was added, the only departure affecting the training loop. Upstream performs no validation-based checkpoint selection and that protocol was retained, so the reported model is the final epoch.

\paragraph{GRIPHIN, LINKER and CheapNet.}
Each keeps its own preprocessing, training configuration and model definition, with cohort-restricted input files that change no selection logic~\citep{rose2026griphin,pham2025linker,lim2025cheapnet}. GRIPHIN and LINKER hardcode seed 42, overridden with seeds 0--4. GRIPHIN's released configuration was used with its data-split key set to the leak-proof split; it matches the hyperparameters recorded in the authors' published LP-PDBbind checkpoint, and that checkpoint, scored here without retraining, reproduces its published correlation to within $0.001$, which verifies the preparation pipeline. LINKER resolves its functional-group table and molecule-typing executable against locations absent from the distributed layout and filters every split against an absolute path on the authors' machine; these three references were redirected at run time, leaving the forward pass, loss, optimizer, schedule and featurizer untouched. Its protein representation is produced once by a frozen protein language model and is not trained, and its published second stage selects the epoch on the test set, which was reproduced rather than corrected. CheapNet's cached-graph loader predates a change in its tensor library's deserialization default; the stored graph classes were allowlisted rather than the check disabled.

\paragraph{Paired bootstrap for the leading models.}
We compared \textsc{Pact} with its three closest baselines using a paired bootstrap with 10,000 resamples. It was computed on the 2,133 test complexes shared by all models, so every model is compared on exactly the same data. The RMSE difference from \textsc{Pact} is $+0.006$ for IGN (95\% CI $[-0.019,+0.030]$), $+0.014$ for CheapNet (95\% CI $[-0.010,+0.038]$) and $+0.021$ for RF-Score (95\% CI $[-0.005,+0.048]$), where a positive value favors \textsc{Pact}. All three intervals contain zero, so none of these differences is statistically significant. For a baseline to become significantly better than \textsc{Pact}, its RMSE would need to improve by more than $0.030$ for IGN, $0.038$ for CheapNet and $0.048$ for RF-Score.

\paragraph{Hyperparameter tuning of the two strongest baselines.}
We ran hyperparameter tuning on the LP-PDBbind validation split for the two strongest baselines, CheapNet and IGN, which are tied with \textsc{Pact} in Table~\ref{tab:prediction}. For each model we evaluated 12 configurations around the published one, which is one of the twelve. They change the learning rate ($2\cdot10^{-4}$, $5\cdot10^{-4}$, $10^{-3}$ for IGN and $3\cdot10^{-4}$, $10^{-3}$, $3\cdot10^{-3}$ for CheapNet), the weight decay ($10^{-6}$, $10^{-5}$, $10^{-4}$) and the hidden width (128 or 384 instead of 256). One further configuration changes the dropout rate for IGN (0.2 instead of 0.1) and the batch size for CheapNet (64 instead of 128). The 12 configurations were ranked with one seed, and the selected configurations and the published one were then trained with three seeds (0--2).

In both cases the published settings turned out to be the best, especially for CheapNet. A few configurations reached a slightly lower validation RMSE, but this did not transfer to the test set: the configuration selected on validation RMSE is worse on the test set than the published one, by $0.019$ for IGN and by $0.131$ for CheapNet. Table~\ref{tab:prediction} therefore keeps the published settings.

\subsection{Reconstructing predictions and explanations}
\label{app:reconstruction}

Reconstruction follows the released manifest, which records each model's source
revision, preprocessing, hyperparameters, seeds, checkpoint-selection rule and
execution commands. Two points are specific to the explanation evaluation.
Batch composition is held fixed between intact and intervened evaluations,
because at least one baseline's predictions depend on it
(Appendix~\ref{app:linker-removal}). Attention values are used as selection
scores only, and are never converted into contributions.

\subsection{Model size}
\label{app:model-size}

Table~\ref{tab:app-model-size} reports the number of parameters of each model
as reproduced here. Counts were taken from a trained checkpoint where one was
retained, and otherwise by instantiating the pinned published architecture
under the configuration used for training; they therefore describe the
configurations evaluated in this paper rather than values quoted from the
original publications. A count includes every component required to produce a
prediction.

\begin{table}[t]
\centering\small
\setlength{\tabcolsep}{6pt}
\renewcommand{\arraystretch}{1.08}
\caption{Parameter counts for the configurations evaluated here. RF-Score is a
random forest, so its forest size is reported instead. LINKER's count covers its
two trained stages, excluding the frozen protein language model run once during
preparation. Counts indicate scale only.}
\label{tab:app-model-size}
\begin{tabular}{@{}lrl@{}}
\toprule
Model & Parameters & Counted from \\
\midrule
\textsc{Pact} & 4{,}784 & trained checkpoint \\
SchNet & 281{,}395 & trained checkpoint \\
PIGNet2 & 567{,}816 & trained checkpoint \\
GIGN & 626{,}177 & trained checkpoint \\
CheapNet & 1{,}341{,}849 & trained checkpoint \\
EGNN & 1{,}591{,}553 & trained checkpoint \\
IGN & 1{,}667{,}046 & trained checkpoint \\
CENsible & 4{,}453{,}462 & trained checkpoint \\
LINKER & 67{,}368{,}769 & trained checkpoints, both stages \\
GRIPHIN & 193{,}805{,}067 & pinned source, training configuration \\
\midrule
RF-Score & 500 trees, 1{,}703{,}546 nodes & trained forest \\
\bottomrule
\end{tabular}
\end{table}

\end{document}